\documentclass[a4paper, 11pt]{amsart}

\usepackage{caption}
\usepackage[english]{babel} 
\usepackage[utf8]{inputenc}
\usepackage[T1]{fontenc}
\usepackage{lmodern}
\usepackage{setspace}
\usepackage{enumerate}
\usepackage{mathtools}
\usepackage{mathrsfs}
\usepackage{amsmath}
\usepackage{amsthm}   
\usepackage{amsfonts}
\usepackage{amssymb}
\usepackage{textcomp} 
\usepackage{wasysym}
\usepackage{color}
\usepackage{graphicx} 

\usepackage[textheight=23 cm, textwidth=15.5cm, headheight=50pt, headsep=10pt, footskip=32pt, centering]{geometry}
\usepackage{dsfont}
\usepackage{bbm}
\usepackage{cases}
\usepackage{booktabs}
\usepackage{subcaption}
\usepackage{comment}
\usepackage{multirow}
\usepackage{float}
\usepackage{nicefrac}
\usepackage{algorithm,algorithmic}
\usepackage[colorlinks=true,linkcolor=black,citecolor=black]{hyperref}
\usepackage[absolute]{textpos}
\usepackage{placeins}
\usepackage{soul}
\usepackage{yhmath}
\usepackage{siunitx}
\usepackage{threeparttable}
\newtheorem{theorem}{Theorem}[section]
\newtheorem{corollary}[theorem]{Corollary}      
\newtheorem{lemma}[theorem]{Lemma}              
  
\newtheorem{proposition}[theorem]{Proposition}  
\theoremstyle{definition}
\newtheorem{example}[theorem]{Example} 
\newtheorem{definition}[theorem]{Definition} 
\newtheorem{remark}[theorem]{Remark}

\DeclareMathOperator{\dom}{dom}

\DeclareMathOperator{\VaR}{VaR}

\DeclareMathOperator{\Var}{Var}

\DeclareMathOperator{\ES}{ES}

\DeclareMathOperator*{\argmin}{arg\,min}
\DeclareMathOperator*{\argmax}{arg\,max}
\DeclareMathOperator{\SRmax}{SR^{\max}_I}
\DeclareMathOperator{\adjc}{c_1}
\DeclareMathOperator{\LN}{LN}
\DeclareMathOperator{\SolVE}{X_{\pi^\star(\adjd,q)}}
\DeclareMathOperator{\SolVETrading}{\pi^\star(\adjd,q)}
\DeclareMathOperator{\SolVaR}{X_{\pi^\star_V}}
\DeclareMathOperator{\SolVaRTrading}{\pi^\star_V}
\newcommand{\adjd}{c_2}
\DeclareMathOperator{\adjVaRES}{VE}
\DeclareMathOperator{\adjVaRESwithParameters}{\adjVaRES_{p,q}^{\adjc,\adjd}}

\newcommand{\Rho}{\mathcal{P}}
\newcommand{\adjustedRiskMeasure}{\rho_{\Rho,g}}

\DeclareMathOperator*{\esssup}{ess\,sup}
\DeclareMathOperator*{\essinf}{ess\,inf}
\DeclareMathOperator{\cone}{cone}

\title{Beyond regulatory VaR: the impact of internal ES on portfolio selection}

\usepackage[foot]{amsaddr}
\usepackage{orcidlink}

\author{Jascha Alexander\,$^{1,\dagger}$\orcidlink{0009-0008-7388-1028}}
\author{Christian Laudagé\,$^{1,\ast}$ \orcidlink{0000-0002-5910-9487}}
\author{Jörn Sass\,$^{1,\ddagger}$ \orcidlink{0000-0003-3432-4997}}
\thanks{$^1$ Department of Mathematics, RPTU University Kaiserslautern-Landau, Kaiserslautern, Germany}

\thanks{$^\dagger$ \textit{E-mail address:} \texttt{jalexand@rptu.de}}
\thanks{$^{\ast}$  \textit{E-mail address:} \texttt{christian.laudage@rptu.de} (corresponding author)}
\thanks{$^\ddagger$ \textit{E-mail address:} \texttt{joern.sass@rptu.de}}

\date{\today}

\usepackage{fancyhdr}
\begin{document}
    \pagenumbering{arabic}
	\numberwithin{equation}{section}\numberwithin{equation}{section}
	
	\begin{abstract}

    \setstretch{1.1}

    Risk management is subject to both regulatory and internal requirements. For insurers, Value-at-Risk (VaR) is required by regulation, while Expected Shortfall (ES) is widely used internally. Standard one-period mean-risk portfolio selection, however, typically incorporates only one of these risk measures. We address this mismatch by studying portfolio selection with adjusted risk measures that incorporate VaR and ES simultaneously. First, we establish economically intuitive conditions ensuring the existence of optimal portfolios. Second, we show that the set of Pareto-optimal portfolios obtained by scalarization can change discontinuously as the risk aversion parameter varies. This sensitivity favors the mean–risk formulation when the investor's risk aversion is uncertain. Finally, a case study inspired by Solvency II shows that using an adjusted risk measure can substantially reduce the probability of certain losses at the cost of higher capital reserves. Our empirical findings also suggest that incorporating an additional internal model can help mitigate the risk of underestimating capital reserves during a period of crisis.

    \medskip
	
    \item[\hskip\labelsep\scshape Keywords:] Adjusted Expected Shortfall, modern portfolio theory, $\rho$-arbitrage, risk management, Value-at-Risk
    
    \end{abstract}
    
    \maketitle

    \setstretch{1.2} 
    
\section{Introduction}

Portfolio selection is a central topic in financial mathematics with a particular impact for firms and private investors. It goes back to the pioneering work~\cite{Markowitz}, which introduced the mean-variance framework for balancing expected returns against the corresponding variances. Despite its fundamental role in both theory and practice, variance is often regarded as an inappropriate measure for the risk of a financial position, as it penalizes gains and losses symmetrically and therefore does not adequately capture downside risk. Consequently, Value-at-Risk (VaR) and Expected Shortfall (ES), as risk measures that focus solely on the lower tail of the distribution, constitute valid alternatives.

In this manuscript we extend their simultaneous use in a mean-risk framework by applying the recently introduced concept of adjusted risk measures. This is of significant importance for actuarial and financial applications, because it combines regulatory and internal requirements in a single risk evaluation. For instance, in case of insurers, we are able to optimize with respect to the VaR-style criterion from Solvency II and an ES-criterion imposed by the insurer itself. 

Let us first recall the state of the art of mean-risk portfolio selection. It selects portfolios by balancing expected returns against the corresponding values stemming from a specific risk measure. The risk measures in use are in line with the axiomatic definitions in the seminal works of~\cite{arzner} and~\cite{follmer_stochastic_2016}, or even weaker conditions by avoiding coherence or even a convexity assumption, like for the VaR-case. Note that the variance is not a risk measure, because it fails the monotonicity property. Therefore, the mean-variance approach does not fall into the class of mean-risk portfolio selection problems. Adjusted risk measures were introduced in~\cite{riskmeasuresbasedtarget}, motivated by the specific examples of Loss VaR in~\cite{LVaR} and adjusted ES in~\cite{AES}. It is important to note that adjusted risk measures do not satisfy positive homogeneity in general. However, weaker assumptions, like e.g.~star-shapedness commonly holds. Since the work of~\cite{star}, star-shaped risk measures have attracted increasing attention. Indeed, law-invariant star-shaped functionals are studied in~\cite{LAEVEN2024140}, star-shaped set-valued maps are considered in~\cite{Nie} and dynamic formulations can be found in~\cite{Laevendynamic}.

Next, we recall specific works on mean-risk portfolio selection. One of the first contributions is~\cite{Jaschke}. Conditions under which the mean-risk problem is well-posed can be found in~\cite{khancoherent,khanstar}. In~\cite{han2026monotonic}, portfolio selection with the more general concept of mean-deviation risk measures is studied. An empirical analysis with respect to spectral risk measures can be found in~\cite{ADAM20081870}. Despite the level of generality offered by spectral risk measures, mean-risk optimization has mainly focused on VaR and ES. For normally distributed returns, mean-VaR optimization has been investigated in~\cite{ALEXANDER20021159}. Empirical studies and VaR-constrained portfolio models can be found in~\cite{ALEXANDER20073761,CAMPBELL20011789,VaRconstraint}. Mean-ES optimization is studied in~\cite{han_meanES,cvar_rockafellar,tasche2002expected} and computational aspects were discussed in~\cite{ARMSTRONG2022106315}. Portfolio optimization based on expectiles has also attracted increasing attention, see e.g.,~\cite{Jakobsons}. A similar contribution is~\cite{BELLINI20211149}, where a risk-parity problem based on expectiles is studied and, as part of their analysis, a mean-expectile optimization problem is solved. 

While the previously mentioned references focus on one-period settings -- as it is also the case in this manuscript -- mean-risk optimization was also analyzed in continuous-time frameworks. For instance, mean-variance optimization in continuous time is studied in~\cite{Zhou_continuous} and applications of weighted VaR and expectiles can be found in~\cite{He_continuous} and~\cite{lin_expectile}, respectively. A more abstract point of view towards continuous-time mean-risk optimization can be found in~\cite{JIN2005559}.

Concluding, the mentioned literature mainly focuses on mean-VaR and mean-ES optimization, which ignores that nowadays typically several risk measures are important for an adequate risk management process, i.e.,~modern standards on portfolio selection are disregarded. For instance, while VaR is a prerequisite in Solvency II, insurers can additionally use the ES within an internal risk assessment process. Therefore, in this manuscript, we apply adjusted risk measures, originally introduced in~\cite{riskmeasuresbasedtarget}, within a mean-risk selection framework, which allows us to capture VaR and ES simultaneously. In this novel setting we address the following central question:

\begin{quote}
\centering
\textit{How does an internal risk measure affect portfolio selection when another regulatory risk measure is also taken into account?}
\end{quote}

For its answer, we mainly focus on adjusted risk measures inspired by the Solvency~II framework, i.e.,~an insurer is required to calculate a VaR at $0.5\%$ confidence level for its future own funds $X$. The corresponding VaR is denoted by $\VaR_{0.5\%}(X)$. If the insurer  incorporates an internal ES criterion at confidence level $q\in(0,1)$, where the corresponding ES-value is denoted by $\ES_q(X)$, and subject to the acceptability constraint $\ES_q(X)\leq c$ with $c\in\mathbb{R}$, then we end up with the adjusted risk measure
\[
    \rho(X)=\max\{\VaR_{0.5\%}(X),\ES_q(X)-c\}.
\]
Using $\rho$ instead of solely applying $\VaR_{0.5\%}$ or solely applying $\ES_q$, guarantees regulatory compliance while accounting for the additional internal risk assessment. For simplicity, we also refer to such a risk measure as an adjusted VaR-ES.

In the following, we summarize our main findings. First, conditions are established under which the mean-risk portfolio selection problem is economically well-posed. In case of using adjusted risk measures, the imposed condition is equivalent to the absence of so-called $\rho$-arbitrage, which also implies that the mean-risk problem admits a solution. Our results are inspired by~\cite{khancoherent,khanstar}, while our findings are tailor-made for adjusted risk measures. In addition, we allow for trading restrictions, which is an innovative feature in this setting. Then, for elliptically distributed returns, $\rho$-arbitrage is characterized by the maximal Sharpe ratio. 

In case of normally distributed returns, efficient portfolios are included in the Pareto-frontier of an analogous mean-variance problem. This motivates to analyze also the situation of lognormally distributed returns as they rise e.g.~in the Black-Scholes model. Here, we compare the mean-risk portfolio selection with the scalarization approach, which combines the two competing objectives of maximizing expected return and minimizing risk into a single objective function by assigning weights that reflect the investor's risk preferences. An example then demonstrates that optimal portfolios obtained through scalarization may vary discontinuously with the investor's risk aversion. We characterize this behavior in terms of upper and lower hemicontinuity using Berge's Maximum Theorem. Our results indicate that mean-risk portfolio selection exhibits greater stability with respect to changes in the investor's preferences than the scalarization approach.  

Finally, we study mean-risk portfolio selection for lognormally distributed payoffs. We show that the adjusted VaR-ES optimization leads to an improvement in specific loss probabilities. Moreover, for a fixed ES level, there is a trade-off between reducing these loss probabilities and an increase in the capital reserves, which is especially important in the Solvency II framework. Finally, by an empirical study, we obtain that these effects also persist, even in times of crisis. Moreover, the changes in capital reserves are even more pronounced. For instance, we find a maximal regulatory capital increase of $27.2\%$ regarding data in the first half of year $2020$. In addition, the usage of an internal ES helps the insurer to prevent underestimating the capital reserve in times of crisis. Indeed, using data from the first half of $2020$, we find that, for a particular choice of the ES level~$q$ and the adjustment parameter $c$, the capital reserve increases by $194.4\%$. 

The structure of the manuscript is as follows. In Section~\ref{sec:setting}, we introduce the financial market model and state the definition of an adjusted risk measure. Moreover, we calculate the corresponding asymptotic functional of an adjusted risk measure and derive corresponding properties. In Section~\ref{BuyandHold}, we introduce the portfolio optimization problem of interest. Furthermore, we prove conditions for the existence of a solution and discuss some examples. In Section~\ref{sec:scalarization}, we compare the mean-risk portfolio selection and the scalarization approach. In Section~\ref{sec:caseStudy}, we perform a case study regarding the performance of an optimal portfolio chosen by applying an adjusted VaR-ES. In Section~\ref{sec:realWorldData}, we test the impact in a setting based on real-world financial market data. In Section~\ref{sec:conclusion}, we explain the consequences of our main findings. Auxiliary results are shifted to the appendix.\newline

\textit{Standard notation and assumptions:} For an arbitrary set $A$, $\mathbbm{1}_A$ denotes the corresponding indicator function, i.e.,~$\mathbbm{1}_A(x)=1$, if $x\in A$, and $\mathbbm{1}_A(x)=0$, otherwise. For brevity, given $n\in\mathbb{N}$, we define $[n]:=\{1,\dots,n\}$. Next, assume a normed vector space $M$. A subset $C\subseteq M$ is called star-shaped (resp.~conic), if for all $x\in C$ and $\lambda\in[0,1]$ (resp.~$\lambda\in[0,\infty)$) it holds that $\lambda x\in C$. By~\cite[Proposition 2.2]{Dedieu_asymptoticCone}, the asymptotic cone of a nonempty, closed and star-shaped subset $C\subseteq M$ can be defined as 
\[
    C^{\infty}:=\bigcap_{\lambda>0}\big\{\lambda x\,\big|\, x\in C\}.
\]

For a vector $x=(x_1,\dots,x_d)^\intercal\in\mathbb{R}^d$ with $d\in\mathbb{N}$, the Euclidean norm of $x$ is $\lVert x\rVert_d\coloneqq\left(\sum_{i=1}^d x_i^2\right)^{\frac{1}{2}}$. We work under the standing conventions $\infty-\infty = -\infty$ and $\infty\cdot 0 = 0$. 

Furthermore, we always assume an atomless probability space $(\Omega,\mathcal{F},\mathbb{P})$ and we denote by $L^0$ the corresponding linear space of equivalence classes of random variables with respect to $\mathbb{P}$-almost sure equivalence. For $X,Y\in L^0$, we write $X\overset{d}{\sim} Y$, if $X$ and $Y$ are identically distributed.  Further, $L^1$ denotes the corresponding linear subspace of all equivalence classes of integrable random variables and we write $L^1_+\coloneqq\{X\in L^1\,|\, X\geq 0 \,\,\text{a.s.}\}$, i.e.,~$L^1_+$ is the positive cone in $L^1$.  The $L_1$-norm is denoted by $\lVert X\rVert_{L_1}:=\mathbb{E}[|X|\big] = \int |X|\mathrm{d} \mathbb{P}$ for every $X\in L_1$. 

A $d$-dimensional (multivariate) normal distribution with mean $\mu\in\mathbb{R}^{d}$ and symmetric, positive definite matrix $\Sigma\in\mathbb{R}^{d\times d}$ is denoted by $\mathcal{N}(\mu,\Sigma)$. The density and the distribution function of a standard normally distributed random variable are denoted by $\phi$ and $\Phi$, respectively. 

The effective domain of a map $f:L^1\rightarrow (-\infty,\infty]$ is $\dom(f)\coloneqq\big\{X\in L^{1}\,\big|\,f(X)<\infty\big\}$. Recall that $f$ is convex, if for all $X,Y\in L^1$ and all $\lambda\in[0,1]$ it holds that 
\[
    f\big(\lambda X+(1-\lambda)Y\big)\leq \lambda f(X)+(1-\lambda) f(Y).
\]
$f$ is positively homogeneous, if for all $X\in L^1$ and $\lambda\geq 0$ it holds that $f(\lambda X) = \lambda f(X)$. $f$ is star-shaped (around $0$), if for all $X\in L^1$ and all $\lambda\geq 1$ it holds that $f(\lambda X)\geq \lambda f(X)+(1-\lambda) f(0)$. $f$ is normalized, if $f(0)=0$. It is law-invariant, if for all $X,Y\in L^1$ with $X\overset{d}{\sim} Y$ it holds that~$f(X) = f(Y)$. 

We call a family $\{f_p\}_{p\in[0,1]}$ of functions $f_p:L_1\rightarrow (-\infty,\infty]$ ordered, if for any two elements $f_p,f_q$ with $p,q\in[0,1]$ and $p\geq q$, it holds for every $X \in L^1$ that  $f_p(X)\leq f_q(X)$. 

\section{Financial market model and adjusted risk measures}\label{sec:setting}

We start by introducing the financial market model in Section~\ref{sec:Financialmodel}. Afterwards, we focus on risk measures and in particular, on adjusted risk measures, which we define in Section~\ref{sec:riskMeasures}. For the analysis of the portfolio optimization problem later on, we also discuss the asymptotic functional of an adjusted risk measure in Section~\ref{sec:asymptoticfunc}. In addition, we characterize the sensitivity to large expected losses and the Fatou property with respect to adjusted risk measures in Section~\ref{sec:fatouandsensi}. 

\subsection{Financial market model}\label{sec:Financialmodel}

 We consider a one-period financial market model, consisting of $d+1$ assets. Here, $S^0$ denotes a riskless asset, i.e.,~the price today of this asset is $S_0^0=1$ and the price at the future time point one is $S_1^0=1+r$, where $r>-1$ is the risk-free interest rate.  Furthermore, we assume the risky assets $S^1,\dots,S^d$ with $S_0^1,\dots,S_0^{d}>0$ and $S_1^1,\dots,S_1^{d}\in L^1$. For brevity, we write $S=(S^1,\dots,S^{d})^{\intercal}$ and call the tuple $(S^0,S)$ a \textit{market}. The vector of returns $R=(R^1,\dots,R^d)^{\intercal}$ is defined by~$R^i\coloneqq \frac{S_1^i-S_0^i}{S^i_0}$, $i\in[d]$. Consequently, the vector of expected returns $\mu=(\mu_1,\dots,\mu_d)^{\intercal}$ is given by $\mu_i\coloneqq \mathbb{E}\big[R^i\big]$, $i\in[d]$. 
 
 We assume that the market is \textit{non-redundant} and \textit{non-degenerate}. Recall that a non-redundant market means that $\varphi\in\mathbb{R}^{d+1}$ with $\sum_{i=1}^{d+1}\varphi_iS^{i-1}_1=0$ a.s.~implies that $\varphi_i=0$ for all $i\in[d+1]$, i.e.,~none of the assets can be replicated using the other assets. Next, non-degenerate means that $\mu_i\neq r$ holds for at least one $i\in[d]$, and hence, an investor may have an incentive to invest in risky assets.
 
 A \textit{trading strategy}, also called \textit{portfolio process} or simply \textit{portfolio}, is a vector $\pi\in\mathbb{R}^d$, where $\pi_i$ represents the fraction of wealth invested in the $i$th risky asset. The excess return with respect to a trading strategy $\pi$ is defined by $X_\pi\coloneqq \pi^{\intercal} (R-r\mathbf{1})$, where $\mathbf{1} := (1,\dots,1)^\intercal\in\mathbb{R}^d$. Then, $\mathbb{E}[X_\pi] = \pi^\intercal (\mu-r\mathbf{1})$. 
 
 Admissible trading strategies are modeled as a nonempty, closed and star-shaped set $I\subseteq \mathbb{R}^d$. For instance, $I=[0,\infty)^{d}$  avoids any short positions in the risky assets. We define the corresponding set of returns as $\mathcal{X}\coloneqq\{X_\pi\in L^1\,|\,\pi\in I\}$ and the set of admissible trading strategies, leading to an expected excess return of $\nu\in \mathbb{R}$, is 
 \[
    \Pi_{I,\nu}\coloneqq \{\pi\in I\,|\, \mathbb{E}[X_\pi]=\nu\}.
 \]

\subsection{Risk measures}\label{sec:riskMeasures}

    In the following, we state the definition of a risk measure. 

   \begin{definition}\label{def}
		A map $\rho:L^1\rightarrow (-\infty,\infty]$ is called a \textit{(monetary) risk measure}, if it satisfies
		\begin{enumerate}
			\item[(i)] \textit{monotonicity:} $\rho(X) \leq \rho(Y)$ holds for all $X,Y\in L^1$ with $X\geq Y$; and
			\item[(ii)] \textit{cash-additivity:} $\rho(X+c)=\rho(X)-c$ holds for all $X\in L^1$ and $c\in \mathbb{R}$.
		\end{enumerate}
        A risk measure is called \textit{coherent}, if it is convex and positively homogeneous. The acceptance set of a risk measure $\rho$ is defined by $\mathcal{A}_{\rho}\coloneqq \big\{X\in L^1\,\big|\,\rho(X)\leq 0\big\}.$
    \end{definition}

    The two most prominent risk measures in practice are the Value-at-Risk (VaR) and the Expected Shortfall (ES). The VaR at level \(p\in[0,1)\) is defined by
    \[
    \VaR_p(X)\coloneqq
    \begin{cases}
    \inf\{x\in\mathbb{R}\mid \mathbb{P}(X+x\leq0)\leq p\},
    & p\in(0,1),\\
    -\essinf X,
    & p=0,
    \end{cases}\quad X\in L^1.
    \]
    Thus, the VaR is the negative \(p\)-quantile of \(X\). The ES is the average of specific 
    VaR values, that is, the ES at level \(p\in[0,1]\) is defined by
    \[
    \ES_p(X)\coloneqq
    \begin{cases}
    \frac{1}{p}\int\limits_0^p\VaR_q(X)\,\mathrm{d}q,
    & p\in(0,1],\\
    -\essinf X,
    & p=0,
    \end{cases}\quad X\in L^1.
    \]
    Note that the ES is a coherent risk measure, see e.g.~\cite{follmer_stochastic_2016}.

    Our aim is to combine VaR and ES with the help of adjusted risk measures, as introduced in~\cite[Definition 2.1.3]{riskmeasuresbasedtarget}.  To define adjusted risk measures, we denote by~$\mathbf{\mathcal{G}}$ the set of all functions $g:[0,1] \rightarrow (-\infty,\infty]$ with $g(p)<\infty$ for at least one $p\in(0,1]$. Here, we do not impose any monotonicity assumptions on $g$ which is different to the definition in~\cite{riskmeasuresbasedtarget}.
    
	\begin{definition}\label{123}
		Let $\Rho = \{\rho_p\}_{p\in[0,1]}$ be a family of risk measures and $g\in\mathcal{G}$. The function $\adjustedRiskMeasure$, defined by 
        $$\adjustedRiskMeasure(X) \coloneqq \sup_{p\in [0,1]}\{\rho_p(X)-g(p)\},\quad X \in L^1,$$
        is called an \textit{adjusted risk measure} (for $\mathcal{P}$ and $g$). 
	\end{definition}

    \begin{remark}
        The map $\adjustedRiskMeasure$ is a monetary risk measure, as the proof of~\cite[Proposition~2.1.5]{riskmeasuresbasedtarget} clarifies. Note that  
        $\mathcal{A}_{\rho_{\mathcal{P},g}} = \{X\in L^1\,|\, \forall p\in[0,1]:\rho_p(X)\leq g(p)\}$,
        and hence, for every $X\in L^1$ it holds that $\adjustedRiskMeasure(X) = \inf\{m\in \mathbb{R}\,|\,\forall p\in[0,1]:\rho_p(X)\leq g(p)+m\}$.
    \end{remark}

    We next introduce the adjusted risk measure of particular interest to us.
    
    \begin{example}
         Let \(p,q\in(0,1)\) with $p<q$, where $p$ (resp.~$q$) stands for a VaR (resp.~ES) level. Note that the assumption $p<q$ is natural in applications where one of the two levels is prescribed by regulatory requirements and the other is chosen internally. For instance, under Solvency~II, an insurer may complement the regulatory VaR with an internally specified ES at a larger tail probability to account for the severity of losses while maintaining a comparable level of conservatism. Conversely, under the Basel~III framework, a bank may complement the regulatory ES with an internally specified VaR at a smaller tail probability to capture more extreme loss quantiles.
         
         In this case, the family of risk measures $\mathcal{P} = \{\rho_s\}_{s\in [0,1]}$ is chosen as follows: 
        \[
        \begin{aligned}
        \rho_s &=
        \begin{cases}
        \VaR_s, & s\in[0,q),\\
        \ES_s, & s\in[q,1].
        \end{cases}
        \end{aligned}
        \]
        Moreover, for constants \(\adjc,\adjd\in\mathbb{R}\) we set 
        \[
            g(x)
        =
        \infty\cdot\mathbbm{1}_{[0,p)}(x)
        +
        \adjc\cdot\mathbbm{1}_{[p,q)}(x) + \adjd \cdot\mathbbm{1}_{[q,1]}(x).           
        \]
        Note that $g\in\mathcal{G}$. 
        Then, it holds that
        \begin{align}\label{eq:adjustedVaRES}
        \adjustedRiskMeasure(X) = \adjVaRESwithParameters(X)
        :=
        \max\{\VaR_p(X)-\adjc,\ES_q(X)-\adjd\},\quad X\in L^1.
        \end{align}
        We refer to $\adjVaRESwithParameters$ as an \textit{adjusted VaR-ES}, a star-shaped but not necessarily positively homogeneous risk measure; see~\cite[Theorem 2.4.6]{riskmeasuresbasedtarget}.
    \end{example}

    It is important to point out that~\eqref{eq:adjustedVaRES} covers the case of using $\VaR_{0.5\%}$ stemming from Solvency~II, by only aiming to satisfy the legal requirement, i.e.,~$\adjc = 0$, and applying an $\ES_q$ with $q>0.5\%$ from an internal model, by aiming to remain below a specific maximum capital requirement $\adjd\in\mathbb{R}$. In this case,~\eqref{eq:adjustedVaRES} simplifies to
    \begin{align}\label{eq:adjustedVaRES_SolvencyII}
       \adjVaRES_{0.5\%,q}^{0,\adjd}(X)
    =
    \max\{\VaR_{0.5\%}(X),\ES_q(X)-\adjd\},\quad X\in L^1.
    \end{align}

    Another case is the one in which $\ES_{2.5\%}$ is imposed by the Basel Accords, only aiming to satisfy this legal requirement, i.e.,~$\adjd = 0$. Then, $\VaR_p$ with $p<2.5\%$ and $\adjc\in\mathbb{R}$ is an internal key figure. Then~\eqref{eq:adjustedVaRES} simplifies to
    \begin{align}\label{eq:adjustedVaRES_Basel}
        \adjVaRES_{p,2.5\%}^{\adjc,0}(X)
    =
    \max\{\VaR_{p}(X)-\adjc,\ES_{2.5\%}(X)\},\quad X\in L^{1}. 
    \end{align}

    In both situations, the assumption $p<q$ ensures that VaR is evaluated at a more extreme quantile, while ES averages losses over a broader portion of the tail. Under this ordering, neither VaR nor ES dominates the other uniformly over all loss distributions. 

    The numerical studies in Sections~\ref{sec:caseStudy} and~\ref{sec:realWorldData} use the adjusted VaR-ES risk measures defined in~\eqref{eq:adjustedVaRES_SolvencyII} and~\eqref{eq:adjustedVaRES_Basel}, whereas the theoretical results developed in the other sections apply to adjusted risk measures in general.

    \subsection{Asymptotic functional of adjusted risk measures}\label{sec:asymptoticfunc}

    The asymptotic functional of a risk measure is important to characterize financially implausible behavior in the mean-risk model. 
       
    \begin{definition}
     	The \textit{asymptotic functional} of a star-shaped map $f:L^{1}\rightarrow(-\infty,\infty]$, $f(0)\in\mathbb{R}$ is
     	$$f^\infty (X) \coloneqq \lim_{t\rightarrow\infty}\frac{f(tX)-f(0)}{t} = \lim_{t\rightarrow\infty}\frac{f(tX)}{t},\quad X\in L^{1}.$$
     \end{definition}
     
     \begin{remark}\label{rem:asymptoticfunc}
        Note, $f^{\infty}$ is positively homogeneous. Furthermore, 
        \begin{align}\label{eq:inequalityAsymptoticFunctional}
            f-f(0)\leq f^{\infty},
        \end{align}
        and equality holds, if $f$ is positively homogeneous. Indeed, by star-shapedness of $f$ we obtain for all $0<s<t$ and $X\in L^{1}$ that
        \[
            \frac{f(sX)-f(0)}{s}\leq \frac{\frac{s}{t}f(tX)+(1-\frac{s}{t})f(0)-f(0)}{s} = \frac{f(tX)-f(0)}{t}. 
        \]
        Thus, for each $X\in L^1$, the map $t\mapsto \frac{f(tX)-f(0)}{t}$ with $t>0$ is increasing and hence, it holds that 
        \[
            f^\infty (X) = \sup_{t>0}\frac{f(tX)-f(0)}{t}.
        \]
        
        However, $f^\infty (X) \neq \sup\limits_{t>0}\frac{f(tX)}{t}$ in general. For instance, consider the star-shaped risk measure $\rho(X) = c-\mathbb{E}[X]$, $X\in L^{1}$ for some $c>0$. Then, it holds
        \[
            \sup_{t>0}\frac{\rho(0)}{t} = \sup_{t>0} \frac{c}{t} = \infty \neq 0 = \rho^{\infty}(0). 
        \]
        Consequently, for a star-shaped risk measure $\rho$ with $\rho(0)<\infty$, we obtain 
        \begin{align*}
             \mathcal{A}_{\rho^\infty}&= \big\{X\in L^{1}\,\big|\,\rho^{\infty}(X)\leq 0\big\}\\
             &= \big\{X\in L^{1}\,\big|\,\forall \lambda>0: \rho(\lambda X)- \rho(0) \leq 0\big\}\\
             &= \big\{X\in L^{1}\,\big|\,\forall \lambda>0: \bar{\rho}(\lambda X) \leq 0\big\}\\
             &= \big\{X\in L^{1}\,\big|\,\bar{\rho}^{\infty}(X)\leq 0\big\} = \mathcal{A}_{\bar{\rho}^{\infty}}, 
        \end{align*}
        where $\bar{\rho} = \rho - \rho(0)$. This result can also be derived by noting that $\rho^{\infty} = \bar{\rho}^{\infty}$, because
        \[
            \bar{\rho}^{\infty}(X) = \lim_{t\rightarrow\infty}\frac{\bar{\rho}(tX)}{t},\quad X\in L^{1}.
        \]
        Thus, by applying the transform $\bar{\rho}$, we stay in line with the definition of the asymptotic functional in~\cite[Equation (2.1)]{khanstar}.

        Further, $\mathcal{A}_{\bar{\rho}}$ is star-shaped, due to $\bar{\rho}$ being star-shaped. If this acceptance set is additionally closed, e.g.,~implied by $\rho$ being lower semicontinuous, then
        \begin{align*}
            \mathcal{A}_{\rho^{\infty}} = \mathcal{A}_{\bar{\rho}^{\infty}} &= \big\{X\in L^{1}\,\big|\,\forall \lambda>0: \bar{\rho}(\lambda X) \leq 0\big\}\\ &= \bigcap_{\lambda>0}\big\{\lambda X\,\big|\, X\in L^{1},\bar{\rho}(X)\leq 0\}\\ &= \bigcap_{\lambda>0}\big\{\lambda X\,\big|\, X\in\mathcal{A}_{\bar{\rho}}\} = (\mathcal{A}_{\bar{\rho}})^{\infty},
        \end{align*}
        where the last equality follows by~\cite[Proposition 2.2]{Dedieu_asymptoticCone}.        
     \end{remark}
    
    In the following result, we calculate the asymptotic functional of an adjusted risk measure.  
    
    \begin{proposition}\label{prop:asymptoticacc}
        Let $g\in\mathcal{G}$ be bounded on its effective domain and $\Rho = \{\rho_p\}_{p\in[0,1]}$ be a family of positively homogeneous risk measures. Then, 
        \[
            \rho^{\infty}_{\mathcal{P},g}(X) = \sup\limits_{p\in \dom(g)}\rho_{p}(X),\quad X\in L^1.
        \]
    \end{proposition}
    \begin{proof}
        It holds that
        $$\adjustedRiskMeasure^\infty(X)=\lim_{t\to\infty}\sup_{p\in\dom(g)}\left\{\rho_p(X)-\frac{g(p)}{t}\right\}=\sup_{p\in\dom(g)}\lim_{t\to\infty}\left\{\rho_p(X)-\frac{g(p)}{t}\right\}=\sup_{p\in \dom(g)}\rho_{p}(X),$$
        where the second equality follows by~\cite[Theorem 7.9]{rudin1976principles}, with the pointwise convergence of $f_t(p)=\rho_p(X)-\frac{g(p)}{t}$ on $\dom(g)$ to $f(p) = \rho_p(X)$ and that $\sup_{p\in\dom(g)}\left\lvert-\frac{g(p)}{t}\right\rvert\xrightarrow{t\to\infty}0$, by $g$ being bounded on its effective domain, implying uniform convergence.
    \end{proof}

    \begin{corollary}
        Let $p,q\in(0,1)$ with $p<q$ and $\adjc,\adjd\in \mathbb{R}$. The asymptotic functional of an adjusted VaR-ES is a positively homogeneous risk measure, which is given by
        \[
            (\adjVaRESwithParameters)^\infty(X)=\max\{\VaR_p(X),\ES_q(X)\},\quad X\in L^1.
        \] 
    \end{corollary}

     \subsection{Fatou property and sensitivity to large expected losses}\label{sec:fatouandsensi}
     
     In the following, we discuss two properties which are essential for our analysis. First, a risk measure $\rho$ satisfies \textit{sensitivity to large expected losses for} $\mathcal{Y}\subseteq L^1$, if for each $X\in \mathcal{Y}\setminus \{0\}$ with $\mathbb{E}[X]\leq 0$ there exists $\lambda>0$ with $\lambda X\in\mathcal{Y}$ such that $\rho(\lambda X)>\rho(0)$. 
     This notion was originally introduced in~\cite[Definition~3.6]{khanstar} for risk measures with domain \(L^1\) and was extended to a topological subspace of $L^1$ in~\cite[Definition~3.21]{sensitivity}. Note that the value $\rho(0)$ appears in the condition \(\rho(\lambda X)>\rho(0)\), because we do not assume that \(\rho\) is normalized. Furthermore, since $\mathcal{Y}$ is not assumed to be closed under positive scaling, we additionally have to require that $\lambda X\in\mathcal{Y}$. In particular, this condition is not needed if $\mathcal{Y}=L^1$. In this case, we simply speak of sensitivity to large expected losses.  
     
     A risk measure $\rho$ satisfies the \textit{Fatou property on $\mathcal{Y}\subseteq L^1$}, if for any sequence $(X_n)_n\subseteq \mathcal{Y}$ with $\sup\limits_{n\in\mathbb{N}}\lVert X_n\rVert_{L_1}<\infty$ and almost surely converging to $X\in \mathcal{Y}$ it holds that $\rho(X)\leq \liminf\limits_{n\rightarrow\infty} \rho(X_n)$.

    \begin{proposition}\label{prop:fatou}
    Let $g\in\mathcal{G}$ be bounded from below on $\dom(g)$, $\Rho=\{\rho_p\}_{p\in[0,1]}$ be a family of positively homogeneous risk measures and $\mathcal{Y}\subseteq L^1$.    
    The following statements hold:
    \begin{enumerate}
        \item[(i)] If for some $p\in \dom(g)$, $\rho_p$ is sensitive to large expected losses for $\mathcal{Y}$, then $\adjustedRiskMeasure$ is sensitive to large expected losses for $\cone(\mathcal{Y}):= \{\lambda X\,|\, X\in \mathcal{Y},\lambda\geq 0\}$.\footnote{Note, $\cone(\mathcal{Y})$ is the smallest cone in $L^1$ that includes $\mathcal{Y}$. If $\mathcal{Y}$ is a cone, then it holds that $\cone(\mathcal{Y}) = \mathcal{Y}$.}
        \item[(ii)] If for all $p\in\dom(g)$, $\rho_p$ satisfies the Fatou property on $\mathcal{Y}$, then $\adjustedRiskMeasure$ satisfies the Fatou property on $\mathcal{Y}$.
    \end{enumerate}
\end{proposition}
    
 \begin{proof}
    First we prove (i). Let $Z\in \cone(\mathcal{Y})\setminus\{0\}$ with $\mathbb{E}[Z]\leq 0$ and $Z=aX$ for some $a>0$ and $X\in\mathcal{Y}$. Then, by sensitivity to large expected losses and positive homogeneity of $\rho_p$, we obtain $\rho_p(X)>0$. Further, for large enough $\lambda>0$ it holds that  
    \[
        \adjustedRiskMeasure(\lambda Z) = \adjustedRiskMeasure(\lambda aX)\geq\rho_p(\lambda a X)-g(p) =  \lambda a\rho_p(X)-g(p)>-\inf\limits_{q\in\dom(g)} g(q)\in \mathbb{R},  
    \]
    where we used $p\in\dom(g)$ and $g$ being bounded from below on $\dom(g)$, to obtain the last inequality. By $\adjustedRiskMeasure(0) = -\inf_{q\in\dom(g)}g(q)$, we then obtain that $\adjustedRiskMeasure$ is sensitive to large expected losses for~$\cone(\mathcal{Y})$.

    To prove (ii), assume a sequence $(X_n)_n\subseteq\mathcal{Y}$ with $\sup\limits_{n\in\mathbb{N}}\lVert X_n\rVert_{L_1}<\infty$ and which converges almost surely to $X\in \mathcal{Y}$. Then, it holds that
    \begin{align*}
        \adjustedRiskMeasure(X)\leq \sup_{p\in\dom(g)}\left\{\liminf_{n\to\infty}\rho_p(X_n)-g(p)\right\}
        \leq \liminf_{n\to\infty}\adjustedRiskMeasure(X_n).
    \end{align*}
    Hence, $\adjustedRiskMeasure$ satisfies the Fatou property on $\mathcal{Y}$.
 \end{proof}

 \begin{corollary}
     Let $p,q\in(0,1)$ with $p<q$ and $\adjc,\adjd\in \mathbb{R}$. The adjusted VaR-ES $\adjVaRESwithParameters$ satisfies sensitivity to large expected losses and the Fatou property on $L^1$. 
 \end{corollary}

\begin{proof}
    VaR and ES satisfy the Fatou property on $L^1$, see~\cite[Lemma~A.1]{BAUERLE2022953}  and~\cite[Theorem~7.24]{Rüschendorf}. ES satisfies strict expectation boundedness, see~\cite[Remark 3.8 (b)]{khancoherent}. By ES being positively homogeneous, this property is equivalent to the ES satisfying sensitivity to large expected losses for $L^1$, see~\cite[Remark 3.7 (b)]{khanstar}. Thus, the claim follows by Proposition~\ref{prop:fatou}.  
\end{proof}
    
\section{Mean-risk optimization and $\rho$-arbitrage}\label{BuyandHold}

The portfolio selection problems we are interested in are characterized by the market $(S_0,S)$, the set of admissible trading strategies $I$, and the chosen adjusted risk measure. For the latter, we assume from now on a family of positively homogeneous risk measures $\mathcal{P}=\{\rho_p\}_{p\in[0,1]}$ and a function $g\in\mathcal{G}$ being bounded on its effective domain, which yields the adjusted risk measure~$\adjustedRiskMeasure$.

    Then, we introduce two classical portfolio optimization problems. The first one aims at minimizing the adjusted risk measure subject to a lower bound on the expected return, i.e.,~for a predetermined~$\nu\geq 0$, we aim to solve
    \begin{equation}\label{eq:meanrho}
    		\min_{\pi \in I}\,  \adjustedRiskMeasure(X_\pi) \quad \text{subject to} \quad 
    		\mathbb{E}[X_\pi] \geq \nu. 
    \end{equation}

    The second problem aims at maximizing the expected return under an upper bound on the adjusted risk measure, i.e.,~for a predetermined $\rho^{\star}\in\mathbb{R}$, it is given by
    \begin{equation}\label{eq:meanrho_expectedReturn}
    		\max_{\pi \in I}\, \mathbb{E}[X_\pi] \quad \text{subject to} \quad 
    		  \adjustedRiskMeasure(X_\pi) \leq \rho^{\star}.
    \end{equation}
    If we need to emphasize the values $\nu$ and $\rho^{\star}$, we also speak of~\eqref{eq:meanrho} for $\nu$ and~\eqref{eq:meanrho_expectedReturn} for $\rho^{\star}$.
    
    Section~\ref{sec:rhoarbi} states conditions ensuring the existence of solutions of~\eqref{eq:meanrho} and~\eqref{eq:meanrho_expectedReturn}. In Section~\ref{sec:ellipticalReturns}, we specify these findings to the situation of elliptically distributed returns.

\subsection{$\rho$-arbitrage}\label{sec:rhoarbi}
    
Note that a solution to the classical Markowitz portfolio selection problem exists. In contrast, the existence of solutions to~\eqref{eq:meanrho} or~\eqref{eq:meanrho_expectedReturn} is not guaranteed; cf.~\cite{khancoherent,khanstar}. The existence of solutions is closely related to the concept of $\rho$-arbitrage.

\begin{definition}\label{defi:relativeRhoArbitrage} 
	Let $\rho$ be a risk measure and $J\subseteq I$. We say that the market $(S_0,S)$ admits $\rho$-\textit{arbitrage} (resp.~\textit{strong} $\rho$-\textit{arbitrage}) for $J$, if there exists a sequence $(\pi_n)_n \subseteq J$ satisfying the following two properties:
	\begin{enumerate}
		\item[(i)] $\mathbb{E}[X_{\pi_n}]\rightarrow \infty$ as $n\rightarrow\infty$; and,
		\item[(ii)] $\rho(X_{\pi_n})\leq \rho(0)$ holds for all $n\in\mathbb{N}$ (resp.~$\rho(X_{\pi_n})\rightarrow -\infty$ as $n\rightarrow\infty$).
	\end{enumerate} 
    In case of $J=I$, we simply speak of (strong) $\rho$-arbitrage.
\end{definition}

In case of an adjusted risk measure $\adjustedRiskMeasure$, a sufficient condition for (strong) \(\adjustedRiskMeasure\)-arbitrage is obtained in terms of unbounded sequences of trading strategies lying in the asymptotic cone~$I^{\infty}$.

\begin{proposition}\label{prop:strongarbitragerepresentation} 
    The following statements are equivalent:
        \begin{enumerate}[(a)]
            \item[(a)] The market admits strong $\adjustedRiskMeasure$-arbitrage for $I^\infty$.
            \item[(b)] There exists $\pi\in I^{\infty}$ with $\mathbb{E}[X_\pi] = 1$ and $\sup\limits_{p\in \dom(g)}\rho_{p}(X_\pi)<0$.
        \end{enumerate}
        In particular, (b) implies that the market admits strong $\adjustedRiskMeasure$-arbitrage.
\end{proposition}

\begin{proof}
        First note that by applying  Proposition~\ref{prop:asymptoticacc}, condition (b) is equivalent to  
        \[
            \inf\big\{\adjustedRiskMeasure^\infty(X_\pi)\,\big|\,\pi\in I^\infty, \mathbb{E}[X_\pi]=1\big\}<0.
        \]
        Then, let us prove that this holds if and only if the market admits strong $\adjustedRiskMeasure^\infty$-arbitrage for $I^\infty$. Assume first that the market admits strong $\adjustedRiskMeasure^\infty$-arbitrage for $I^\infty$. This implies the existence of a trading strategy $\pi\in I^\infty$ with $\mathbb{E}[X_\pi]=\nu>0$ and $\adjustedRiskMeasure^\infty(X_\pi)<0$. Set $\pi^{\prime} = \pi / \nu\in I^\infty$ and note that $\mathbb{E}[X_{\pi^{\prime}}]=1$, hence 
        \[
            \inf\big\{\adjustedRiskMeasure^\infty(X_\pi)\,\big|\,\pi\in I^\infty, \mathbb{E}[X_\pi]=1\big\}\leq\adjustedRiskMeasure^\infty(X_{\pi^{\prime}})=\frac{\adjustedRiskMeasure^\infty(X_{\pi})}{\nu}<0.
        \]
        Next, we assume that 
        \[
            \inf\big\{\adjustedRiskMeasure^\infty(X_\pi)\,\big|\,\pi\in I^\infty, \mathbb{E}[X_\pi]=1\big\}<0,
        \]
        i.e.,~there exists a portfolio $\pi\in I^{\infty}$ with $\mathbb{E}[X_\pi]=1$ and $\adjustedRiskMeasure^\infty(X_\pi)<0$. Thus, by making use of the positive homogeneity of $\adjustedRiskMeasure^\infty$ and considering the sequence $(n\pi)_n\subseteq I^\infty$, we obtain that the market admits strong $\adjustedRiskMeasure^\infty$-arbitrage for $I^{\infty}$.\footnote{This part of the proof follows a similar argumentation as the one for the case of $I=\mathbb{R}^d$ in~\cite[Theorem 3.18]{khancoherent}.}
                
        It remains to show that $\adjustedRiskMeasure^\infty$-arbitrage for $I^{\infty}$ is equivalent to (a), for which we first assume that strong $\adjustedRiskMeasure^\infty$-arbitrage for $I^\infty$ holds. Then, there exists a sequence $(\pi_n)_{n}\subseteq I^{\infty}$ for which
            \[
                \lim_{n\rightarrow\infty} \mathbb{E}[X_{\pi_n}]=\infty\quad \text{and}\quad \lim_{n\rightarrow\infty} \adjustedRiskMeasure(X_{\pi_n}) = -\infty\quad \text{hold}.
            \]
            Therefore, Equation~\eqref{eq:inequalityAsymptoticFunctional} implies that $\adjustedRiskMeasure-\adjustedRiskMeasure(0)\leq\adjustedRiskMeasure^\infty$. By $\adjustedRiskMeasure(0)$ being finite, because of our assumption that $g$ is bounded on its effective domain, it holds that 
            \[
                -\infty\leq \Big(\lim_{n\rightarrow\infty}\rho(X_{\pi_n})\Big) - \adjustedRiskMeasure(0) \leq \lim_{n\rightarrow\infty}\rho^{\infty}(X_{\pi_n}) = -\infty,
            \]
            and hence,~$\lim_{n\rightarrow\infty}\rho(X_{\pi_n})=-\infty$. Thus, (a) holds. 
            
            Finally, assume (a) holds, which means that there exists a sequence $(\pi_n)_n\subset I^\infty$ with $\mathbb{E}[X_{\pi_n}]\rightarrow\infty$ and $\adjustedRiskMeasure(X_{\pi_n})\rightarrow -\infty$ as $n\rightarrow\infty$. Moreover, for all $n\in\mathbb{N}$ we have
        \begin{align*}
            \adjustedRiskMeasure(X_{\pi_n}) = \sup_{p\in[0,1]}\{\rho_p(X_{\pi_n})-g(p)\}\geq \sup\limits_{p\in \dom(g)}\{\rho_p(X_{\pi_n})-g(p)\}.
        \end{align*}
        So, by $g$ being bounded on $\dom(g)$ and $\adjustedRiskMeasure(X_{\pi_n})\rightarrow -\infty$, we obtain that $\sup\limits_{p\in \dom(g)}\rho_p(X_{\pi_n})\rightarrow -\infty$ as $n\rightarrow \infty$. By Proposition~\ref{prop:asymptoticacc}, the claim follows.
\end{proof}

In the previous proof we showed that under the assumptions of  Proposition~\ref{prop:strongarbitragerepresentation}, strong \(\adjustedRiskMeasure\)-arbitrage for $I^\infty$ is equivalent to strong \(\adjustedRiskMeasure^\infty\)-arbitrage for $I^\infty$. Analogously, under the same assumptions, strong $\adjustedRiskMeasure$-arbitrage for $I$ holds iff strong $\adjustedRiskMeasure^{\infty}$-arbitrage for $I$ holds. However, if $g$ is not bounded on its effective domain, then this equivalence can break down, see~\cite[Remark 5.16]{khanstar} for an adjusted ES and $I=\mathbb{R}^d$.

We are also not allowed to substitute condition (a) in Proposition~\ref{prop:arbitragerepresentation} by strong $\adjustedRiskMeasure$-arbitrage (for $I$). This can be crucial if $I\neq I^\infty$, because then strong $\adjustedRiskMeasure$-arbitrage does not need to imply strong $\adjustedRiskMeasure$-arbitrage for $I^{\infty}$, as the following example shows. 

\begin{example}
    Let $r=0$, $d=2$ and set 
    \[
        I=\big\{\pi\in\mathbb R^2\,\big|\,\pi_1\geq 0\ \text{and} \ \pi_2\in[0,\sqrt{\pi_1}]\big\}.
    \]
    Note, $I$ is closed and star-shaped. For the return distributions, we make the following assumptions:
    \begin{align*}
        &\mathbb{P}(R^1=1,R^2=2)=0.95,\ \mathbb{P}(R^1= 2/3,R^2=1)=0.04,\ \mathbb{P}(R^1=-1,R^2=-1)=0.01.
    \end{align*}
    Then, for some $\adjc>0$, we consider the following adjusted VaR-ES:
    \[
    \text{VE}^{\adjc,0}_{1.5\%,2.5\%}(X_\pi)
    =
    \max\left\{
    \operatorname{VaR}_{1.5\%}(X_\pi)-\adjc,\,
    \operatorname{ES}_{2.5\%}(X_\pi)
    \right\}.
    \]
    We calculate $\VaR_{1.5\%}(X_\pi)=-\frac23\pi_1-\pi_2$ and $\ES_{2.5\%}(X_\pi)=-\frac15\pi_2$, from which we get
    \[
        \text{VE}^{\adjc,0}_{1.5\%,2.5\%}(X_\pi)
        =
        \max\left\{
            -\frac23\pi_1-\pi_2-\adjc,\,
            -\frac15\pi_2
        \right\}.
    \]
    Now consider the sequence $(\pi_k)_k=\big((k^2,k)\big)_k\subseteq I$.
    We obtain
    \[
        \lim_{k\rightarrow\infty}\text{VE}^{\adjc,0}_{1.5\%,2.5\%}(X_{\pi_k})
        =
        \lim_{k\rightarrow\infty}\max\left\{
            -\frac23 k^2-k-\adjc,\,
            -\frac15k
        \right\}=-\infty.
    \]
    On the other hand,
    \[
        \mathbb E[X_{\pi_k}]
        =
        \frac{29}{30}k^2+\frac{193}{100}k
        \to \infty\quad \text{as } k\rightarrow \infty.
    \]
    Hence, the market admits strong
    $\text{VE}^{\adjc,0}_{1.5\%,2.5\%}$-arbitrage.

    The recession cone of $I$ can be calculated as $I^\infty=\{(a,0)^{\intercal}\,|\,a\geq0\}.$ In particular, the only unit vector in $I^\infty$ is $l=(1,0)^{\intercal}$. Along this direction we have $\VaR_{1.5\%}(X_{tl})=-\frac23t,$ $\ES_{2.5\%}(X_{tl})=0.$ Thus, we have
    \[
        \text{VE}^{\adjc,0}_{1.5\%,2.5\%}(X_{td})
        =\max\left\{-\frac23t-\adjc,0\right\}=0,\quad t\geq 0.
    \]
    So, there does not exist a
    $\pi\in I^\infty$ on the unit circle such that
    $\text{VE}^{\adjc,0}_{1.5\%,2.5\%}(X_\pi)<0$. This shows that strong $\adjustedRiskMeasure$-arbitrage does not imply strong $\adjustedRiskMeasure$-arbitrage for $I^{\infty}$ in general.
\end{example}

    \begin{proposition}\label{prop:arbitragerepresentation}
        Assume there exists $\rho_p\in\mathcal{P}$ for some $p\in\dom(g)$ being sensitive to large expected losses for $\mathcal{X}$ and that every $\rho_p\in\mathcal{P}$ satisfies the Fatou property on $\mathcal{X}$. The following statements are equivalent:
        \begin{enumerate}[(a)]
            \item The market admits $\adjustedRiskMeasure$-arbitrage for $I^\infty$.
            \item There exists $\pi\in I^{\infty}$ with $\mathbb{E}[X_\pi] = 1$ and $\sup\limits_{p\in \dom(g)}\rho_{p}(X_\pi)\leq 0$.
        \end{enumerate}
        In particular, (b) implies that the market admits $\adjustedRiskMeasure$-arbitrage.
     \end{proposition}
    
    \begin{proof}
    First, assume (a) is satisfied, i.e.,~there exists a sequence
    $(\pi_n)_{n}\subseteq I^\infty$ such that $\mathbb E[X_{\pi_n}]\rightarrow \infty$ and $\adjustedRiskMeasure(X_{\pi_n})
        \leq\adjustedRiskMeasure(0)$ for all $n\in\mathbb N$. By $\pi\mapsto\mathbb E[X_\pi]$ being continuous
    and linear it holds that $\|\pi_n\|_d\to\infty$. Define $\widetilde\pi_n\coloneqq   \frac{\pi_n}{\|\pi_n\|_d}$ and note that $\|\widetilde\pi_n\|_d=1$ as well as     $\widetilde\pi_n\in I^\infty$.
    By compactness of the unit sphere and closedness of
    $I^\infty$, there exists a convergent subsequence, which we denote by brevity also as $(\widetilde\pi_n)_n$, satisfying
    \[
        \widetilde\pi_n\to\pi^{\star}
        \in I^\infty,
        \quad\text{with } 
        \|\pi^{\star}\|_d=1.
    \]
    For every $p\in\dom(g)$, by positive homogeneity of $\rho_p$, it follows that
    \[\rho_p(X_{\widetilde\pi_n})=\frac{1}{\|\pi_n\|_d}\rho_p(X_{\pi_n})\leq
            \frac{g(p)+\adjustedRiskMeasure(0)}{\|\pi_n\|_d}.
    \]
    Since $g$ is bounded on its effective domain and
    $\|\pi_n\|_d\to\infty$ as $n\rightarrow \infty$, we conclude that 
    \[
        \limsup\limits_{n\to\infty}
        \rho_p(X_{\widetilde\pi_n})\leq0.
    \]
    Hence, by $\rho_p$ satisfying the Fatou property on $\mathcal{X}$, we obtain
    \[
        \rho_p(X_{\pi^{\star}})\leq\liminf_{n\to\infty}\rho_p(X_{\widetilde\pi_n})\leq 0.
    \]
    This shows that $\sup\limits_{p\in\dom(g)}\rho_p(X_{\pi^{\star}})\leq0.$ It remains to prove that
    $\mathbb E[X_{\pi^{\star}}]>0$.
    By $\mathbb E[X_{\widetilde\pi_n}]>0$ for large enough $n$, we have $\mathbb E[X_{\pi^{\star}}]\geq0.$   Suppose that $\mathbb E[X_{\pi^{\star}}]=0$.
    Since $\|\pi^{\star}\|_d=1$ and the market is
    non-redundant, we have
    $X_{\pi^{\star}}\neq0$.
    In particular, since for some $p_0\in\dom(g)$, $\rho_{p_0}$ is sensitive to
    large expected losses, there exists $\lambda_0>0$
    such that
    \[
        \rho_{p_0}(\lambda X_{\pi^{\star}})>0
        \quad\text{for all}\quad \lambda>\lambda_0.
    \]
    On the other hand, positive homogeneity and
    $\rho_{p_0}(X_{\pi^{\star}})\leq0$ imply that
    \[
        \rho_{p_0}(\lambda X_{\pi^{\star}})
        =
        \lambda\rho_{p_0}(X_{\pi^{\star}})
        \leq0
        \quad\text{for all}\quad \lambda>0,
    \]
    contradicting the statement before. Consequently $\mathbb E[X_{\pi^{\star}}]>0.$ Finally, set $\pi:=\frac{\pi^{\star}}{\mathbb E[X_{\pi^{\star}}]}\in I^\infty$. Then, $\mathbb E[X_\pi]=1$ and $\sup\limits_{p\in\dom(g)}\rho_p(X_\pi)\leq 0$.
    Thus, (b) holds.

    Finally, assume (b), that is, there exists $\pi\in I^\infty$ with $\mathbb E[X_\pi]=1$ such that $\sup\limits_{p\in\dom(g)}\rho_p(X_\pi)\leq0$. Since $I^\infty$ is a cone, it holds that
    $(n\pi)_{n}\subseteq I^\infty$.
    Moreover, $\mathbb E[X_{n\pi}]=n\to\infty.$ In addition, by positive homogeneity of each $\rho_p\in\mathcal{P}$, we obtain that
    \[\adjustedRiskMeasure(X_{n\pi})=\sup_{p\in\dom(g)}\big\{n\rho_p(X_\pi)-g(p)\big\}\leq\sup_{p\in\dom(g)}\{-g(p)\}=\adjustedRiskMeasure(0), 
    \]
    showing that the market admits $\adjustedRiskMeasure$-arbitrage for
    $I^\infty$, i.e.,~(a) holds.
\end{proof}    

    At first glance the conditions derived in Propositions~\ref{prop:strongarbitragerepresentation} and~\ref{prop:arbitragerepresentation} seem rather technical. We illustrate these results by first discussing what happens if $I$ is bounded in Corollary~\ref{cor:boundedRestrictionsNoCosts} and state examples for the recession cone of $I$. Afterwards, we derive conditions to identify adjusted VaR-ES-arbitrage in Corollary~\ref{cor:missingStrongRhoArbitrage}.

    \begin{corollary}\label{cor:boundedRestrictionsNoCosts}
        If $I$ is bounded, then the market does not admit $\adjustedRiskMeasure$-arbitrage.
    \end{corollary}
    \begin{proof}
        Boundedness of $I$ rules out $\rho$-arbitrage, as this would require a sequence $(\pi_n)_n\subseteq I$ such that
        $\mathbb{E}[X_{\pi_n}]\to\infty$. However, since $I$ is bounded, there exists a constant $M>0$ such that $\|\pi_n\|_d\leq M$ for all $n\in\mathbb{N}$, and thus by the Cauchy-Schwarz inequality it holds that
        \[
            \mathbb{E}[X_{\pi_n}]\leq M \max\Big\{\Big|\mathbb{E}\big[R^{1}-r\big]\Big|,\dots,\Big|\mathbb{E}\big[R^{d}-r\big]\Big|\Big\}<\infty,\quad n\in\mathbb{N}.
        \]
        This shows that the market cannot admit $\adjustedRiskMeasure$-arbitrage.
    \end{proof}

\begin{figure}[htbp]
    \centering
    \begin{subfigure}[t]{0.45\textwidth}
        \centering
        \includegraphics[width=\linewidth]
            {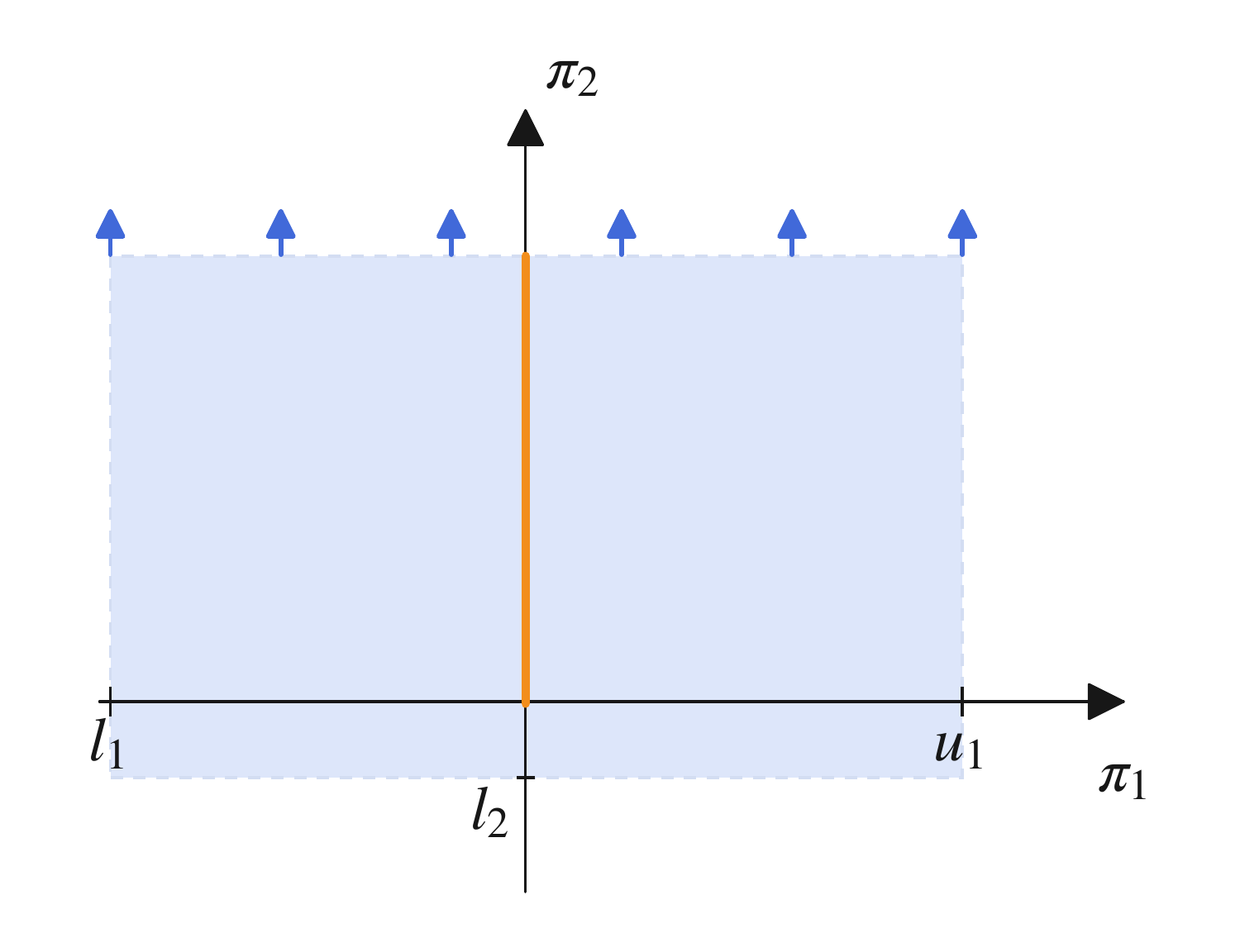}
        \caption{$I=[l_1,u_1]\times[l_2,\infty)$ with $l_1,l_2, u_1\in\mathbb{R}$. Then, the asymptotic cone is
        $I^\infty=\{0\}\times[0,\infty)$.}
        \label{fig:asymptotic-cone-a}
    \end{subfigure}
    \hfill
    \begin{subfigure}[t]{0.45\textwidth}
        \centering
        \includegraphics[width=\linewidth]
            {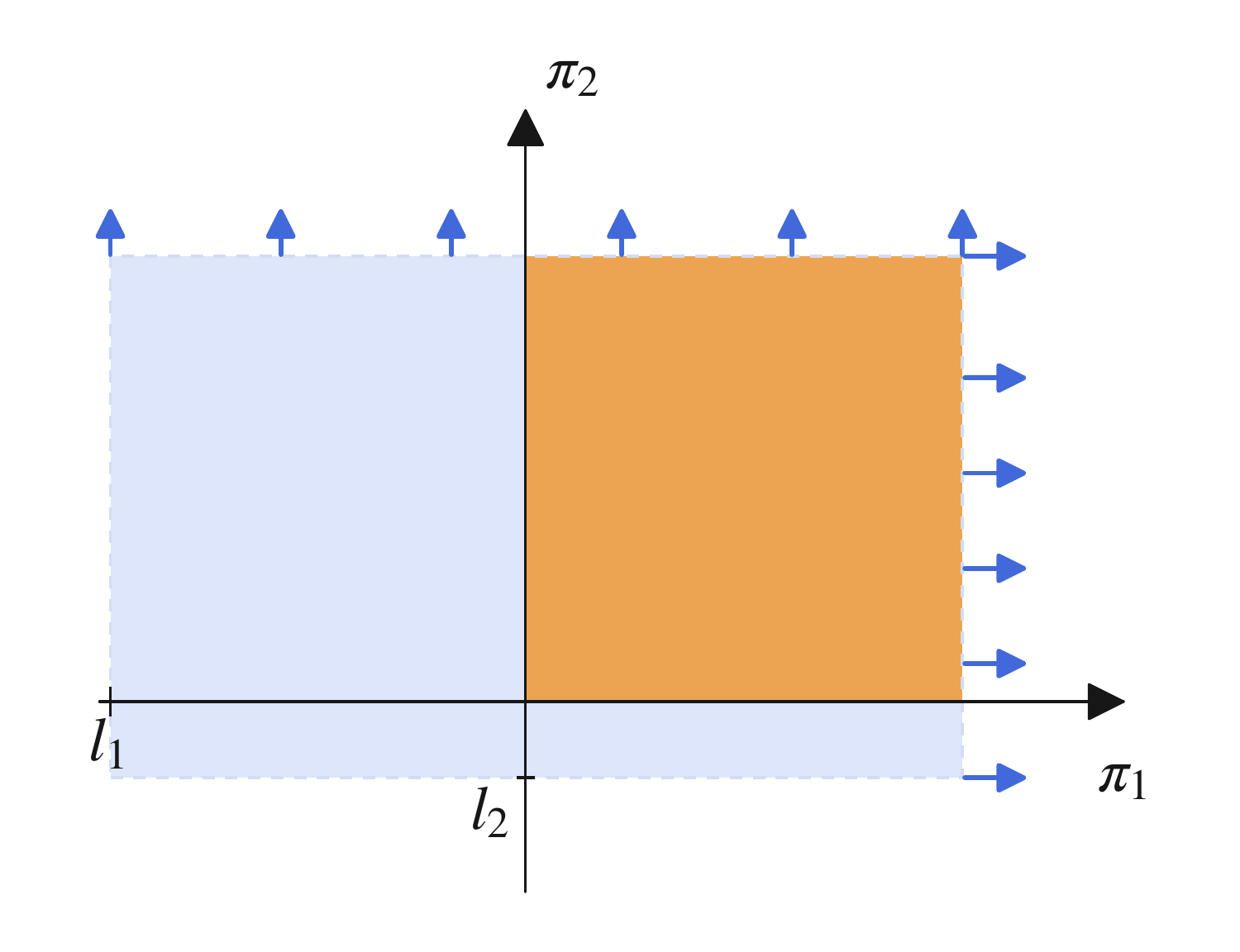}
        \caption{$I=[l_1,\infty)\times[l_2,\infty)$ with $l_1,l_2\in\mathbb{R}$. Then, the asymptotic cone is~$I^\infty=[0,\infty)\times[0,\infty)$.}
        \label{fig:asymptotic-cone-b}
    \end{subfigure}
    \caption{\footnotesize{Exemplified situations for the sets $I$ (blue) and $I^\infty$ (orange).}}
    \label{fig:asympcone}
\end{figure}

    Corollary~\ref{cor:boundedRestrictionsNoCosts} refers to the situation in which  trading in assets is restricted. 
    Consider for example, the set $$I = \left\{\pi\in\mathbb R^d \,\middle|\,
    l_i\leq \pi_i\leq u_i,\ i=1,\dots,d\right\},$$ where \(l_1,\dots,l_d\in[-\infty,0]\) and \(u_1,\dots,u_d\in[0,\infty]\). Its asymptotic cone is given by $$I^\infty = \left\{\pi\in\mathbb R^d \,\middle|\,
    l_i'\leq \pi_i\leq u_i',\ i=1,\dots,d\right\},$$ where
    \[
    l_i'=
    \begin{cases}
    -\infty,& l_i=-\infty,\\
    0,& l_i>-\infty,
    \end{cases}
    \qquad
    u_i'=
    \begin{cases}
    \infty,& u_i=\infty,\\
    0,& u_i<\infty.
    \end{cases}
    \]
    Figure~\ref{fig:asympcone} illustrates the situation of two risky assets. In the
    left panel, only the position in the second risky asset can be increased without bound, whereas in the right panel, both risky assets can be increased without bound.

Note, strong $\rho$-arbitrage implies $\rho$-arbitrage. However, the converse implication does not hold in general. For an adjusted VaR-ES, we equivalently characterize this situation explicitly, under the assumption that $I$ is a closed cone.

\begin{corollary}\label{cor:missingStrongRhoArbitrage}
    Let $I$ be a closed cone, $p,q\in(0,1)$ with $p<q$ and $\adjc,\adjd\in\mathbb{R}$. Then the market does not admit (resp.~strong) $\adjVaRESwithParameters$-arbitrage iff for all $\pi \in I$ with $\mathbb{E}[X_\pi]=1$ it holds $$\max\{\VaR_p(\pi^{\intercal}R),\ES_q(\pi^{\intercal}R)\}\ > (\text{resp. }\geq)\ -r (\pi^{\intercal}\mathbf{1}).$$
\end{corollary}

    \begin{proof}
        The adjusted VaR-ES satisfies the conditions in Proposition~\ref{prop:fatou}. Furthermore, every $\rho_p\in\mathcal{P}$ is  positively homogeneous, $g$ is bounded on its effective domain and $I=I^\infty$. Hence, the result is a direct consequence of our Propositions~\ref{prop:strongarbitragerepresentation} and~\ref{prop:arbitragerepresentation}. 
    \end{proof}

    We now illustrate Corollary~\ref{cor:missingStrongRhoArbitrage} in a
    one-dimensional market with $\mu_1>r$, where $\log(R^1+1)\sim \mathcal{N}(m,\sigma_1^2)$ for
    $m\in\mathbb{R}$ and $\sigma_1>0$, i.e.,~$1+R^{1}$ is lognormally distributed, which will serve as our benchmark case in Section~\ref{sec:scalarization} below.

\begin{figure}[h]
    	\begin{center}
    		\includegraphics[scale=0.4]{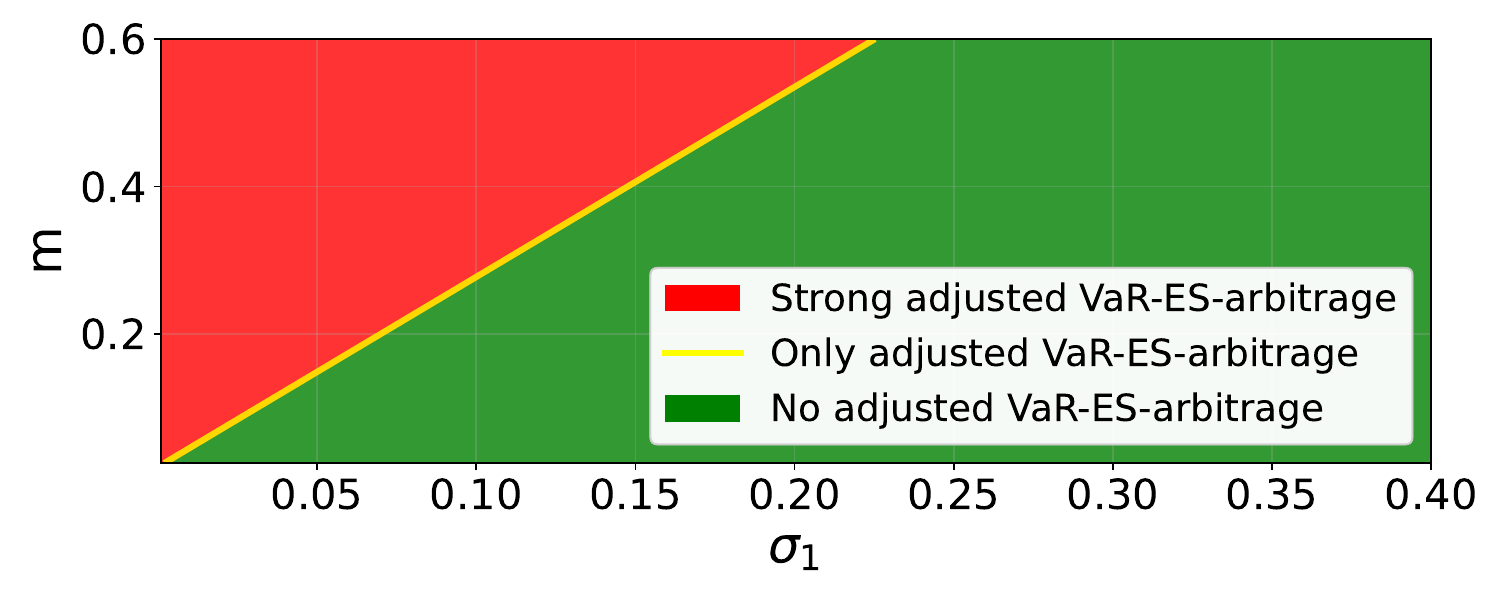}
    	\end{center}
    	\caption{\footnotesize{Illustration of different $\text{VE}^{\adjc,\adjd}_{0.5\%,2.5\%}$- arbitrage regions for $r=2\%$ in dependence of the parameters $m$ and $\sigma_1$.}}
    	\label{fig:arbiexplot}
    \end{figure}

    \begin{example}
        Let $d=1$, $I=\mathbb{R}$, $p,q\in(0,1)$ with $p<q$ and $\adjc,\adjd\in\mathbb{R}$. Assume that $\log(R^1+1)\sim \mathcal{N}(m,\sigma_1^2)$ with $m\in\mathbb{R}$, $\sigma_1>0$ and $\mu_1>r$. Then, it holds that $\VaR_p(R^1+1)=-\exp(m+\sigma_1\Phi^{-1}(p))$ and 
        \[
            \ES_q(R^1+1)=-\exp(m+0.5\sigma_1^2)\frac{\Phi(\Phi^{-1}(q)-\sigma_1)}{q}.
        \]
        Thus, our Corollary~\ref{cor:missingStrongRhoArbitrage} shows that, depending on the relation between 
        \[
            \max\bigg\{1-\exp\big(m+\sigma_1\Phi^{-1}(p)\big),1-\exp(m+0.5\sigma_1^2)\frac{\Phi(\Phi^{-1}(q)-\sigma_1)}{q}\bigg\}
        \]
        and $-r$, there is either strong $\adjVaRESwithParameters$-arbitrage, $\adjVaRESwithParameters$-arbitrage without strong $\adjVaRESwithParameters$-arbitrage, or neither. Figure~\ref{fig:arbiexplot} illustrates these cases as a function of the parameters $m$ and $\sigma_1$ for $p=0.5\%$, $q=2.5\%$ and $r=2\%$.
    \end{example}

    Now we are ready to state our main result of this section, which provides an equivalent condition for the existence of solutions to problems~\eqref{eq:meanrho} and~\eqref{eq:meanrho_expectedReturn}. The proof follows the argument of~\cite[Theorem 3.20]{khanstar}, with suitable modifications to accommodate the case $I\neq\mathbb{R}^{d}$. The proof is shifted to Appendix~\ref{sec:proofsSectionArbitrage}. For brevity, we also define the sets
    \[
        \mathcal V_I
        :=
        \Big\{
            \nu\geq0\,\Big|\,
            \exists\,\pi\in I
            \text{ such that }
            \mathbb E[X_\pi]\geq\nu
            \text{ and }
            \adjustedRiskMeasure(X_\pi)<\infty
        \Big\}
    \]
    and
    \[
        \mathcal R_I
        :=
        \Big\{
            \rho^\star\in\mathbb R\,\Big|\,
            \exists\,\pi\in I
            \text{ such that }
            \adjustedRiskMeasure(X_\pi)\leq\rho^\star
        \Big\}.
    \]

    \begin{theorem}\label{thm:solutions}
    Assume there exists $\rho_p\in\mathcal{P}$ for some $p\in\dom(g)$ being sensitive to large expected losses for $\mathcal{X}$, and every $\rho_p\in\mathcal{P}$ satisfies the Fatou property on $\mathcal{X}$. The following statements are equivalent:
    \begin{enumerate}[(a)]
        \item The market does not admit
        $\adjustedRiskMeasure$-arbitrage.
        \item For every $\nu\in\mathcal V_I$, 
        \eqref{eq:meanrho} admits a solution, and for every
        $\rho^\star\in\mathcal R_I$, 
        \eqref{eq:meanrho_expectedReturn} admits a solution.
    \end{enumerate}
\end{theorem}

\subsection{$\rho$-arbitrage for elliptically distributed returns}\label{sec:ellipticalReturns}

In this section, we state tailor-made results for the case of elliptically distributed returns. Additionally, we assume for this subsection that $I$ is a closed cone. Let us first recall the definition of an elliptical distribution.

    \begin{definition}
        Assume a $d$-dimensional random vector $X$, $\mu\in\mathbb{R}^d$, a positive semi-definite matrix $\Sigma\in\mathbb{R}^{d\times d}$ and a map $\psi:[0,\infty)\rightarrow \mathbb{R}$. If the characteristic function of $X-\mu$ is $\phi_{X-\mu}(t)=\psi(t^T\Sigma t)$ for all $t\in\mathbb{R}^d$, then $X$ is called \textit{elliptically distributed}, which is denoted by $X\sim E(\mu,\Sigma,\psi)$.
    \end{definition}

    For further insights on elliptical distributions, we refer to~\cite{article}. 
    For the remainder of this subsection, we assume that $R\sim E(\mu,\Sigma,\psi)$, where $\Sigma$ is symmetric positive definite and coincides with the covariance matrix of $R$.
    Then, we are allowed to characterize (strong) $\adjustedRiskMeasure$-arbitrage in terms of the Sharpe ratio. 

    \begin{definition}
    	We define the \textit{maximal Sharpe ratio}  as
    	\[
            \SRmax:=\SRmax(\mu,\Sigma)\coloneqq \sup_{\pi\in I\setminus\{\mathbf{0}\}}\frac{\mathbb{E}[X_\pi]}{\sqrt{\Var(X_\pi)}}.
        \]
    \end{definition}

    The proof of the first result is inspired by the ideas in the proof of~\cite[Corollary 3.28]{khancoherent}. It is given in Appendix~\ref{sec:proofsSectionArbitrage}.
    
    \begin{proposition}\label{prop:sharperatio}
    Assume that every $\rho_p\in\mathcal{P}$ is law-invariant and for some $p\in \dom(g)$, $\rho_p$ is sensitive to large expected losses for $\mathcal{X}$ and every $\rho_p\in\mathcal{P}$ satisfies the Fatou property on $\mathcal{X}$. Moreover, assume $Z\sim E(0,1,\psi)$ with $\eta:=\sup\limits_{p\in\dom(g)}\rho_p(Z)>0$. The following statements hold:
    \begin{enumerate}
        \item[(i)] If
        $\SRmax<\eta$, then the market does not admit
        $\adjustedRiskMeasure$-arbitrage.
        \item[(ii)] If
        $\SRmax=\eta$, then the market admits
        $\adjustedRiskMeasure$-arbitrage,
        but no strong $\adjustedRiskMeasure$-arbitrage.
        \item[(iii)] If
        $\SRmax>\eta$, then the market admits strong
        $\adjustedRiskMeasure$-arbitrage.
    \end{enumerate}
\end{proposition}

    For illustration, let us consider the situation of $I=\mathbb{R}$, i.e.,~only one risky asset and no trading restrictions. Furthermore, we assume normally distributed returns \(R\sim\mathcal{N}(\mu,\sigma^2)\) with \(\mu\in \mathbb{R}\) and \(\sigma>0\). The maximal Sharpe ratio is then given by
    \[
    \SRmax(\mu,\sigma^2)=\frac{|\mu-r|}{\sigma}.
    \]
    Hence, if $\mu\rightarrow\infty$ or $\sigma\rightarrow 0$, then Proposition~\ref{prop:sharperatio} shows that  the market admits strong \(\adjustedRiskMeasure\)-arbitrage. An analogous behavior holds when $d>1$, see Corollary~\ref{cor:limitsharpe} in Appendix~\ref{sec:proofsSectionArbitrage}.

\section{Scalarization versus $\varepsilon$-constraint method}\label{sec:scalarization}

The optimization problems~\eqref{eq:meanrho} and~\eqref{eq:meanrho_expectedReturn} fall in the class of $\varepsilon$-constraint methods, which are regularly applied in economics, see e.g.,~\cite{ferreira2021mean,WHITE1998457}. They allow us to find Pareto-optimal solutions for corresponding multi-objective optimizations, as we point out next. In addition, we compare them to the scalarization approach, which is another methodology to calculate Pareto-optimal solutions. 

Motivated by the results in the previous section, we assume that the market does not admit $\rho$-arbitrage for the chosen risk measure $\rho$.

\subsection{Efficient portfolios and scalarization}

    Let us first recall the definition of efficient portfolios, which are closely related to solutions of~\eqref{eq:meanrho} and~\eqref{eq:meanrho_expectedReturn}.
    \begin{definition}
        Let $\rho$ be a risk measure. A trading strategy $\pi\in I$ is called
        $\rho$-\textit{efficient} if $\mathbb{E}[X_\pi]\geq 0$ and $\rho(X_{\pi})<\infty$ and there exists no $\xi\in I$ such that $\mathbb{E}[X_\pi]\leq \mathbb{E}[X_\xi]$ and $\rho(X_\pi)\geq \rho(X_\xi)$, with at least one inequality being strict.
    \end{definition}
    
    It is important to note that, a solution to~\eqref{eq:meanrho} for a given $\nu$ does not yield an efficient portfolio in general. However, by~\cite[Proposition 4.3]{scala}, every $\adjustedRiskMeasure$-efficient
    portfolio solves~\eqref{eq:meanrho} for some~$\nu\geq 0$:
    \begin{align}
        \label{effi}
        \Big\{
            \pi\in I
            \,\Big|\,
            \pi\text{ is }\adjustedRiskMeasure\text{-efficient}
        \Big\}
        \subseteq
        \Big\{
            \pi\in I
            \,\Big|\,
            \exists\,\nu\geq 0
            \text{ such that }\pi\text{ solves }\eqref{eq:meanrho} \text{ for }\nu
        \Big\}.
    \end{align}
    
    The following example shows that the previous inclusion can indeed be strict. 

    \begin{example}    
        Let $I=\big\{\pi\in[0,1]^2\,\big|\, \pi_1+\pi_2\leq 1\big\}$ and $r=0$. Assume that
        \[
            \mathbb{P}\Big(R=(-1,-1)^{\intercal}\Big)=0.001,
            \quad
            \mathbb{P}\Big(R=(1,1)^{\intercal}\Big)=0.005,
            \quad
            \mathbb{P}\Big(R=(2,4)^{\intercal}\Big)=0.994.
        \]
        Let us use $\text{VE}^{0,-0.6}_{0.5\%,2.5\%}$ in~\eqref{eq:meanrho} for $\nu=2.986$. Then, note that an alternative representation for $I$ is the following:
        \[
            I = \big\{\theta(1-\lambda,\lambda)^{\intercal}\,\big|\, \lambda,\theta\in[0,1]\big\}.\footnote{Indeed, choose $\theta = \pi_1+\pi_2$ and $\lambda = \frac{\pi_2}{\pi_1+\pi_2}$.}
        \]
        Therefore, for $\pi = \theta(1-\lambda,\lambda)^{\intercal}$ with $\lambda,\theta\in[0,1]$, we obtain 
        \[
            \mathbb{E}[X_\pi]=\theta(1.992+1.988\lambda).
        \]
        By this equation, we get that $\mathbb{E}[X_\pi]\geq 2.986$ is equivalent to $\lambda\in[0.5,1]$ and $\theta\geq \frac{2.986}{1.992 + 1.988\lambda}$. In this case, it holds that
        \[
        \text{VE}^{0,-0.6}_{0.5\%,2.5\%}(X_\pi)=\max\{-\theta,-\theta(1.68+1.52\lambda)+0.6\}=-\theta.
        \]
        Thus, a solution of~\eqref{eq:meanrho} is obtained for $\theta=1$ and every $\lambda\in[0.5,1]$ such that $\mathbb{E}[X_\pi]\geq 2.986$. In particular, $\pi^\star=(0.5,0.5)^{\intercal}$ solves~\eqref{eq:meanrho} for $\nu = 2.986$,
        but is not $\text{VE}^{0,-0.6}_{0.5\%,2.5\%}$-efficient, because it is, e.g.,~dominated by $\pi^{\star\star}=(0,1)^{\intercal}$, for which we have $\mathbb{E}[X_{\pi^\star}]=2.986<3.98
            =\mathbb{E}[X_{\pi^{\star\star}}]$ and~$\text{VE}^{0,-0.6}_{0.5\%,2.5\%}(X_{\pi^{\star\star}}) = -1$.
    \end{example}

    Hence, solving~\eqref{eq:meanrho} alone is not enough to obtain a $\adjustedRiskMeasure$-efficient portfolio. However, if a portfolio solves~\eqref{eq:meanrho} for some $\nu$ and~\eqref{eq:meanrho_expectedReturn} for some $\rho^{\star}$, then by~\cite[Theorem 4.5]{scala}, it is also $\adjustedRiskMeasure$-efficient, i.e.,
     \begin{align*}
         \Big\{\pi\in I \,\Big|\, \pi\text{ is }\adjustedRiskMeasure\text{-efficient}\Big\}
        =
        \Big\{\pi\in I \,\Big|\,
        \exists\,\nu\geq0\ \exists \rho^\star\in\mathbb{R}
        :\pi\text{ solves \eqref{eq:meanrho} for $\nu$ and \eqref{eq:meanrho_expectedReturn} for $\rho^{\star}$}
        \Big\}.
     \end{align*}

    Another possibility to find $\adjustedRiskMeasure$-efficient portfolios is the scalarization approach. In our situation and for weight $\gamma\in(0,1)$ it consists of solving the following optimization problem:
    \begin{equation}\label{eq:scala}
         \begin{array}{c}
             \displaystyle \max_{\pi\in I}\, (1-\gamma)\mathbb{E}[X_\pi] - \gamma\adjustedRiskMeasure(X_\pi).
         \end{array}
     \end{equation}

    Scalarization is often applied in finance, see e.g.,~\cite{rocca2025sensitivity}. By~\cite[Proposition 3.9 (ii)]{scala}, for $\gamma\in(0,1)$, every solution $\pi^{\star}$ of~\eqref{eq:scala} with $\mathbb{E}[X_{\pi^\star}]\geq 0$ is $\adjustedRiskMeasure$-efficient and hence also a solution to~\eqref{eq:meanrho} for some $\nu\geq 0$. 
    
    In Section~\ref{sec:normalEfficient}, we show that, under normally distributed returns, the classical mean-variance approach can be used to calculate all $\adjustedRiskMeasure$-efficient portfolios. To this end, we call a portfolio $\pi\in I$ \textit{variance-efficient}, if
    $\mathbb{E}[X_\pi]\geq 0$ and there is no $\xi\in I$ such that
    $\mathbb{E}[X_\pi]\leq \mathbb{E}[X_\xi]$ and
    $\operatorname{Var}(X_\pi)\geq \operatorname{Var}(X_\xi)$,
    with at least one inequality being strict. Since the classical mean-variance approach is well established in the literature, we subsequently turn to models with non-normally distributed returns in Section~\ref{sec:lognormalEfficient}.    

    \subsection{Normally distributed returns}\label{sec:normalEfficient}
    
    In this subsection, we assume $R\sim \mathcal{N}(\mu,\Sigma)$ with $\Sigma\in\mathbb{R}^{d\times d}$ being a symmetric, positive definite matrix. For $I=\mathbb{R}^d$, by using an ES or a VaR (with level below~$0.5$) as adjusted risk measure, the solutions of~\eqref{eq:meanrho} for some $\nu\geq 0$ are variance-efficient, see~\cite{ESopti,ALEXANDER20021159}, i.e.,~all ES- and VaR-efficient portfolios can be calculated by solving a mean-variance approach. The following result establishes that this observation also holds for  adjusted VaR-ES-efficient portfolios.

    \begin{proposition}\label{prop:effinormal}
        Let $q\in(0,0.5)$, $p\in(0,q)$ and $\adjc,\adjd\in\mathbb{R}$. Then, by using $\adjustedRiskMeasure = \adjVaRESwithParameters$, every solution $\pi^{\star}$ of~\eqref{eq:meanrho} for $\nu\geq0$ and every solution $\pi^{\star\star}$ of~\eqref{eq:scala} for $\gamma\in(0,1)$ satisfying $\mathbb{E}[X_{\pi^{\star\star}}]\geq0$ is variance-efficient.
    \end{proposition}
    
    \begin{proof}
        For brevity, we write, for $\pi\in I$, $\mu_\pi=\mathbb{E}[X_\pi]$ and
        $\sigma_\pi=\sqrt{\pi^\top\Sigma\pi}$. Then, it holds that 
        \[
            \adjVaRESwithParameters(X_\pi)=-\mu_\pi+h(\sigma_\pi),
        \]
        where $h(x)=\max\Big\{x\Phi^{-1}(1-p) -\adjc,x\frac{\phi\big(\Phi^{-1}(q)\big)}{q} -\adjd\Big\}$. Consider first a solution $\pi^{\star\star}$ of~\eqref{eq:scala} which satisfies $\mathbb{E}[X_{\pi^{\star\star}}]\geq 0$. Arguing by contradiction, assume that $\pi^{\star\star}$ is not variance-efficient. Then, by $\Sigma$ being positive definite, there exists $\pi\in I$ such that
        $\mu_\pi\geq\mu_{\pi^{\star\star}}$ and
        $\sigma_\pi\leq\sigma_{\pi^{\star\star}}$, with at least one
        inequality being strict. Since $p<0.5$, $h$ is strictly increasing and it holds that
        \begin{align*}
            (1-\gamma)\mathbb{E}[X_\pi]-\gamma\adjVaRESwithParameters(X_\pi)&=\mu_\pi-\gamma h(\sigma_\pi)\\
            &>
            \mu_{\pi^{\star\star}}-\gamma h(\sigma_{\pi^{\star\star}})\\
            &= (1-\gamma)\mathbb{E}[X_{\pi^{\star\star}}]-\gamma\adjVaRESwithParameters(X_{\pi^{\star\star}}),
        \end{align*}
        contradicting that $\pi^{\star\star}$ is a solution of~\eqref{eq:scala} for $\gamma$.
    
        Now assume a solution $\pi^\star$ of~\eqref{eq:meanrho} for $\nu\geq 0$. By analogous arguments, there exists $\pi\in I$ with
        \[
            \adjVaRESwithParameters(X_{\pi})=-\mu_{\pi}+h(\sigma_{\pi})
            <
            -\mu_{\pi^\star}+h(\sigma_{\pi^\star}) = \adjVaRESwithParameters(X_{\pi^{\star}}),
        \]
        which then contradicts that $\pi^\star$ is a solution of~\eqref{eq:meanrho} for $\nu$.
    \end{proof}

    However, variance-efficient portfolios are not $\adjVaRESwithParameters$-efficient in general, i.e.,~\eqref{eq:meanrho} and~\eqref{eq:scala} may rule out portfolios that are variance-efficient, as the following example shows.
    
    \begin{example}
        Let $I=\big\{\pi\in[0,1]^2\,\big|\,\pi_1+\pi_2\leq 1\big\}$ and $r=0$. Furthermore, assume $Z_1,Z_2\sim\mathcal{N}(0,1)$ being independent. Set $R^1=1+Z_1$ and $R^2=2+Z_2$, for which we then obtain that
        \[
            \mathbb{E}[X_\pi]
            =\pi_1+2\pi_2\quad\text{and}\quad\text{Var}(X_\pi)
            =(\pi_1)^2+(\pi_2)^2,\quad \pi\in I.
        \]
        Consider the portfolios $\pi^\star
        =
        \left(0.2,0.4\right)^\intercal$ and $
        \pi^{\star\star}
        =
        (0,1)^\intercal$. Note that for every $\pi\in I$, the Cauchy-Schwarz inequality yields
        \[
            \mathbb{E}[X_\pi]
            =
            \pi_1+2\pi_2
            \leq
            \sqrt{5}\sqrt{\pi_1^2+\pi_2^2}
            =
            \sqrt{5\text{Var}[X_{\pi}]}.
        \]
        Note that for $\pi^{\star}$, this inequality holds with equality, because $\mathbb{E}[X_{\pi^\star}]=1$ and $\text{Var}[X_{\pi^\star}]=0.2$. This implies that no other portfolio $\pi\in I\setminus\{\pi^{\star}\}$ satisfies both $\mathbb{E}[X_\pi]\geq 1$ and $\text{Var}(X_\pi)\leq 0.2$, with at least one of these inequalities being strict. Hence, $\pi^\star$ is variance-efficient. 
        
        Next, for $\pi\in I$ it also holds that
        \[
            \mathbb{E}[X_\pi]
            =
            \pi_1+2\pi_2
            \leq
            2(\pi_1+\pi_2)
            \leq 2,
        \]
        which shows that $\pi^{\star\star}$, for which $\mathbb{E}[X_{\pi^{\star\star}}]=2$, is the only portfolio that admits the maximum expected excess return in $I$. Hence, $\pi^{\star\star}$ is variance-efficient. 
  
        If we now choose for instance $p = 1 - \Phi(1.7) \approx 0.0446$ and $q$ such that $\frac{\phi(\Phi^{-1}(q))}{q}=2$, i.e.,~$q\approx 0.06$, and $\adjc=0$ as well as $\adjd=1-\frac{1.7}{\sqrt{5}}$, then we obtain
        \[
            \adjVaRESwithParameters(X_\pi)
            =
            -\mathbb{E}[X_\pi]
            +
            \max\Bigg\{1.7
                \sqrt{\text{Var}(X_\pi)},\,
                2\sqrt{\text{Var}(X_\pi)}
                -\left(1-\frac{1.7}{\sqrt{5}}\right)
            \Bigg\},\quad \pi\in I.
        \]
        Note that $\text{Var}[X_{\pi^{\star\star}}]=1$. Then, it holds that $\adjVaRESwithParameters(X_{\pi^\star}) =\adjVaRESwithParameters(X_{\pi^{\star\star}}) = -1+\frac{1.7}{\sqrt{5}}$. Then, due to $\mathbb{E}[X_{\pi^{\star}}]<\mathbb{E}[X_{\pi^{\star\star}}]$, $\pi^\star$
        is not $\adjVaRESwithParameters$-efficient.
    \end{example}

    \subsection{Lognormally distributed returns}\label{sec:lognormalEfficient}

    The preceding results rely on the similarity of the formulas for 
    VaR, ES, and variance under normally distributed returns. To move beyond this setting, we next consider a market with lognormally distributed returns, a standard assumption in mathematical finance. Recall that we consider returns $R^i=\frac{S_1^i}{S_0^i}-1$ and not log-returns. Therefore, lognormal asset prices yield lognormal returns.

    A $d$-dimensional random variable $X$ is multivariate lognormally distributed, denoted by $X\sim\LN(\xi,\Sigma)$, where $\xi\in\mathbb{R}^d$ and $\Sigma\in\mathbb{R}^{d\times d}$ is a symmetric, positive definite matrix, if 
    \[
    \log(X):    =\Big(\log(X_1),\dots,\log(X_d)\Big)^{\intercal}\sim\mathcal{N}(\xi,\Sigma).
    \]

\begin{figure}[h]
        \begin{center}
            \includegraphics[scale=0.335]{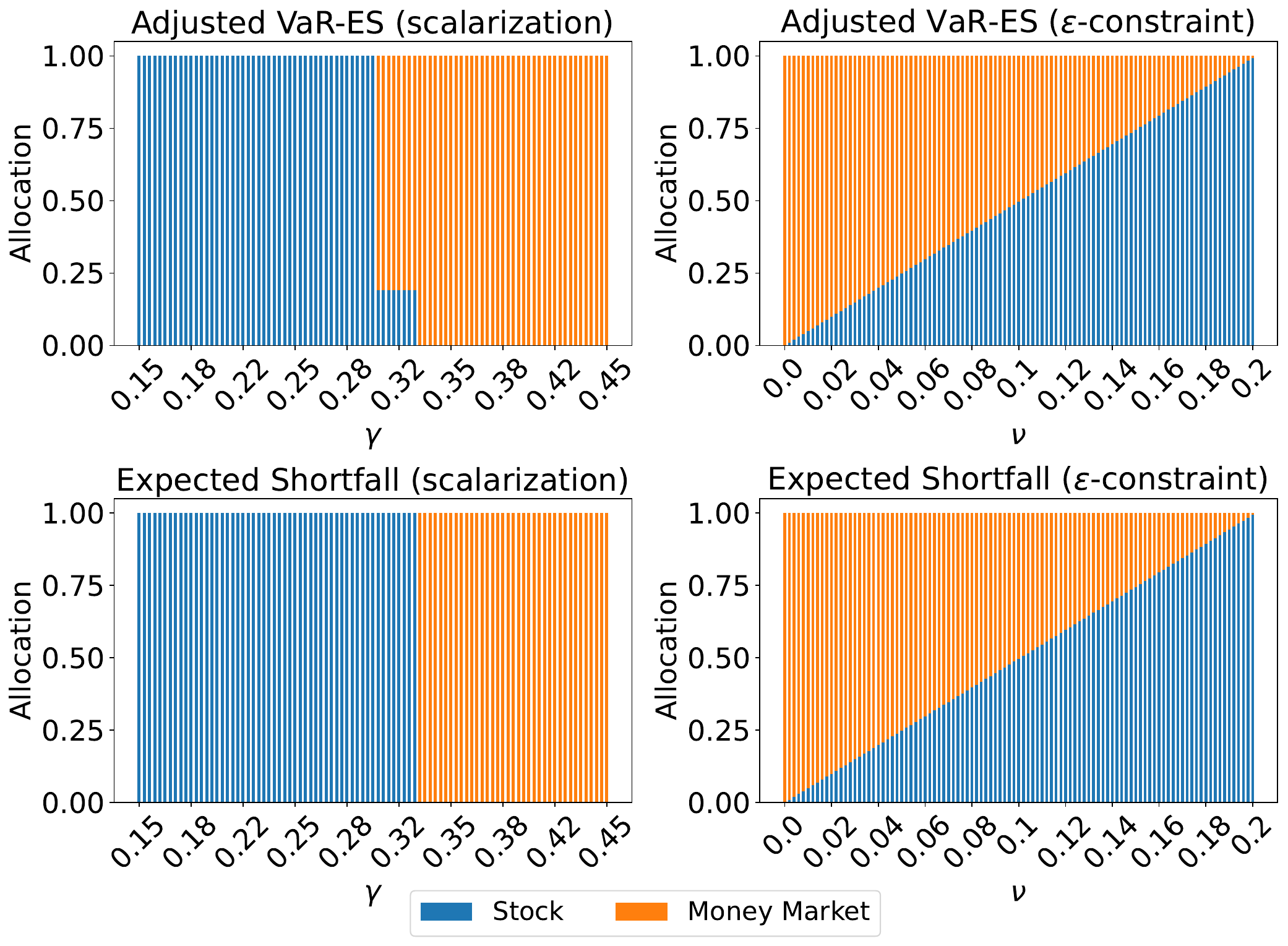}
        \end{center}
        \caption{\footnotesize{Comparison of solutions by applying either $\text{VE}^{0.01,0}_{1\%,5\%}$ or $\ES_{5\%},$ and varying the parameters $\gamma$ and $\nu$ in~\eqref{eq:meanrho} and~\eqref{eq:scala}.}}
        \label{fig:syntlognormal}
    \end{figure}

    From now on, we assume multivariate distributed returns. In this situation, let us illustrate a major drawback of the scalarization method~\eqref{eq:scala}, in comparison to the $\varepsilon$-constraint method~\eqref{eq:meanrho} by assuming $I=[0,1]$, $r=2\%$ and $(1+R^{1})\sim \LN(0.15,0.1)$. Figure~\ref{fig:syntlognormal} presents the solutions of the $\varepsilon$-constraint method and the scalarization approach by applying both $\ES_{5\%}$ and
    \[
        \text{VE}^{0.01,0}_{1\%,5\%}(X) = \max\Big\{\VaR_{1\%}(X)-0.01,\ES_{5\%}(X)\Big\},\quad X\in L^{1}.
    \]
    
    On the left-hand side in Figure~\ref{fig:syntlognormal}, in case of the scalarization approach, the solutions by applying ES at $\gamma = 0.33$ is the entire interval $I=[0,1]$. Otherwise, optimal portfolios are fully invested in either the risky asset or the riskless asset. In comparison, the adjusted VaR-ES leads to a unique optimal portfolio between $0$ and $1$, if  $\gamma\in(0.3,0.33)$. For completeness, we describe the behavior theoretically in the upcoming two results. For brevity, we only prove the second one.

    \begin{corollary}\label{cor:esallo}
        Let $I=[0,1]$, $q\in(0,1)$ and set $D_q(\gamma)=\mu_1-r-\gamma\big(\mu_1+\ES_q\big(R^1\big)\big).$ The set of solutions of~\eqref{eq:scala} for $\gamma\in(0,1)$ by applying $\ES_q$ is 
        \[
        \{1\}, \text{ if } D_q(\gamma)>0,\quad [0,1], \text{ if } D_q(\gamma)=0,\quad \text{and } \{0\} \text{ otherwise}.
        \]
    \end{corollary}

    \begin{proposition}\label{prop:optisol}
        Let $I=[0,1]$, $p,q\in(0,1)$ with $p<q$ and $\adjc,\adjd\in\mathbb{R}$, and set 
        \[
            E=\ES_q\big(R^1-r\big),\quad
            V=\VaR_p(R^1-r),\quad \text{and if } V\neq E, \quad 
            \pi^\star=\frac{\adjc-\adjd}{V-E}.
        \]
        In case of $V\neq E$ and $\pi^{\star}\in [0,1]$, the set of solutions of~\eqref{eq:scala} for~$\gamma\in(0,1)$ by applying $\adjVaRESwithParameters$ is a nonempty closed interval with endpoints
        lying in $\{0,1,\pi^\star\}$. Otherwise, i.e.,~$V=E$ or $V\neq E$ with $\pi^{\star}\notin [0,1]$, the set of solutions is either $\{0\}$, $\{1\}$ or $[0,1]$.
    \end{proposition}
    
    \begin{proof}
        By positive homogeneity of VaR and ES, the objective function in~\eqref{eq:scala} is given by
        \[
        f(\pi)
        =(1-\gamma)\pi(\mu_1-r)
        -\gamma\max\{\pi V-\adjc,\pi E-\adjd\},
        \quad\pi\in[0,1].
        \]
        If $V=E$, $f$ is affine and the statement is obvious. Suppose now that $V\neq E$. If $\pi^\star\notin[0,1]$, one of the two affine functions
        \[
            \pi\mapsto \pi V-\adjc
            \qquad\text{and}\qquad
            \pi\mapsto \pi E-\adjd
        \]
        dominates the other on the whole interval $[0,1]$, thus $f$ is affine again, and the set of solutions is either $\{0\}$, $\{1\}$ or $[0,1]$. Finally, assume $\pi^\star\in[0,1]$. In this case, $f$ is piecewise linear with slopes
        \[
            m_L=(1-\gamma)(\mu_1-r)-\gamma\min\{V,E\}\quad \text{on } [0,\pi^\star],
        \]
        and 
        \[
            m_R=(1-\gamma)(\mu_1-r)-\gamma\max\{V,E\} \quad \text{on } [\pi^\star,1].
        \]
        By $V\neq E$, it holds that $m_L>m_R$. Thus, the unique solution is $0$, if $m_L<0$, and the set of solutions is $[0,\pi^\star]$, if $m_L=0$. In case of $m_L>0$, the solution is $\pi^\star$, if $0>m_R$, the whole interval $[\pi^\star,1]$, if $m_R=0$, and $1$ if $m_R>0$.
    \end{proof}
    
    The right-hand side in Figure~\ref{fig:syntlognormal}, in case of the $\varepsilon$-constraint approach, shows a different behavior. Here, the optimal portfolio is unique and depends continuously on $\nu$. This is preferable from an investor's perspective, because small changes in the risk aversion $\nu$ do not lead to significant changes in the optimal allocation.  

\begin{figure}[h]
		\begin{center}
			\includegraphics[scale=0.4]{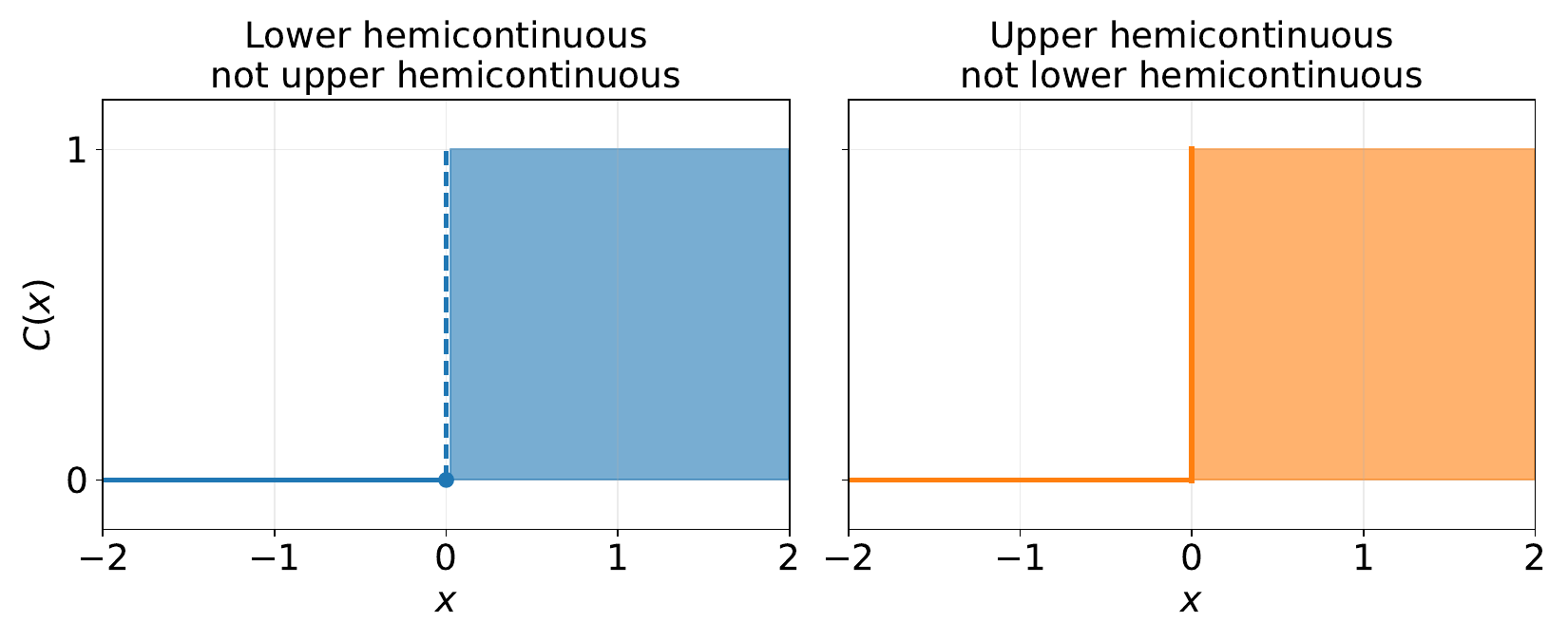}
		\end{center}
		\caption{\footnotesize{Illustrations of correspondences being either only upper hemicontinuous or only lower hemicontinuous.}}
		\label{fig:hemi}
	\end{figure}

    Motivated by these observations, we aim to prove continuity properties of the corresponding solutions in dependence of the risk aversion. To do so, we use the concepts of lower and upper hemicontinuity. Our definitions are in line with the ones in~\cite{hemi}: for $X\subseteq\mathbb{R}^n$ and $Y\subseteq\mathbb{R}^{m}$, a correspondence $C:X\rightrightarrows Y$ is called \textit{upper hemicontinuous} at $x\in X$ if, for every open set $U\subseteq Y$ with $C(x)\subseteq U$, there exists an open set $V\subseteq X$ containing $x$ such that $C(z)\subseteq U$ for all $z\in V$. A correspondence is called upper  hemicontinuous if it is upper hemicontinuous at every point of $X$.\footnote{Throughout, openness of subsets of $X$ and $Y$ is understood with respect to the respective subspace topologies.} Economically, upper hemicontinuity means that small changes in the investor's risk aversion cannot lead to optimal portfolios that are arbitrarily far away from the set of optimal portfolios corresponding to the original risk aversion. For an illustration, see the right-hand side in Figure~\ref{fig:hemi}.
    
    A correspondence $C:X\rightrightarrows Y$ is called \textit{lower hemicontinuous} at $x\in X$ if, for every open set $U\subseteq Y$ with $C(x)\cap U\neq\emptyset$, there exists an open set $V\subseteq X$ containing $x$ such that $C(z)\cap U\neq\emptyset$ for all $z\in V$. A correspondence is called lower hemicontinuous if it is lower hemicontinuous at every point of $X$. Economically, lower hemicontinuity means that every optimal portfolio at a given level of risk aversion can be approximated by optimal portfolios corresponding to nearby levels of risk aversion. For an illustration, see the left-hand side in Figure~\ref{fig:hemi}.
    
    It is important to note that the correspondence associated with the scalarization method, illustrated in Figure~\ref{fig:syntlognormal}, which maps each $\gamma$ to the set of optimal portfolios, fails to be lower hemicontinuous at some $\gamma = 0.33$. By this fact, we focus on conditions ensuring upper hemicontinuity for scalarization and, under additional assumptions, continuity of the solution map in case of an $\varepsilon$-constraint approach. For this purpose, we rely on Berge's Maximum Theorem; cf.~Theorem~\ref{berge} in Appendix~\ref{sec:appendixSecScalarization}.
    
    To state this result, we call a correspondence $C:X\rightrightarrows Y$ \textit{compact (resp.~convex)} if for every $x\in X$, $C(x)$ is compact (resp.~convex). Also recall that a function $f:X\to (-\infty,\infty]$, where $X\subseteq\mathbb{R}^d$ is convex, is called \textit{strictly quasi-convex on $X$}, if $f\big((1-\lambda)x+\lambda y\big) < \max\big\{f(x),f(y)\big\}$ for all $x,y\in X$ with $x\neq y$ and $\lambda\in(0,1)$.

    \begin{theorem}\label{thm:hemicontinuity}
        Assume that $I$ is compact and $(\mathbf{1}+R)\sim \LN(\xi,\Sigma)$ with $\xi\in\mathbb{R}^d$ and $\Sigma\in\mathbb{R}^{d\times d}$ being a symmetric, positive definite matrix.\footnote{Here, $\xi$ and $\Sigma$ denote the mean vector and symmetric, positive definite matrix of the Gaussian vector $\log(\mathbf{1}+R)$, respectively. In particular, the expected returns $\mu_i=\mathbb{E}[R^i]$ satisfy $\mu_i=\exp(\xi_i+\frac{1}{2}\Sigma_{ii})-1$ for $i\in[d]$.} Let $\rho$ be a finite-valued risk measure and assume that the map $\pi\mapsto\rho(X_\pi)$ is continuous on $I$. Then, the following statements hold:
        \begin{enumerate}[(i)]
            \item The correspondence 
            \[
            C_1:(0,1)\rightrightarrows I,\quad  \gamma\mapsto \argmax_{\pi\in I}\big((1-\gamma)\mathbb{E}[X_\pi]-\gamma\rho(X_\pi)\big)
            \]
            is compact and upper hemicontinuous. Moreover, for all $\gamma\in(0,1)$ it holds that $C_1(\gamma)\neq\emptyset$.
            \item If $I$ is convex, then we obtain that the correspondence 
            \[
                C_2:\mathcal{V}_I\rightrightarrows I,\quad \nu\mapsto \argmin_{\pi\in C_3(\nu)}\rho(X_\pi),
            \]
            where $C_3(\nu) = \{\pi\in I\,|\,\mathbb{E}[X_\pi]\geq\nu\}$, is compact and upper hemicontinuous. Moreover, for every~$\nu\in\mathcal{V}_I$ it holds that $C_2(\nu)\neq\emptyset$. In addition, if the map $\pi\mapsto\rho(X_\pi)$ is strictly quasi-convex on $I$, then $C_2$ is single-valued and continuous. 
        \end{enumerate}
    \end{theorem}
    
    \begin{proof}
        For the constant correspondence $C:(0,1)\rightrightarrows I$, $\gamma\mapsto I$, it holds for all $\gamma\in(0,1)$ that $C(\gamma)\neq\emptyset$. Furthermore, $C$ is continuous and compact, because $I$ is nonempty and compact. Then,~$C_1$ is compact and upper hemicontinuous by \(\pi\mapsto \rho(X_{\pi})\) being continuous on $I$ and Theorem~\ref{berge} in Appendix~\ref{sec:appendixSecScalarization}. This proves (i).
        
        Next, we prove (ii). By Lemma~\ref{lem:correspon}, $C_3$ is continuous, compact and convex on $\mathcal{V}_I$. Then, $\nu\in \mathcal{V}_I$ ensures that $C_3(\nu)\neq \emptyset$, due to Theorem~\ref{thm:solutions}. Together with the continuity of \(\pi\mapsto \rho(X_{\pi})\) on~$I$, the first claim in (ii) is a consequence of Theorem~\ref{berge}. Uniqueness of the minimizer is then a consequence of strict quasi-convexity of $\pi\mapsto\rho(X_\pi)$ on $I$ and convexity of $C_3$. Thus, $C_2$ is single-valued, which in turn implies continuity; cf.~\cite[Lemma 17.6]{hemi}.
    \end{proof}

    Theorem~\ref{thm:hemicontinuity} shows that the correspondences in Figure~\ref{fig:syntlognormal} are upper hemicontinuous. Indeed, the map \(\pi \mapsto \rho(X_\pi)\) is continuous on~$I$, if $\rho$ is an ES, see~\cite[Theorem 4.1]{KainaRueschendorf2009}. In case of VaR, continuity follows by Lemma~\ref{lem:varconti}, and this also implies continuity in case of $\rho$ being an adjusted VaR-ES.\footnote{Note, for each $p\in(0,1)$, $\ES_p$ and $\VaR_p$ are finite-valued and hence, an adjusted VaR-ES is also finite-valued, i.e.,~it satisfies the assumptions of Theorem~\ref{thm:hemicontinuity}.}
       
    In case of the $\varepsilon$-constraint method, the solutions in Figure~\ref{fig:syntlognormal} behave continuously in dependence of $\nu$, which is also covered by Theorem~\ref{thm:hemicontinuity}, because Lemma~\ref{lem:esquasionedim} in Appendix~\ref{sec:appendixSecScalarization} states that  $\pi\mapsto\ES_q(X_\pi)$ is strictly
    quasi-convex on a compact interval $I=[a,b]\subseteq \mathbb{R}$ with $a<0<b$ iff 
    \begin{align}\label{eq:ESConditionUniquenessSolutions}
        \ES_q\big(R^1-r\big)\neq0\quad \text{and} \quad\ES_q\big(r-R^1)\neq0.    
    \end{align}
    For $I=[0,1]$, only the first condition is required, since positive homogeneity yields $\ES_q(X_\pi)=\pi\ES_q(R^1-r)$. Thus, Theorem~\ref{thm:hemicontinuity} implies
    that the set of solutions is single-valued and
    continuous. 

    For the adjusted VaR-ES, we establish uniqueness of the solution maps in the following result. To do so, we have to impose an analogous condition to~\eqref{eq:ESConditionUniquenessSolutions}.   

    \begin{proposition}\label{prop:unique}
        Let $I=[a,b]$, with $a\leq0\leq b$, $p,q\in(0,1)$ with $p<q$, $\adjc,\adjd\in\mathbb{R}$ and
        $\big(1+R^1\big)\sim \LN(\xi,\sigma^2)$ with $\xi\in\mathbb{R}$ and
        $\sigma>0$. Set
        \[
            C_2(\nu)=\argmin_{\pi\in C_3(\nu)}\adjVaRESwithParameters(X_\pi),\quad \nu\in\mathcal{V}_I,
        \] 
        where $C_3(\nu)=\{\pi\in I\,|\,\mathbb{E}[X_\pi]\geq\nu\}$. Let $s=\operatorname{sgn}(\mu_1-r)$ and assume
        \[
            V:=\VaR_p\Big(s\big(R^1-r\big)\Big)\neq0,
            \quad\text{and}\quad
            E:=\ES_q\Big(s\big(R^1-r\big)\Big)\neq0.
        \]
        Then, $C_2$ is single-valued and continuous.
    \end{proposition}
    \begin{proof}
        Assume $\pi\in C_3(\nu)$. Then, it holds that $s\pi\geq\frac{\nu}{|(\mu_1-r)|}\geq0$. Furthermore, positive homogeneity of $\VaR_p$ and $\ES_q$ implies that $\VaR_p(X_\pi)=s\pi V$ and $\ES_q(X_\pi)=s\pi E$.
        Thus, 
        \begin{align}\label{eq:proofUnique}
            \adjVaRESwithParameters(X_\pi)
            =
            \max\left\{s\pi V-\adjc,
            s\pi E-\adjd
            \right\}.
        \end{align}
        Now, we perform a case-by-case study. First, if $\min\{V,E\}>0$, then the minimum of the objective in~\eqref{eq:proofUnique} in dependence of $\pi$ is uniquely attained at $\pi^{\star} = \frac{\nu}{\mu_1-r}$. Hence, 
        $C_2(\nu)=\left\{\frac{\nu}{\mu_1-r}\right\}$. Analogously, if $\max\{V,E\}<0$, then $C_2(\nu)=\left\{\frac{(1+s)b+(1-s)a}{2}\right\}$. Finally, if $\min\{V,E\}<0$ and $\max\{V,E\}>0$, then 
        \[
            C_2(\nu)=
            \Bigg\{
            s\min\Bigg\{
                \frac{(1+s)b-(1-s)a}{2},
                \max\Bigg\{
                    \frac{\nu}{|\mu_1-r|},
                    \frac{\adjc-\adjd}
                    {V-E}
                \Bigg\}
            \Bigg\}
            \Bigg\}.
        \]
        This shows that the minimizer is unique and
        behaves continuously in $\nu$, i.e., $C_2$
        is single-valued and continuous.
    \end{proof}
    
    In the following example, we show that the situation in  Figure~\ref{fig:syntlognormal} satisfies the assumptions of Proposition~\ref{prop:unique}.
    
    \begin{example}
        For $r=2\%$ and $(1+R^1)\sim\LN(0.15,0.1)$, it holds that 
        \[
            \mu_1-r=\exp\Big(0.15+\frac{0.1}{2}\Big)-1-0.02= 0.201>0,
        \]
        and so, $\mu_1>r$. Furthermore, $\ES_{5\%}\big(R^1-r\big)=0.41\neq0$ and $\VaR_{1\%}\big(R^1-r\big)=0.46\neq0$. Therefore, the assumptions of Proposition~\ref{prop:unique} are satisfied and hence, the solution of~\eqref{eq:meanrho} by applying $\text{VE}^{0.01,0}_{1\%,5\%}$ is unique and depends continuously on the risk aversion parameter $\nu\in\mathcal{V}_I$.
    \end{example}

    While Corollary~\ref{cor:ESmultiallo} shows that scalarization applying ES can lead to non-unique solutions also for \(d>1\), the \(\varepsilon\)-constraint approach nevertheless yields unique solutions in the multidimensional setting for suitable admissible sets. In particular, for $d=2$, Proposition~\ref{prop:ES-div-quasicon} establishes strict quasi-convexity of the map \(\pi\mapsto\ES_p(X_\pi)\) on \(I=\{\pi\in[0,c]^2\,|\,\pi_1+\pi_2=m\}\) for every \(c>0\) and \(m\in(0,c]\) and therefore,  Theorem~\ref{thm:hemicontinuity} implies that~\eqref{eq:meanrho} admits a unique solution for every \(\nu\in\mathcal{V}_I\).

    For an adjusted VaR-ES, consider the following heuristic argument: if the risky assets are uncorrelated and all of them admit small log-variances, then the lognormally distributed returns can be approximated by a first-order delta-method, leading to a multivariate normal distribution. This approximation then means that VaR and ES admit a convex behavior with respect to portfolios in $I$. Also in the empirical study in Section~\ref{sec:realWorldData} below, the obtained allocations for an $\varepsilon$-constraint method vary continuously with respect to the risk aversion parameter $\nu$.  
        
    \section{Case study}\label{sec:caseStudy}  
    
    We now analyze mean-risk portfolio optimization~\eqref{eq:meanrho} by considering asset prices as in a Black-Scholes market, but in our one-period setting which considers buy-and-hold strategies only. To do so, we assume a filtered probability space $(\Omega,\mathcal{F},(\mathcal{F}_t)_{t\geq 0},\mathbb{P})$ and a finite time horizon $[0,T]$ with maturity~$T>0$. The dynamic price processes in the Black-Scholes model evolve according to
    \begin{align*}
    \mathrm{d}S_0(t) &= S_0(t)\,\tilde{r} \, \mathrm{d}t, \quad S_0(0) = 1, \\
    \text{and}\quad \mathrm{d}S_i(t) &= S_i(t) \left( \left(\tilde{r}+\sum_{j=1}^d \sigma_{ij}\lambda_j\right) \mathrm{d}t + \sum_{j=1}^d \sigma_{ij} \, \mathrm{d}W_j(t) \right),\quad S_i(0) = s_i>0,\quad i\in[d],
    \end{align*}
    where $W(t)=(W_1(t),\dots,W_d(t))$ denotes a standard $d$-dimensional Brownian motion, $\tilde{r} >-1$ is the risk-free continuous interest rate, $\lambda=(\lambda_1,\dots,\lambda_d)$ denotes the vector of market prices of risk, and $\sigma=(\sigma_{ij})_{i,j\in [d]}$ is the volatility matrix.

    \subsection{Combining Solvency II and internal risk evaluation}\label{sec:regulation}
    
    We use the following adjusted VaR-ES, consisting of a VaR at $0.5\%$ as in Solvency II and an additional ES at level $q\in(0.5\%,100\%)$ as internal risk measure, i.e.,
    \[
    \text{VE}^{0,\adjd}_{0.5\%,q}=\max\big\{\VaR_{0.5\%}(X),\ES_q(X)-\adjd\big\},\quad X\in L^1,
    \]
    where $\adjd\in\mathbb{R}$. Then, we assume $d=2$, i.e.,~we use two risky assets. We also assume $\tilde{r}=0$ and restrict trading by choosing $I=[-1,2]^2$. Then, we use $\lambda=(-0.1,0.1)^{\intercal}$, and $\sigma_{11} = 0.5$, $\sigma_{12} = \sigma_{21} = 0$ and $\sigma_{22} = 0.6$. These values reflect a stressed market environment, characterized by high volatilities of the risky assets and a negative market price of risk for the first risky asset. Our optimization is based on empirical distribution functions of these risky assets, obtained from~\(1\) million Monte Carlo simulations.
    
    \begin{figure}[h]
        \centering
        \includegraphics[scale=0.56]{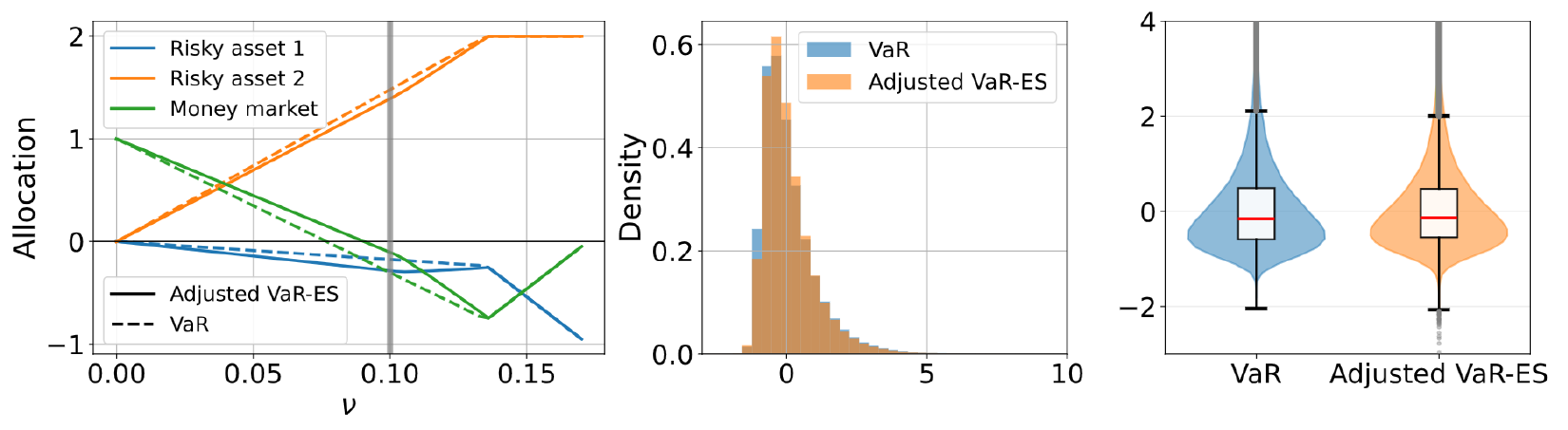}
        \caption{\footnotesize{Optimal allocations in dependence of parameter $\nu$ for $q=5\%$ and $c_2 = -0.2$ (left). Histograms (middle), and violin and boxplots (right), of simulated optimal allocations for $\nu=10\%$.}}
        \label{fig:crisiscomp}
    \end{figure}
    
    In the following, $\SolVETrading$ denotes the optimal trading strategy
    with respect to $\text{VE}^{0,\adjd}_{0.5\%,q}$ and~$\SolVaRTrading$ denotes the optimal trading strategy with respect to $\VaR_{0.5\%}$. The left-hand side in Figure~\ref{fig:crisiscomp} shows the optimal portfolio allocations $\pi^{\star}(-0.2,5\%)$ and $\SolVaRTrading$. The differences in the allocations increase, if the risk aversion $\nu$ increases, until the trading restriction in the second risky asset becomes binding, that is, the largest long position in asset 2 is reached at $2$. For $\nu=10\%$, $q=5\%$ and $c_2 =-0.2$, the histogram of the optimal portfolios in the middle plot in Figure~\ref{fig:crisiscomp} reveals a difference for losses between $-1.2$ and $0$. However, the boxplots on the right-hand side in Figure~\ref{fig:crisiscomp} show more outliers, i.e.,~extreme losses, in case of the adjusted VaR-ES. 
    
    \begin{figure}[h]
        \centering
        \includegraphics[scale=0.35]{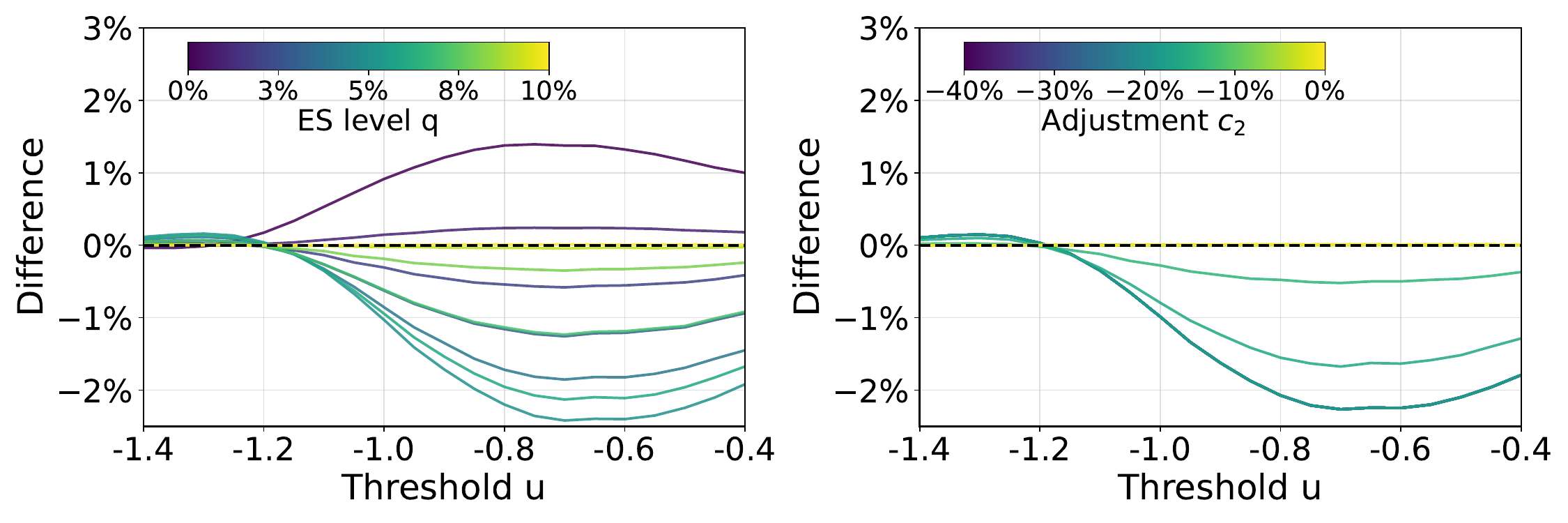}
        \caption{\footnotesize{Difference in tail probabilities $u\mapsto \mathbb{P}\Big(\SolVE\leq u\Big)-\mathbb{P}\Big(\SolVaR\leq u\Big)$ for $c_2 = -0.2$ by varying $q$ (left) and for $q=5\%$ by varying $\adjd$ (right) in both cases for $\nu=10\%$.}}        
        \label{fig:sensitivity}
    \end{figure}

    Figure~\ref{fig:sensitivity} allows us to further study this trade-off between intermediate losses (values larger than~$-1.2$) and extreme losses (values below $-1.2$). It shows the difference in tail probabilities between the optimal portfolios for $\nu=10\%$. For $q>1.5\%$ and all considered values of $\adjd$, i.e., $c_2>-0.4$, the tail probabilities for thresholds $u$ above $-1.2$ (resp.~below $-1.2$) are smaller (resp.~larger) by applying the adjusted VaR-ES than by applying VaR. For $q<1.5\%$, the exact opposite behavior is observed. Concluding, the choice of the level $q$ allows the insurer to control the trade-off between intermediate and extreme losses.\footnote{The dependence of the differences in the tail probabilities is illustrated in Figure~\ref{fig:sensitivitysolvencymarket} in Appendix~\ref{app:fig}.} 
    
    Another possibility to examine the differences in the tail probabilities is to measure the average difference of them on an interval $[a,b]\subseteq\mathbb{R}$ with $a<b$. To do so, we introduce the following statistic:
    \[
    D(a,b):=\frac{1}{b-a}\int_a^b
    \Big[\mathbb{P}\Big(X_{\pi^\star(c_2,q)}\leq u\Big)-\mathbb{P}\Big(X_{\pi^\star_V}\leq u\Big)\Big]\mathrm{d}u,\quad a,b\in\mathbb{R}\ \text{with }a<b. 
    \]
    In addition, we also use as a second statistic, the averages of losses below a given threshold, for which we define the difference in expected excess losses as
    \[
    \Delta\operatorname{EEL}(u)
    :=\mathbb{E}\Big[\max\Big\{u-X_{\pi^\star(\adjd,q)},0\Big\}\Big]-\mathbb{E}\Big[\max\Big\{u-X_{\pi^\star_V},0\Big\}\Big],\quad u\in\mathbb{R}.
    \]
    Note that, although the two statistics are related via $D(a,b) = \frac{\Delta\operatorname{EEL}(b) -\Delta\operatorname{EEL}(a)}{b-a}$, they capture different features of downside risk. While $D(a,b)$ measures the average difference in the probabilities of falling below thresholds in $[a,b]$, $\Delta\operatorname{EEL}(b)$ measures the difference in average losses below $b$, accounting for the magnitude of outcomes below $b$, including those below $a$.
    From investigating mean-excess plots for various portfolio allocations, we choose \(b=u=-0.4\).
    
\begin{figure}[h]
        \centering
        \includegraphics[scale=0.28]{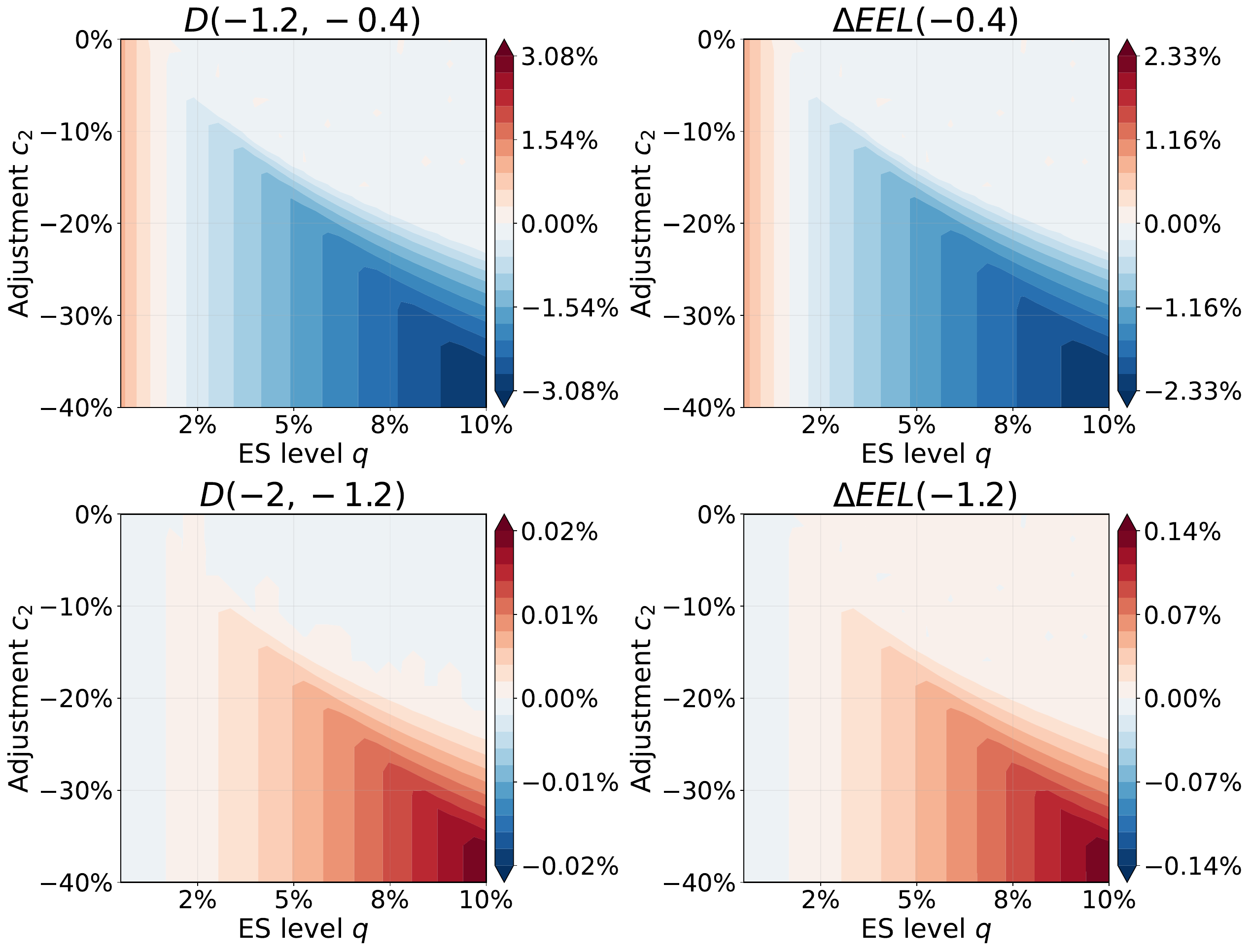}
        \caption{\footnotesize{Contour plots of \(D(a,b)\) and \(\Delta\operatorname{EEL}(u)\) in dependence of \(q\) and \(c_2\) for $\nu=10\%$.}}
        \label{fig:metrics2}
    \end{figure}

    The contour plots in Figure~\ref{fig:metrics2} show $D(a,b)$ and $\Delta \operatorname{EEL}(u)$ in dependence of \(q\) and \(\adjd\). The first row of plots shows the intermediate loss case, with $a=-1.2$ and $b=u=-0.4$. Systematically, we see that for ES levels below \(2\%\), changes in $\adjd$ do not alter the value of either $D(a,b)$ or $\Delta \operatorname{EEL}(u)$. Note, that the ES level of $2\%$ depends on the chosen model parameters. However, it shows that such a crucial ES level exists and for larger ES levels, we can obtain a minimal value of the corresponding statistic. For instance, for $\adjd = -20\%$, both $D(a,b)$ and $\Delta\operatorname{EEL}(u)$ attain their minima at an ES level of circa $6\%$, leading to values in these statistics about $-1.5\%$. For values of $\adjd$ below $-20\%$, the average tail probabilities decrease for intermediate losses even below $-3\%$, a significant reduction. Thus, the choice of \(\adjd\) specifies the magnitude of maximum possible reduction of average tail-probabilities measured in terms of $D(a,b)$ and $\Delta\operatorname{EEL}(u)$. Moreover, for smaller values of \(\adjd\), this maximum reduction is attained at larger ES levels.

    The second row in Figure~\ref{fig:metrics2} shows the same statistics for extreme losses, reflected by the choice of $a=-2$ and $b=u=-1.2$. In this case, changes are rather small, indicating that the effects of \(q\) and \(\adjd\) on extreme losses are negligible. 
    
    Concluding, adjusted VaR-ES improves the loss profile in terms of tail probabilities for intermediate loss regions, with a non-monotonic effect in $q$. So, using an adjusted VaR-ES instead of a VaR has the advantage, that the probability for intermediate losses can be reduced without increasing the probability for extreme losses significantly.
    
    \subsection{Changes in capital reserves and reported VaR}\label{sec:capitalreq}
    
    We now turn to the quantities that matter most to an insurer, namely capital reserves and the reported VaR. For the latter, we examine the relative change in the reported VaR when switching from the VaR-optimal portfolio to the portfolio that is optimal under the adjusted VaR-ES $\text{VE}^{0,-0.2}_{0.5\%,5\%}$. This change is measured by
    \begin{align*}
        \Delta_{\mathrm{R}}(\adjd,q)
    &:=\frac{\VaR_{0.5\%}\Big(X_{\pi^{\star}(\adjd,q)}\Big)
        -\VaR_{0.5\%}\Big(X_{\pi^\star_V}\Big)}{\Big|\VaR_{0.5\%}\Big(X_{\pi^\star_V}\Big)\Big|}.    
    \end{align*}
    The letter ``R'' stands for ``Regulation'', because, as  mentioned above, insurers are legally required to report these VaR-values.  
    
    However, if the ES component of the adjusted VaR-ES becomes active, the insurer’s capital reserve is determined by the ES minus \(\adjd\). The resulting overall increase in the capital reserve due to internal risk management is then given by 
    \begin{align*}
        \Delta_{\mathrm{I}}(\adjd,q)
    &:=\frac{\max\Big\{\ES_{q}\Big(X_{\pi^{\star}(\adjd,q)}\Big)-\adjd-\VaR_{0.5\%}\Big(X_{\pi^\star_V}\Big),0\Big\}
    }{\Big|\VaR_{0.5\%}\Big(X_{\pi^\star_V}\Big)\Big|},    
    \end{align*}
    where the letter ``I'' stands for ``Internal''.

\begin{figure}[h]
        \centering
        \includegraphics[scale=0.3]{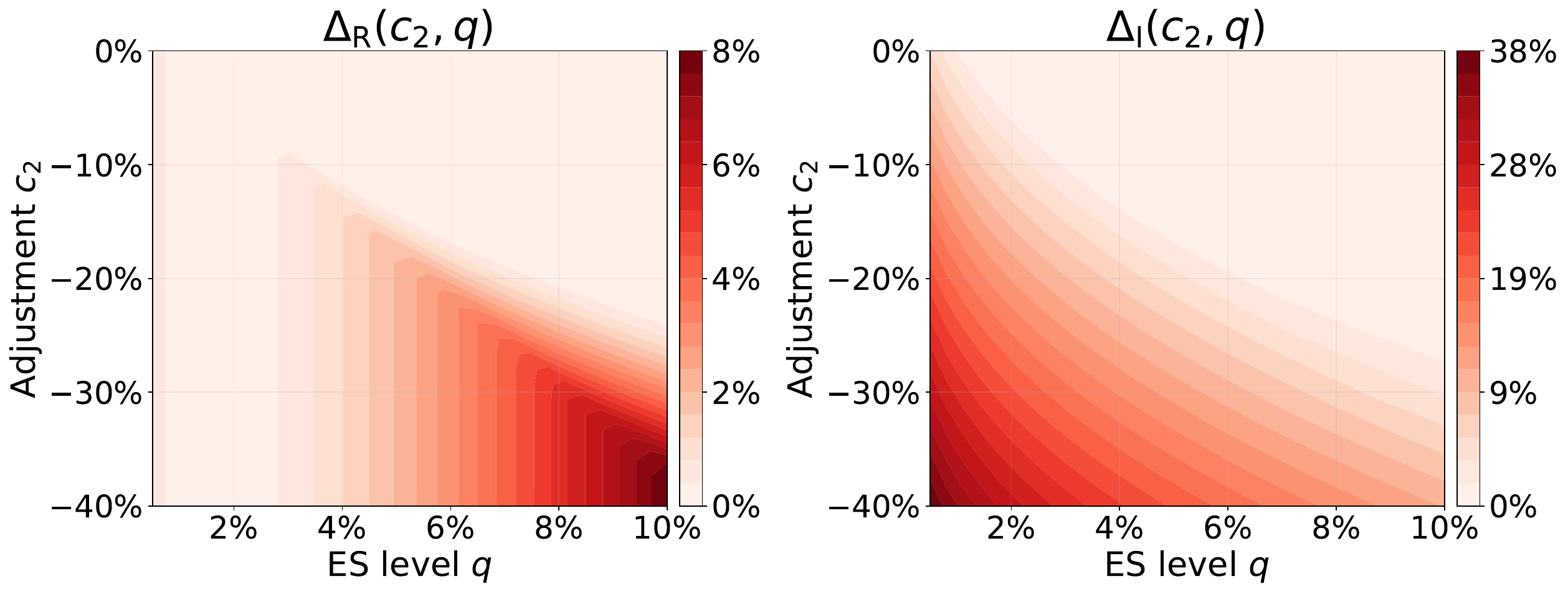}
        \caption{\footnotesize{Contour plots of $\Delta_{\mathrm{R}}(\adjd,q)$ and $\Delta_{\mathrm{I}}(\adjd,q)$ in dependence of \(q\) and \(c_2\) for $\nu=10\%$.}}
        \label{fig:metrics3}
    \end{figure}

    Figure~\ref{fig:metrics3} presents $\Delta_{\mathrm{R}}(\adjd,q)$ and $\Delta_{\mathrm{I}}(\adjd,q)$ for different values of \(q\) and \(\adjd\). For fixed $\adjd$, $\Delta_{\mathrm{R}}$ admits a non-monotonic behavior in \(q\): it first increases in $q$ until a maximum and monotonically decreases beyond it. The increase can be intuitively explained with the help of Figure~\ref{fig:sensitivity}, because if the ES level $q$ becomes larger, then the intermediate loss probability decreases, while the probability for extreme losses increases. The latter is the reason why we observe an increase in the VaR-based statistic $\Delta_{\mathrm{R}}$, because the extreme losses determine the $0.5\%$-VaR. For even larger values of $q$, the optimal portfolios for adjusted VaR-ES and VaR become more similar, which yields a decrease in~$\Delta_{\mathrm{R}}$.

    For fixed $q$ above $3\%$, $\Delta_{\mathrm{R}}$ increases by decreasing $c_2$ until a plateau is reached. This can be explained with Figure~\ref{fig:metrics2}. If we decrease $\adjd$, the ES component becomes more relevant in the optimization leading to optimal portfolios with lower intermediate losses in exchange for an exposure to more extreme losses, which results in a higher $0.5\%$-VaR value.

    The right-hand side in Figure~\ref{fig:metrics3} shows that $\Delta_{\mathrm{I}}$, for fixed $q$, increasing $\adjd$ decreases the value of~$\Delta_{\mathrm{I}}$ by the direct dependence of $\Delta_{\mathrm{I}}$ on $\adjd$. Moreover, increasing $q$ for fixed~$\adjd$ leads to a decrease in~$\Delta_{\mathrm{I}}$. To be precise, Table~\ref{tab:capital_sensitivity} shows, for $\adjd=-20\%$, a reduction in $\Delta_{\mathrm{I}}$ from $21.6\%$ to $1.5\%$ by increasing $q$ from $0.5\%$ to $6.5\%$. In addition, $\Delta_{\mathrm{I}}$ behaves monotonically in $q$. In contrast, \(\Delta_{\mathrm R}\) shows a non-monotonic behavior in $q$. It increases to \(2.1\%\) until an ES level of \(q=5\%\). For \(q=6.5\%\) we obtain a smaller value of $1.5\%$. For fixed $q=5\%$, increasing $\adjd$ from $-30\%$ to $-10\%$ reduces the overall capital increase from~$12.2\%$ to~$0\%$. 
    
    \begin{table}[ht]
        \centering
        \small
        \setlength{\tabcolsep}{5pt}
    
        \begin{threeparttable}
        \begin{tabular}{l *{5}{c} @{\hspace{1em}} *{5}{c}}
            & \multicolumn{5}{c}{ES level $q$ ($\adjd=-20\%$)}
            & \multicolumn{5}{c}{Adjustment $\adjd$ ($q=5\%$)} \\
            \cmidrule(lr){2-6}
            \cmidrule(lr){7-11}
            & 0.5\%\tnote{a} & 2\% & 3.5\% & 5\% & 6.5\%
            & -30\% & -25\% & -20\% & -15\% & -10\% \\
            \midrule
            $\Delta_{\mathrm{R}}(\adjd,q)$
            & 0.6\% & 0.9\% & 1.4\% & 2.1\% & 1.5\%
            & 2.1\% & 2.1\% & 2.1\% & 0.6\% & 0.0\% \\
            $\Delta_{\mathrm{I}}(\adjd,q)$
            & 21.6\% & 12.7\% & 8.6\% & 4.5\% & 1.5\%
            & 12.2\% & 8.8\% & 4.5\% & 0.6\% & 0.0\% \\
            \bottomrule
        \end{tabular}
    
        \begin{tablenotes}[flushleft]
            \footnotesize
            \item[a] The adjusted VaR-ES in~\eqref{eq:adjustedVaRES} is defined for \(p<q\). Therefore, it is important to note that for \(p=q=0.5\%\), the analogous adjusted risk measure is calculated as \(\ES_{0.5\%}(X)-\adjd\).
        \end{tablenotes}
    
        \caption{\footnotesize Values $\Delta_{\mathrm{R}}(\adjd,q)$ and $\Delta_{\mathrm{I}}(\adjd,q)$ for different combinations of $q$ and $\adjd$ for $\nu=10\%$.}
        \label{tab:capital_sensitivity}
        \end{threeparttable}
    \end{table}
    
    All together, the findings in Sections~\ref{sec:regulation} and~\ref{sec:capitalreq} imply that, for a fixed ES level $q$, lowering $\adjd$ significantly reduces the probability of intermediate losses at the cost of higher (internal) capital reserves given by $\Delta_{\mathrm{I}}(\adjd,q)$. Investors therefore face a trade-off between reducing the probability of intermediate losses and holding additional capital reserves.

    \section{Empirical study}\label{sec:realWorldData}
    
    Finally, we study mean-risk portfolio selection for real-world data. To do so, we calibrate the log-returns to historical time series data of the following assets: money market (ESTR), government bonds (FTSE World Government Bond Index), equities (S$\&$P $500$), real estate (FTSE EPRA/NAREIT Developed Index), and Bitcoin. For illustrative purposes, we deviate slightly from our financial market setting by following the methodology of~\cite{sol2} and omitting the risk-free asset. Instead, the money market (ESTR) is modeled as a risky asset. Furthermore, we impose upper investment bounds, motivated by German regulatory requirements and restrictions used in~\cite{sol2}. They are given by $u_1=2.5\%$ for Bitcoin, $u_2=20\%$ for equities, and $u_3=25\%$ for real estate, while the other assets have limits of $u_4=u_5=100\%$. By imposing symmetric trading bounds, i.e., 
    \[
        I=\left\{\pi\in\prod\limits_{i=1}^5[-u_i,u_i]\,\Bigg|\, \sum_{i=1}^{5} \pi_i = 1\right\},
    \]
    we also allow for short positions. Then, we again apply $\text{VE}^{0,\adjd}_{0.5\%,q}$
    and choose $\nu=10\%$.
   
    \begin{figure}[h]
        \centering
        \includegraphics[scale=0.325]{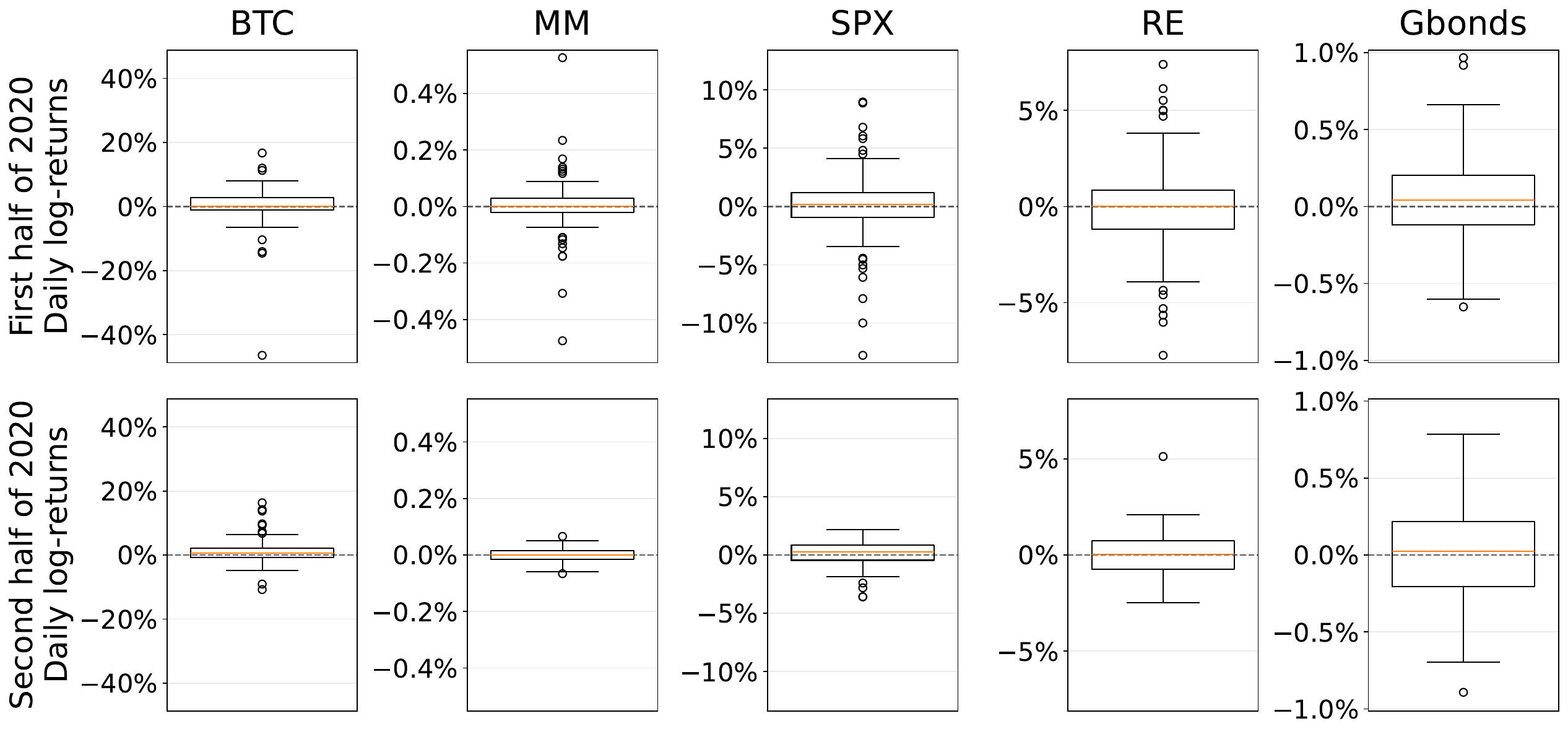}
        \caption{\footnotesize{Boxplots of daily log-returns of Bitcoin (BTC), money market (MM), S$\&$P $500$ (SPX), real estate fund (RE), and government bonds (Gbonds) for the first and second half of $2020$.}}
        \label{fig:daily_log_returnsbox}
    \end{figure}
    
    We compare the following two time intervals used for calibration: January--June $2020$ (first half of 2020) and July--December $2020$ (second half of 2020). The first interval covers the start of the corona crisis, reflected by larger fluctuations in the log-return data; cf.~the boxplots in Figure~\ref{fig:daily_log_returnsbox}. We compare this period with the second half of $2020$, which generally exhibits fewer extreme observations in the log-return data than we observe for the first half of $2020$. The calibrated parameters of the underlying multivariate normal distribution of the log-returns are reported in Table~\ref{tab:parameters} in Appendix~\ref{app:fig}. Our results are based on $1$ million Monte-Carlo simulations per asset.

    \begin{figure}[h]
        \centering
        \includegraphics[scale=0.5]{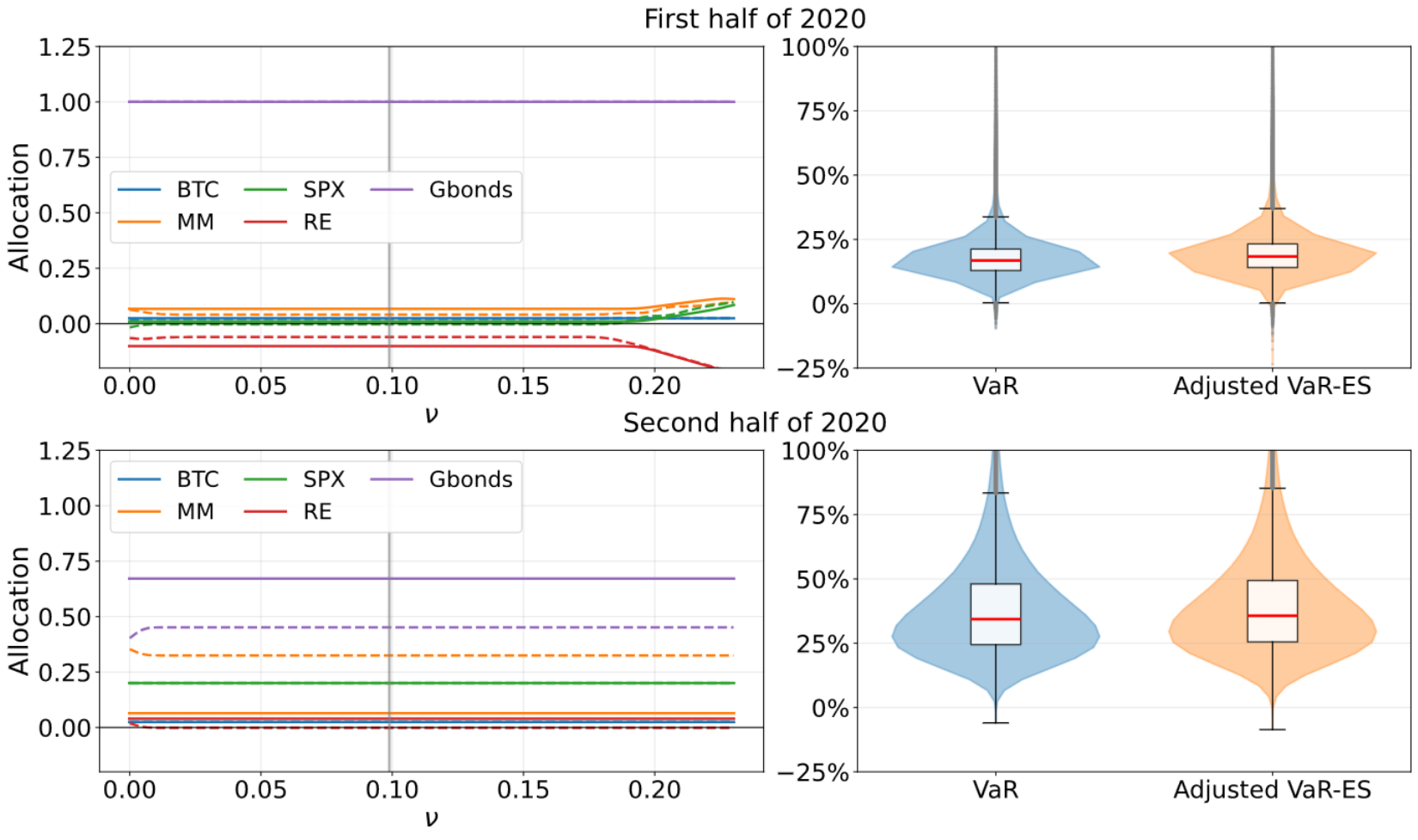}
        \caption{\footnotesize{Optimal allocations as a function of $\nu$ (left) for $\VaR_{0.5\%}$ (dashed) and $\text{VE}^{0,-5\%}_{0.5\%,5\%}$ (solid). Violin and boxplots of corresponding simulated optimal portfolios for $\nu=10\%$ (right).}}
        \label{fig:empirical_portfolio_comparison}
    \end{figure}

    Figure~\ref{fig:empirical_portfolio_comparison} shows the optimal trading strategies. During the first half of $2020$, the adjusted VaR-ES portfolio takes a larger short position in real estate (RE), while it gives a slightly larger proportion in the money market account (MM). Due to the larger short position, we observe significantly smaller negative outliers in the boxplot for the adjusted VaR-ES than for the VaR. In the second half of $2020$, the adjusted VaR-ES portfolio reallocates the money market proportion entirely in government bonds (Gbonds). In the corresponding violin plots, this is reflected in a slightly larger median for the adjusted VaR-ES than for the VaR case. 

    \begin{table}[ht]
        \centering
        \small
        \setlength{\tabcolsep}{4pt}
        \begin{tabular}{l *{5}{c} @{\hspace{1em}} *{5}{c}}
    
        & \multicolumn{5}{c}{ES level $q$ ($\adjd=-5\%$)}
        & \multicolumn{5}{c}{Adjustment $\adjd$ ($q=5\%$)}
        \\
    
        \cmidrule(lr){2-6}
        \cmidrule(lr){7-11}
    
        & 1.0\% & 2.5\% & 5.0\% & 7.5\% & 10.0\%
        & -7\% & -6\% & -5\% & -4\% & -3\%
        \\
    
        \midrule\midrule
    
        \multicolumn{11}{c}{\textit{First half of 2020} ($\VaR_{0.5\%}(\SolVaR)$= \textbf{-2.8\%})}
        \\
    
        \midrule\midrule
    
        $\VaR_{0.5\%}(\SolVE)$
        & -2.8\% & -2.8\% & -2.5\% & -2.1\% & -2.5\%
        & -2.5\% & -2.5\% & -2.5\% & -2.5\% & -2.6\%
        \\
    
        $\ES_{q}(\SolVE)-\adjd$
        & 2.7\% & 0.9\% & -0.7\% & -1.8\% & -2.5\%
        & 1.3\% & 0.3\% & -0.7\% & -1.7\% & -2.7\%
        \\
    
        $\Delta_{\mathrm{R}}(\adjd,q)$
        & 0.6\% & 2.1\% & 11.4\% & \textbf{27.2\%} & 11.1\%
        & \textbf{11.4\%} & 11.4\% & 11.4\% & 11.4\% & 6.6\%
        \\
    
        $\Delta_{\mathrm{I}}(\adjd,q)$
        & \textbf{194.4\%} & 133.2\% & 76.8\% & \textbf{37.5\%} & 11.1\%
        & \textbf{147.4\%} & 112.1\% & 76.8\% & 41.5\% & 6.6\%
        \\
    
        \addlinespace[3pt]
    
        \midrule\midrule
    
        \multicolumn{11}{c}{\textit{Second half of 2020} ($\VaR_{0.5\%}(\SolVaR)$= \textbf{-6.7\%})}
        \\
    
        \midrule\midrule
    
        $\VaR_{0.5\%}(\SolVE)$
        & -6.7\% & -6.7\% & -6.5\% & -6.6\% & -6.5\%
        & -6.5\% & -6.5\% & -6.5\% & -6.5\% & -6.5\%
        \\
    
        $\ES_{q}(\SolVE)-\adjd$
        & -1.2\% & -3.6\% & -5.9\% & -7.4\% & -8.6\%
        & -3.9\% & -4.9\% & -5.9\% & -6.9\% & -7.9\%
        \\
    
        $\Delta_{\mathrm{R}}(\adjd,q)$
        & 0.2\% & 0.8\% & \textbf{3.7\%} & \textbf{2.6\%} & 2.6\%
        & 3.7\% & 3.7\% & 3.7\% & 2.6\% & 2.6\%
        \\
    
        $\Delta_{\mathrm{I}}(\adjd,q)$
        & \textbf{82.4\%} & 47.1\% & 12.9\% & \textbf{0.0\%} & 0.0\%
        & 42.6\% & 27.8\% & 12.9\% & 0.0\% & 0.0\%
        \\
    
        \bottomrule
        \end{tabular}
    
        \caption{\footnotesize{Values $\Delta_{\mathrm{R}}(\adjd,q)$ and $\Delta_{\mathrm{I}}(\adjd,q)$ for different combinations of $q$ and $\adjd$ for $\nu=10\%$ by using real-world data. The values marked in bold are discussed in detail in the main text. Note that the reported values are rounded, but the calculations are based on the exact values.}}
        \label{tab:capital_sensitivity_empirical}
    \end{table}

    Table~\ref{tab:capital_sensitivity_empirical} shows that the capital implications, as measured by $\Delta_{\mathrm {R}}$ and $\Delta_{\mathrm{I}}$, differ substantially between the two half-year periods. In particular, \(\VaR_{0.5\%}(\SolVaR)\) is smaller for the second half (\(-6.7\%\) compared to \(-2.8\%\)), and for instance, at \(q=1\%\), $c_2 = -5\%$, the statistic \(\Delta_{\mathrm I}(c_2,q)\) is \(194.4\%\) for the first half compared to \(82.4\%\) for the second half of $2020$. This is consistent with the larger downside exposure of the optimal portfolios during the first half,  cf.~Figure~\ref{fig:empirical_portfolio_comparison}, which leads to heavier left tail of the return distribution and, in turn, to larger ES values in the first half of $2020$ than in the second half. 

    The empirical results in Table~\ref{tab:capital_sensitivity_empirical} show the same qualitative patterns as those of the case study in  Table~\ref{tab:capital_sensitivity}, suggesting that the conclusions also apply to the data examined here. For example,~\(\Delta_{\mathrm R}(-5\%,q)\) varies non-monotonically in $q$ in both halves of $2020$. Among the values of $q$ considered, it peaks at \(27.2\%\) for \(q=7.5\%\) in the first half and at \(3.7\%\) for \(q=5\%\) in  the second half of~$2020$. Moreover, \(\Delta_{\mathrm I}(-5\%,q)\) is decreasing in \(q\), with a considerably earlier reduction to $0$ in the second half than in the first half of $2020$, that is,~it becomes $0$ for \(q=7.5\%\) in the second half, while it is \(37.5\%\) at $q=7.5\%$ in the first half of $2020$. 
    
    In addition, Table~\ref{tab:capital_sensitivity_empirical} clarifies that using the adjusted VaR-ES prevents insurers from underestimating the capital reserves. Indeed, the difference $\Delta_{\mathrm{I}}-\Delta_{\mathrm{R}}$, measuring the additional internal capital requirement based on the usage of the ES, is -- for $\adjd=-5\%$ in the first half of $2020$ -- equal to $193.8\%$ at $q=1\%$ and decreases to $10.3\%$ at $q=7.5\%$. Thus, when the ES level is chosen to focus on extreme losses (small values of q), capital reserves must increase substantially, suggesting that relying solely on VaR can underestimate the capital needed to cover those losses.
    
    Finally, even when \(\Delta_{\mathrm I}\) is $0$, the optimal allocation under the adjusted VaR-ES can differ from the VaR-optimal allocation. The VaR component is active at the adjusted VaR-ES optimum, while the ES component can still affect how other portfolios, including the VaR-optimal portfolio, are evaluated. Table~\ref{tab:capital_sensitivity_empirical} illustrates this for  $q=7.5\%$ and $\adjd=-5\%$. In this case, $\Delta_{\mathrm{I}}$ is $0$ and $\Delta_{\mathrm{R}}$ is~$2.6\%$, indicating that the two optimal allocations differ, i.e.,~$\pi^{\star}(c_2,q)\neq \pi^{\star}_{V}$.

    The dependence of $\Delta_{\mathrm{R}}$ and $\Delta_{\mathrm{I}}$ on $c_2$ follows the same qualitative pattern as in the earlier case study. As $c_2$ is below $-5\%$, the increase in capital reserves associated with the internal use of ES is tremendous. For example, in the first half of $2020$, the capital reserves increase by $\Delta_{\mathrm{I}}(-7\%,5\%) = 147.4\%$, while reported VaR increases by $\Delta_{\mathrm{R}}(-7\%,5\%) = 11.4\%$.

\section{Consequences of main findings}\label{sec:conclusion}

First, the existence criterion for adjusted risk measures in Theorem~\ref{thm:solutions} gives investors a straightforward way to determine whether the mean-risk problem~\eqref{eq:meanrho} admits a solution. Second, our analysis in Section~\ref{sec:scalarization} shows that optimal allocations obtained by classical scalarization can be highly sensitive to small changes in the risk aversion parameter. This sensitivity shows that an investor should favor the mean–risk formulation~\eqref{eq:meanrho} when the risk aversion parameter is uncertain.

The adjusted VaR-ES can reduce intermediate-loss probabilities by up to \(3\%\) in our chosen parameter setting. Moreover, there is a trade-off between reducing the intermediate-loss probability and avoiding huge increases in the capital reserve by introducing an internal model. For instance, for an ES level $q=5\%$ and $c_2=-30\%$, we can reduce the intermediate-loss probability by $2\%$, while we have to increase the capital reserve by even $12.2\%$. In addition, the empirical results indicate that in times of crisis, the usage of an ES with small level $q$, can help to prevent underestimating the capital reserves. Indeed, we obtain for time series data of the first half in $2020$ a capital increase of even $194.4\%$ through the usage of an internal ES with level $q=1\%$ and adjustment parameter $c_2=-5\%$. Thus, an investor should use these control mechanisms by choosing $q$ and $c_2$ appropriately in order to avoid underestimation of the needed capital.

\bibliographystyle{abbrv}
\bibliography{Literature}

    \appendix

    \section{Results accompanying Section~\ref{BuyandHold}}\label{sec:proofsSectionArbitrage}

    Here we collect proofs and auxiliary results for Section~\ref{BuyandHold}.

    \begin{proof}[Proof of Theorem~\ref{thm:solutions}]
    We first prove that (b) implies (a). To do so, suppose the market admits
    $\adjustedRiskMeasure$-arbitrage. Then there exists a sequence
    $(\pi_n)_n\subseteq I$ such that $\mathbb E[X_{\pi_n}]\to\infty$ as $n\rightarrow\infty$ and $\adjustedRiskMeasure(X_{\pi_n})\leq\adjustedRiskMeasure(0)$ holds for all $n\in\mathbb{N}$. Thus, $(\adjustedRiskMeasure(X_{\pi_n}))_n\subseteq \mathcal{R}_I$, which means that~\eqref{eq:meanrho_expectedReturn} in case of using
    $\rho^\star=\adjustedRiskMeasure(0)$ does not admit a solution. A contradiction to (b).

    It remains to show that (a) implies (b). If (a) holds, i.e.,~the absence of
    $\adjustedRiskMeasure$-arbitrage, then, for $c\in\mathbb{R}$ and $\nu\geq 0$, the sets
    $$ K_c
        :=
        \left\{
            \pi\in I\,|\,
            \adjustedRiskMeasure(X_\pi)\leq c
        \right\}
        \quad \text{and}\quad K_{c,\nu}
        :=
        \left\{
            \pi\in K_c\,|\,
            \mathbb E[X_\pi]\geq\nu
        \right\}$$
    are compact. Indeed, $K_c$ being closed follows by $I$ being closed and by the Fatou property of $\adjustedRiskMeasure$. Moreover, assume that there exists an unbounded sequence
    $(\pi_n)_{n}\subseteq K_c$, i.e.,~$\|\pi_n\|_d\to\infty$.
    By compactness of the unit sphere, there exists a
    subsequence, which we denote again by $(\pi_n)_n$, with
    \[
        \frac{\pi_n}{\|\pi_n\|_d}
        \to \pi^\star
        \quad\text{for some }\pi^\star\in\mathbb R^d
        \text{ with }\|\pi^\star\|_d=1.
    \]

    For sufficiently large $n$,
    $(\|\pi_n\|_d)^{-1}\leq1$, and hence, by
    star-shapedness of $I$, $\pi_n / \|\pi_n\|_d\in I$. Using the closedness of $I$ and taking the limit for $n\rightarrow\infty$ yields $\pi^\star\in I$. To show that $\pi^\star\in I^\infty$, fix $\lambda>0$. Then, for $n$ large enough it holds that $\lambda / \|\pi_n\|_d\leq 1$. Thus, by star-shapedness of $I$, $\lambda \pi_n/ \|\pi_n\|_d\in I$. By $I$ being closed, we obtain for $n\rightarrow\infty$ that $\lambda\pi^\star\in I$, and hence, $\pi^\star\in I^\infty.$
    
    Next, for every $p\in\dom(g)$, the definition of
    $\adjustedRiskMeasure$ gives
    \[
        \rho_p(X_{\pi_n})
        \leq g(p)+\adjustedRiskMeasure(X_{\pi_n})
        \leq g(p)+c.
    \]
    By positive homogeneity, $\rho_p\left(
            X_{\frac{\pi_n}{\|\pi_n\|_d}}
        \right)
        \leq
        \frac{g(p)+c}{\|\pi_n\|_d}.$
    Since $\pi\mapsto X_\pi$ is continuous, the Fatou property
    implies that
    \[
        \sup_{p\in\dom(g)}\rho_p(X_{\pi^\star})
        \leq
        \sup_{p\in\dom(g)}\Bigg(\liminf_{n\to\infty}
        \rho_p\left(
            X_{\frac{\pi_n}{\|\pi_n\|_d}}
        \right)\Bigg)\leq \sup_{p\in\dom(g)}\Bigg(\liminf_{n\to\infty}
        \frac{g(p)+c}{\|\pi_n\|_d}\Bigg)
        \leq0.
    \]
    Furthermore, by continuity of the expectation, $\mathbb E[X_{\pi^\star}]
        =
        \lim\limits_{n\to\infty}
        \frac{\mathbb E[X_{\pi_n}]}{\|\pi_n\|_d}.$ If $\mathbb E[X_{\pi^\star}]>0$, then $\bar\pi
        :=
        \frac{\pi^\star}{\mathbb E[X_{\pi^\star}]}
        \in I^\infty$ satisfies $\mathbb E[X_{\bar\pi}]=1$ and $     \sup_{p\in\dom(g)}\rho_p(X_{\bar\pi})\leq0$, and hence, by Proposition~\ref{prop:arbitragerepresentation},
    the market admits $\adjustedRiskMeasure$-arbitrage, a
    contradiction. Otherwise, if $\mathbb E[X_{\pi^\star}]\leq 0$, non-redundancy
    and $\|\pi^\star\|_d=1$ imply that $X_{\pi^\star}\neq0$. By sensitivity to large expected losses for some $\rho_{p_0}\in\mathcal{P}$, there exists
    $\lambda>0$ such that $\rho_{p_0}(\lambda X_{\pi^\star})>0$. However, the positive homogeneity of $\rho_{p_0}$ and
    $\rho_{p_0}(X_{\pi^\star})\leq0$ imply
    \begin{align}\label{eq:contradictionMainTheoremRhoArbitrage}
        \rho_{p_0}(\lambda X_{\pi^\star})
        =
        \lambda\rho_{p_0}(X_{\pi^\star})
        \leq0,
    \end{align}
    a contradiction. Hence, $K_c$ has to be bounded, and in total, we obtain that $K_c$ is compact. By $K_{c,\nu}$ being a closed subset of $K_c$, it is also compact.

    \textit{Existence of a solution to \eqref{eq:meanrho}}: Let $\nu\in\mathcal V_I$ and 
    \[
        m_\nu
        :=
        \inf\Big\{
            \adjustedRiskMeasure(X_\pi)\,\Big|\,
            \pi\in I,\ 
            \mathbb E[X_\pi]\geq\nu
        \Big\}.
    \]
    By definition of $\mathcal V_I$, there exists $\pi\in I$ with $\mathbb{E}[X_{\pi}]\geq \nu$ and $\adjustedRiskMeasure(X_{\pi})<\infty$, and thus,
    $m_\nu<\infty$. Next, assume $m_\nu=-\infty$.
    Then there exists a minimizing sequence $(\pi_n)_n\subseteq I$, i.e.,~$\adjustedRiskMeasure(X_{\pi_n})\to-\infty$ as $n\rightarrow \infty$ and $\mathbb E[X_{\pi_n}]\geq\nu$ holds for all $n\in\mathbb{N}$. In particular, for each $c\in\mathbb R$, this
    sequence eventually belongs to the compact set
    $K_{c,\nu}$. By passing to a convergent subsequence,
    we can assume that $\pi_n\to\pi^{\star\star}$ as $n\rightarrow\infty$ for some
    $\pi^{\star\star}\in K_{c,\nu}$.
    By the Fatou property of $\adjustedRiskMeasure$ it holds that
    \[
        \adjustedRiskMeasure(X_{\pi^{\star\star}})
        \leq
        \liminf_{n\to\infty}
        \adjustedRiskMeasure(X_{\pi_n})
        =-\infty,
    \]
    which leads to a contradiction, because $\adjustedRiskMeasure>-\infty$.
    Hence, $m_\nu\in\mathbb R$.

    Finally, let $(\pi_n)_n\subseteq I$ satisfy $\adjustedRiskMeasure(X_{\pi_n})\to m_\nu$ as $n\rightarrow\infty$ and $\mathbb{E}[X_{\pi_n}]\geq \nu$ for all $n\in\mathbb{N}$. So, for sufficiently large $n$, it holds that $\adjustedRiskMeasure(X_{\pi_n})\leq m_\nu+1$.
    Hence $(\pi_n)_n$ eventually belongs to the compact
    set $K_{m_\nu+1,\nu}$.
    By passing to a convergent subsequence if necessary, we obtain
    $\pi_n\to\pi^{\star\star\star}$ for some $\pi^{\star\star\star}\in I$, and therefore,
    \[
        \mathbb E[X_{\pi^{\star\star\star}}]\geq\nu
        \quad \text{and}\quad 
        \adjustedRiskMeasure(X_{\pi^{\star\star\star}})
        \leq
        \liminf_{n\to\infty}\adjustedRiskMeasure(X_{\pi_n})
        =m_\nu.
    \]
    By definition of $m_\nu$, the latter inequality is indeed an equality.
    Therefore, $\pi^{\star\star\star}$ is a solution of
    \eqref{eq:meanrho} in case of using $\nu\in\mathcal{V}_I$.

    \textit{Existence of a solution to \eqref{eq:meanrho_expectedReturn}}:   Let $\rho^\star\in\mathcal R_I$. Note that the set $K_{\rho^\star}$ is nonempty, due to the definition of $\mathcal R_I$.
    Hence, for $M_{\rho^\star}
        :=
        \sup\limits_{\pi\in K_{\rho^\star}}
        \mathbb E[X_\pi]$ it holds that $M_{\rho^{\star}}>-\infty$. Next, assume that
    $M_{\rho^\star}=\infty$ holds.
    Then there exists a sequence $(\pi_n)_n\subseteq
    K_{\rho^\star}$ with $\mathbb E[X_{\pi_n}]\to\infty$ as $n\rightarrow\infty$. This implies that $\|\pi_n\|_d\to\infty$ as $n\rightarrow\infty$.
    Analogously to before, we pass to a subsequence to obtain 
    that
    \[
        \frac{\pi_n}{\|\pi_n\|_d}
        \to\pi^\star\quad \text{as } n\rightarrow\infty
    \]
    for some $\pi^{\star}\in I^{\infty}$ and $\|\pi^\star\|_d=1$, as well as, $\sup\limits_{p\in\dom(g)}\rho_p(X_{\pi^\star})\leq0.$
    Furthermore, 
    \[
        \mathbb E[X_{\pi^\star}]
        =
        \lim_{n\to\infty}
        \frac{\mathbb E[X_{\pi_n}]}{\|\pi_n\|_d}
        \geq0.
    \]
    If this inequality is strict, then Proposition~\ref{prop:arbitragerepresentation} implies $\adjustedRiskMeasure$-arbitrage.
    If it is an equality, then sensitivity to large expected losses for some $\rho_{p_0}\in\mathcal{P}$
    leads to a contradiction, analogously to the argumentation regarding~\eqref{eq:contradictionMainTheoremRhoArbitrage}.
    Hence,~$M_{\rho^\star}<\infty$.

    Finally, let $(\pi_n)_n\subseteq K_{\rho^\star}$ be a maximizing
    sequence, i.e., $\mathbb E[X_{\pi_n}]\to M_{\rho^\star}$ as $n\rightarrow\infty$.
    Since $K_{\rho^\star}$ is compact, there exists a convergent
    subsequence, denoted also by $(\pi_n)_n$,
    such that $\pi_n\to\pi^{\star\star}$ as $n\rightarrow\infty$ for some
    $\pi^{\star\star}\in K_{\rho^\star}$. By the Fatou property, we obtain
    \[
        \adjustedRiskMeasure(X_{\pi^{\star\star}})
        \leq
        \liminf_{n\to\infty}\adjustedRiskMeasure(X_{\pi_n})
        \leq\rho^\star\quad \text{and}\quad \mathbb E[X_{\pi^{\star\star}}]
        =M_{\rho^\star}.
    \]
    Hence, $\pi^{\star\star}$ is a solution of
    \eqref{eq:meanrho_expectedReturn} in case of using $\rho^{\star}$.
\end{proof}
\begin{proof}[Proof of Proposition~\ref{prop:sharperatio}]
    By our returns being elliptically distributed, and by $\rho_p\in\mathcal{P}$ with $p\in\dom(g)$ being positively homogeneous and law invariant risk measure, we obtain by~\cite[Lemma~3.27]{khancoherent} that 
    \[
        \rho_p(X_\pi)
        =-\mathbb E[X_\pi]+\sqrt{\Var(X_\pi)}\,\rho_p(Z),\quad \pi\in I.
    \]
    Then, Proposition~\ref{prop:asymptoticacc} yields
    \begin{equation}\label{eq:asymptoticsharpe}
        \adjustedRiskMeasure^\infty(X_\pi)
        =
        -\mathbb E[X_\pi]
        +\Big(\sqrt{\Var(X_\pi)}\Big)\eta,\quad \pi\in I.
    \end{equation}
    
    We perform now a case-by-case study, for which we first assume that $\Pi_{I,1}=\emptyset$. Then, by $I$ being a cone, this implies that $\mathbb{E}[X_{\pi}]\leq 0$ for every 
    $\pi\in I$. Hence, only the case 
    $\SRmax\leq0<\eta$ appears. Furthermore, due to $I=I^\infty$ and by Proposition~\ref{prop:arbitragerepresentation}, the market does not admit $\adjustedRiskMeasure$-arbitrage. This shows that (i) holds, while the statements (ii) and (iii) are even not relevant when $ \Pi_{I,1} = \emptyset$.
    
    Second, we assume $\Pi_{I,1}\neq\emptyset$. If $\eta=\infty$, i.e.,~we only need to prove statement (i) in this case, then
    \[
        \adjustedRiskMeasure^\infty(X_\pi) = \sup_{p\in\dom(g)}\rho_p(X_{\pi})=\infty,\quad \pi\in\Pi_{I,1}.
    \]
    Hence, by Proposition~\ref{prop:arbitragerepresentation}, the market does
    not admit $\adjustedRiskMeasure$-arbitrage. Hence, (i) holds.

    Now, let $\eta<\infty$. For $\pi\in\Pi_{I,1}$, by applying~\eqref{eq:asymptoticsharpe} it holds that $\adjustedRiskMeasure^\infty(X_\pi)=-1+\frac{\eta}{\text{SR}_\pi}$.
    
    So, minimizing $\adjustedRiskMeasure^\infty$ over $\Pi_{I,1}$ is equivalent to maximizing the
    Sharpe ratio over $\Pi_{I,1}$, i.e.,~
    \begin{equation}\label{eq:minrisksharpeAuxiliary}
        \min_{\pi\in\Pi_{I,1}}
        \adjustedRiskMeasure^\infty(X_\pi)
        =
        -1+\eta\Bigg(\max_{\pi\in \Pi_{I,1}}
        \text{SR}_\pi\Bigg)^{-1},
    \end{equation}
    where $\text{SR}_\pi:=\mathbb E[X_\pi]/\sqrt{\Var(X_\pi)}$ denotes the Sharpe ratio of portfolio $\pi\in I$. Furthermore, by $I$ being a cone, we obtain that
    \[
        \SRmax
        =
        \max_{\pi\in \Pi_{I,1}}
        \text{SR}_\pi.
    \]
    This allows us to rewrite~\eqref{eq:minrisksharpeAuxiliary} as follows,
    \begin{equation}\label{eq:minrisksharpe}
        \min_{\pi\in\Pi_{I,1}}
        \adjustedRiskMeasure^\infty(X_\pi)
        =
        -1+\frac{\eta}{\SRmax}.
    \end{equation}
    
    Now, we distinguish the three cases in the claim. First, assume $\SRmax<\eta$. By our assumption of $\Pi_{I,1}\neq\emptyset$ it holds that $\SRmax>0$. Then, by \eqref{eq:minrisksharpe}, we obtain that
    \[
        \min_{\pi\in\Pi_{I,1}}
        \adjustedRiskMeasure^\infty(X_\pi)
        =
        -1+\frac{\eta}{\SRmax}>0.
    \]
    Hence, there is no $\pi\in\Pi_{I,1}$ satisfying
    $\adjustedRiskMeasure^\infty(X_\pi) = \sup\limits_{p\in\dom(g)}\rho_p(X_{\pi}) \leq0$, and by Proposition~\ref{prop:arbitragerepresentation},
    the market does not admit
    $\adjustedRiskMeasure$-arbitrage.

    Second, assume $\SRmax=\eta$. 
    In this case, $\min_{\pi\in\Pi_{I,1}}
        \adjustedRiskMeasure^\infty(X_\pi)=0$.
    This implies the existence of a
    $\pi^\star\in\Pi_{I,1}$ with 
    $\adjustedRiskMeasure^\infty(X_{\pi^\star})=0$.
    By Proposition~\ref{prop:arbitragerepresentation},
    the market admits $\adjustedRiskMeasure$-arbitrage.
    However, by Proposition~\ref{prop:strongarbitragerepresentation},
    the market does not admit strong
    $\adjustedRiskMeasure$-arbitrage.

    Third, $\SRmax>\eta$ leads to
    \[
        \min_{\pi\in\Pi_{I,1}}
        \adjustedRiskMeasure^\infty(X_\pi)
        =
        -1+\frac{\eta}{\SRmax}<0.
    \]
    So, there exists
    $\pi^{\star\star}\in\Pi_{I,1}$ satisfying
    $\adjustedRiskMeasure^\infty(X_{\pi^{\star\star}})<0$.
    Proposition~\ref{prop:strongarbitragerepresentation} then implies that
    the market admits strong
    $\adjustedRiskMeasure$-arbitrage.
\end{proof}

As an auxiliary result, we demonstrate the limiting behavior of the maximal Sharpe ratio.

    \begin{corollary}\label{cor:limitsharpe}
        In case of $I=\mathbb{R}^d$, the following statements hold:
        \begin{enumerate}[(i)]
            \item If there exists $(\mu_n)_{n\in\mathbb{N}}\subseteq \mathbb{R}^d$,  ${\lim\limits_{n\to\infty}\lvert\lvert\mu_n\rvert\rvert_d=\infty}$ and  $\Sigma\in\mathbb{R}^{d\times d}$, then $\lim\limits_{n\to\infty}\SRmax(\mu_n,\Sigma)=\infty$.
            \item If there exists $\mu\in\mathbb{R}^d$ and a sequence of positive definite matrices $(\Sigma^m)_{m\in\mathbb{N}}\subseteq\mathbb{R}^{d\times d}$ with $\lim\limits_{m\rightarrow\infty} \Sigma^m_{ii} = 0$ for some  $i\in[d]$ with $\mu_i\neq r$, then $\lim\limits_{m\to\infty}\SRmax(\mu,\Sigma^m)=\infty$.
        \end{enumerate}
    \end{corollary}
    
    \begin{proof}
        To show (i), note that
        \[
            \SRmax(\mu_n,\Sigma)
            \geq
            \max_{i\in [d]}
            \frac{|e_i^\intercal\mu_n-r|}{\sqrt{\Sigma_{ii}}},
        \]
        where $e_i$ denotes the $i$-th unit vector in $\mathbb{R}^d$ and $\Sigma_{ii}>0$, due to our assumption of $\Sigma$ being positive definite. Furthermore, 
        \[
            \max_{i\in [d]}|e_i^\intercal\mu_n-r|\to\infty,\quad \text{as } n\to\infty.
        \]
        Hence,  $\lim\limits_{n\to\infty}\SRmax(\mu_n,\Sigma)=\infty$. For the situation in (ii), it holds that
        \[
            \lim_{m\rightarrow\infty}\SRmax(\mu,\Sigma^m)\geq \lim_{m\to\infty}\frac{|\mu_i-r|}{\sqrt{\Sigma^{m}_{ii}}} = \infty.
        \]
    \end{proof}

  \section{Results accompanying Section~\ref{sec:scalarization}}\label{sec:appendixSecScalarization}

    We recall Berge's Maximum Theorem; cf.~\cite[Theorem 17.31]{hemi}. 
        
    \begin{theorem}\label{berge}
        Let $Y\subseteq\mathbb{R}^d$ and $\Theta\subseteq\mathbb{R}$. Assume 
        $C:\Theta\rightrightarrows Y$ is a continuous, compact correspondence
        with $C(\theta)\neq\emptyset$ for all $\theta\in\Theta$. Suppose $f:Y\times\Theta\to\mathbb{R}$ is continuous. Define the value function $f^\star:\Theta\to\mathbb{R}$ and
        the correspondence of maximizers
        $C^\star:\Theta\rightrightarrows Y$ by
        \[ f^\star(\theta)= \max_{\pi\in C(\theta)} f(\pi,\theta),\quad     C^\star(\theta)= \argmax_{\pi\in C(\theta)} f(\pi,\theta)= \big\{
                \pi\in C(\theta)
                \,\big|\,
                f(\pi,\theta)=f^\star(\theta)
            \big\}.
        \]
        Then, $f^\star$ is continuous and $C^\star$ is compact and upper-hemicontinuous
        with $C^{\star}(\theta)\neq \emptyset$ for all $\theta\in\Theta$.
    \end{theorem}

    \begin{lemma}\label{lem:correspon}
        Let $I\subseteq\mathbb{R}^d$ be compact and convex. The correspondence
        \[
            C:\mathcal V_I\rightrightarrows I,\quad
            \nu\mapsto\{\pi\in I\mid \mathbb E[X_\pi]\geq\nu\}
        \]
        is continuous, compact and convex with  $C(\nu)\neq\emptyset$ for all $\nu\in\mathcal{V}_I$.
    \end{lemma}
    
    \begin{proof}
        Let $h:I\to\mathbb{R},\ \pi\mapsto\mathbb{E}[X_\pi]$. It holds that $C(\nu)=h^{-1}\big([\nu,\infty)\big)$, which shows by continuity of $h$ that $C(\nu)$ is closed and hence, as a subset of the compact set $I$, also compact. In addition, linearity of $h$ ensures convexity of $C$. Furthermore, by definition of $\mathcal{V}_I$, we obtain that $C(\nu)\neq\emptyset$.
    
        Suppose that $C$ is not upper hemicontinuous, i.e.,~there exist $\nu\in\mathcal V_I$ and an open set $U\subseteq I$ with $C(\nu)\subseteq U$ as well as sequences $(\nu_n)_{n}\subseteq\mathcal V_I$ and $(\pi_n)_{n}\subseteq I$ such that
        \[
            \lim\limits_{n\to\infty}\nu_n=\nu\quad\text{and}\quad 
            \pi_n\in C(\nu_n)\setminus U, \quad\text{for all } n\in\mathbb{N}.
        \]
        By compactness of $I$, a subsequence $(\pi_{n_j})_j$ converges to some $\pi\in I$. Since $I\setminus U$ is closed, $\pi\notin U$. On the other hand, continuity of $h$ yields
        \[
            h(\pi)=\lim_{j\to\infty}h(\pi_{n_j})
            \geq\lim_{j\to\infty}\nu_{n_j}
            =\nu.
        \]
        Thus, $\pi\in C(\nu)\subseteq U$, a contradiction.
    
        To prove lower hemicontinuity at $\nu\in\mathcal V_I$, assume an open set $U\subseteq I$ with $C(\nu)\cap U\neq\emptyset$. Then, choose an arbitrary $\pi\in C(\nu)\cap U$ and let $\pi^{\star}\in I$ satisfy  $h(\pi^{\star})=M:=\max\limits_{\xi\in I}h(\xi)$. First, if $\nu=M$, then $h(\pi)=M$. Since $\mathcal V_I\subseteq[0,M]$, we have $\pi\in C(\nu')\cap U$ for every $\nu'\in\mathcal V_I$, from which lower hemicontinuity (at $\nu$) follows.
    
        Second, if $\nu<M$, then by convexity of $I$ and $U$ being open, we can choose $t\in(0,1)$ sufficiently small such that $\tilde\pi:=(1-t)\pi+t\pi^{\star}\in U$. Hence, it holds that
        \[
            h(\tilde\pi)
            =(1-t)h(\pi)+tM
            \geq(1-t)\nu+tM
            >\nu.
        \]
        Thus, there exists an open set $V\subseteq\mathcal V_I$ with $\nu\in V$ such that $h(\tilde\pi)>\nu^{\prime}$ for every $\nu^{\prime}\in V$, implying lower hemicontinuity (at $\nu$).
    \end{proof}

    \begin{lemma}\label{lem:varconti}
        Let $p\in(0,1)$ and $(R+\mathbf 1)\sim \LN(\xi,\Sigma)$
        with $\xi\in\mathbb R^d$ and $\Sigma\in\mathbb R^{d\times d}$ being a symmetric, positive
        definite matrix. The map $\pi\mapsto\VaR_p(X_\pi)$ with $\pi\in I$ is continuous.
    \end{lemma}
    \begin{proof}
        Let $\pi\in I$ and denote the distribution function of $X_{\pi}$ by $F_{X_\pi}$ Furthermore, denote
        \[
            g_\pi(x)=\pi^{\intercal}(x-r\mathbf 1),\ x\in\mathbb{R}^{d},
            \quad\text{and}\quad 
            A_\pi=\{t\in\mathbb R\,|\,0<F_{X_\pi}(t)<1\}.
        \]
        We show that $F_{X_{\pi}}$ is strictly increasing on $A_\pi$. If $\pi=0$, then $X_\pi=0$ and thus,  $F_{X_{\pi}}$ is obviously strictly increasing on $A_\pi$. Next, assume $\pi\neq0$ and choose $t_1,t_2\in A_\pi$ with $t_1<t_2$. Since $X_\pi=g_\pi(R)$ and $R\in(-1,\infty)^d$
        a.s.,~the inequalities
        $F_{X_\pi}(t_1)>0$ and $F_{X_\pi}(t_2)<1$ imply
        that there exist $x_{t_1},x_{t_2}\in(-1,\infty)^d$ such that $g_\pi(x_{t_1})\leq t_1$ and $g_\pi(x_{t_2})>t_2$. By continuity of $g_\pi$, there exists an open ball $U\subseteq(-1,\infty)^d$ such that $t_1<g_\pi(x)<t_2$ for all $x\in U$. Since $R+\mathbf{1}$ is multivariate lognormally distributed with symmetric, positive definite matrix $\Sigma$, the distribution of $R+\mathbf{1}$ has full support on $(0,\infty)^d$, see~\cite[Section 6.1.3]{Quantitative}. Thus, it holds that
        \[
            F_{X_\pi}(t_2)-F_{X_\pi}(t_1)=\mathbb P(t_1<X_\pi< t_2)\geq\mathbb P(R\in U)>0.
        \]
        Hence, $F_{X_\pi}$ is strictly increasing on
        $A_\pi$. This allows us to apply~\cite[Corollary 3.7.9]{Munari2015}, from which we obtain that $\VaR_p$ is continuous at $X_\pi$ with respect
        to the $L^2$-norm. So, for any sequence $(\pi_n)_n\subseteq I$, converging to $\pi\in I$ in the Euclidean norm, we get by an application of the Cauchy-Schwarz
        inequality that
        \[
            \lim\limits_{n\to\infty}\mathbb{E}\Big[|X_{\pi_n}-X_\pi|^2\Big]
            \leq\Big(\lim\limits_{n\to\infty}\|\pi_n-\pi\|_2^2\Big)\mathbb E\Big[\|R-r\mathbf 1\|_2^2\Big]=0,
            \]
        i.e.,~$(X_{\pi_n})_n$ converges in $L^{2}$ towards $X_{\pi}$, which proves the claim.
    \end{proof}

    \begin{lemma}\label{lem:esquasionedim}
        Let $(1+R^1)\sim \LN(\xi,\sigma^2)$ with $\xi\in\mathbb{R}$ and $\sigma>0$ and $I=[a,b]\subseteq\mathbb{R}$ with $a< 0< b$. Then, for given $q\in(0,1)$, the map $\pi\mapsto\ES_q(X_\pi)$ on $I$ is strictly quasi-convex if and only if
        \[
        \ES_q(R^1-r)\neq0
        \quad\text{and}\quad
        E_-=\ES_q(r-R^1)\neq0.
        \]
    \end{lemma}
    
    \begin{proof}
        For brevity, we write $E_+=\ES_q(R^1-r)$ and $E_{-} =\ES_q(r-R^1)$. Then, by positive homogeneity of $\ES_q$, we have
        \begin{align*}
            \ES_q(X_\pi)=\begin{cases}
                \pi E_+, &\text{if }\pi> 0,\\
                -\pi E_-,&\text{otherwise}.
            \end{cases}
        \end{align*}
        It holds that $E_++E_->0$. Indeed, it holds that
        \[
        E_+=1+r-\frac{e^{\xi+\frac12\sigma^2}}{q}\Phi\big(\Phi^{-1}(q)-\sigma\big),\quad
        E_-=-(1+r) + \frac{e^{\xi+\frac12\sigma^2}}{q}\Phi\big(\Phi^{-1}(q)+\sigma\big),
        \]
        and hence,
        \[
            E_++E_-
            =
            \frac{e^{\xi+\frac12\sigma^2}}{q}
            \Big(\Phi\big(\Phi^{-1}(q)+\sigma\big)-\Phi\big(\Phi^{-1}(q)-\sigma\big)\Big)
            >0.
        \]
        Then, we perform a case-by-case study. For this, note that the $E_+<0$ and $E_-<0$ cannot occur. Next, if $E_+>0$ and $E_->0$, the map
        $\pi\mapsto\ES_q(X_\pi)$ is strictly decreasing
        on $[a,0]$ and strictly increasing on $[0,b]$.
        Hence, it is strictly quasi-convex on~$I$. The cases of $E_+>0>E_-$ and $E_->0>E_+$ follow analogously. Finally, assume that $E_+=0$. Then, $\ES_q(X_\pi)=0$ for every
        $\pi\in[0,b]$. Since $b>0$, the map $\pi\mapsto\ES_q(X_\pi)$ cannot be strictly quasi-convex. Analogously, if $E_-=0$, the map $\pi\mapsto\ES_q(X_\pi)$  is constant on $[a,0]$ and is therefore not strictly quasi-convex.
    \end{proof}

    \begin{corollary}\label{cor:ESmultiallo}
        Let $I=\left\{\pi\in[0,1]^d\,\big|\, \sum_{i=1}^d\pi_i\leq1\right\},\, \Delta=\left\{\pi\in I\,\big|\,
        \sum_{i=1}^d\pi_i=1\right\}$ and~$\gamma\in(0,1)$. Set $F_\gamma(\pi)=(1-\gamma)\mathbb E[X_\pi]-\gamma\ES_q(X_\pi)$ and  $M_\gamma=\max_{\pi\in\Delta}F_\gamma(\pi).$ The set of solutions of~\eqref{eq:scala} by applying $\ES_q$ for some $q\in(0,1)$ is given by $\{0\}, \text{ if }M_\gamma<0$,
        \[
        \Big\{t\pi\,\Big|\,t\in[0,1],\
        \pi\in\argmax_{\tilde\pi\in\Delta}F_\gamma(\tilde\pi)\Big\}, \text{ if }M_\gamma=0, \quad \text{and}\quad\argmax_{\pi\in\Delta}F_\gamma(\pi), \text{ if }M_\gamma>0.
        \]
    \end{corollary}
    
    \begin{proof}
        Every $\pi\in I\setminus\{0\}$ can be uniquely represented as
        \[
            \pi=t\widetilde{\pi},
            \quad\text{with}\quad 
            t=\sum_{i=1}^d\pi_i\in(0,1]
            \quad\text{and}\quad 
            \widetilde{\pi}=\frac{\pi}{t}\in\Delta.
        \]
        Using this representation and positive homogeneity of $\ES_q$, it holds that $F_\gamma(\pi)
            =tF_\gamma(\widetilde{\pi})
            \leq tM_\gamma$.
            
        We now perform a case-by-case study. For $M_\gamma<0$, we obtain for every $\pi\in I\setminus\{0\}$ that $F_\gamma(\pi)\leq tM_\gamma<0$. Since $F_\gamma(0)=0$, the unique maximizer of~\eqref{eq:scala} is $\pi^\star=0$.
        
        Next, assume $M_\gamma=0$ and $\pi\in I\setminus\{0\}$ with representation $\pi=t\widetilde{\pi}$ as above. Then, since $F_\gamma(\pi)=0$ implies $F_\gamma(\widetilde{\pi})=0$, $M_{\gamma}=0$ is equivalent to $\widetilde{\pi}   \in\argmax_{\pi\in\Delta}F_\gamma(\pi)$. Thus, we obtain
        \[
            \argmax_{\pi\in I}F_\gamma(\pi)
            =
            \left\{
                t\pi:
                t\in[0,1],\
                \pi\in\arg\max_{\Delta}F_\gamma
            \right\}.
        \]
    
        Finally, assume $M_\gamma>0$. Hence, we obtain $F_\gamma(\pi)\leq M_\gamma$, which gives 
        $\max_{\pi\in I}F_\gamma(\pi)=M_\gamma$. Now, let $\pi=t\widetilde{\pi}$ be a maximizer of the left-hand side of the previous equation. Then, $F_\gamma(\pi)=M_\gamma$ and since $M_\gamma>0$, this implies
        $t=1$, i.e.,~$F_\gamma(\widetilde{\pi})=M_\gamma$.
        So, $\argmax_{\pi\in I}F_\gamma(\pi)
            =
            \argmax_{\pi\in\Delta}F_\gamma(\pi)$.
    \end{proof}
    
    In the following, we study whether the ES is strictly quasi-convex for a sum of two lognormally distributed random variables. To do so, for $u\in(0,1)$ and $X\in L^{0}$, the $u$-quantile of $X$ is denoted by $q_X(u)$. 

    \begin{lemma}\label{lem:equality_ES_diversification}
        Let $X,Y$ be integrable and continuous random variables and $\lambda\in(0,1)$ such that $Z=\lambda X+(1-\lambda)Y$ is continuous. 
        Furthermore, set $U=1_{\{Z\leq q_Z(p)\}}$ for some $p\in(0,1)$.
        Then, the following statements are equivalent:
        \begin{enumerate}
            \item[(a)] $\ES_p(Z)=
            \lambda\ES_p(X)+(1-\lambda)\ES_p(Y)$.
            \item[(b)] $X$ and $U$ as well as $Y$ and $U$
            are anti-comonotone.
        \end{enumerate}
    \end{lemma}
    \begin{proof}        
        By the continuity of $X$ and $Y$ and applying the classical Hardy-Littlewood inequality~\cite[Theorem A.28]{follmer_stochastic_2016}, we obtain the following:
        \begin{align*}
            p\ES_p(Z)
            = -\mathbb{E}[ZU]= -\lambda \mathbb{E}[XU]-(1-\lambda)\mathbb{E}[YU]&\le -\int_0^1\bigl(\lambda q_X(1-t)+(1-\lambda)q_Y(1-t)\bigr)q_U(t)\, \mathrm{d}t\\
            &= -\int_0^p\bigl(\lambda q_X(t)+(1-\lambda)q_Y(t)\bigr)\, \mathrm{d}t\\
            &= \lambda p\ES_p(X)+(1-\lambda)p\ES_p(Y).
        \end{align*}
        The previous inequality is an equality if and only if $X$ and $U$ as well as $Y$ and $U$ are anti-comonotone, which shows the desired equivalence between (a) and (b).
    \end{proof}  

    \begin{proposition}\label{prop:ES-div-quasicon}
        Let $S=(S_1,S_2)\sim \LN(\xi,\Sigma)$ with $\xi\in\mathbb{R}^2$ and $\Sigma\in\mathbb{R}^{2\times 2}$ being a symmetric, positive definite matrix. For $\pi_1,\pi_2,\tilde{\pi}_1,\tilde{\pi}_2\geq0$,
        set $X=\pi_1S_1+\pi_2S_2,$ and $Y=\tilde{\pi}_1S_1+\tilde{\pi}_2S_2.$ For $\lambda\in(0,1)$ define $Z=\lambda X+(1-\lambda)Y$.
        If $X\neq Y$ a.s., then, for $p\in(0,1)$, it holds that
        \[
            \ES_p(Z)<\max\big\{\ES_p(X),\ES_p(Y)\big\}.
        \]
    \end{proposition}
    \begin{proof}
        By convexity of $\ES_p$, it holds that
        \[
            \ES_p(Z)
            \leq \lambda\ES_p(X)+(1-\lambda)\ES_p(Y)
            \leq \max\big\{\ES_p(X),\ES_p(Y)\big\}.
        \]
        If $\ES_p(X)\neq\ES_p(Y)$, the claim follows. It remains to assume that $\ES_p(X)=\ES_p(Y)$.
        For this case, set $\alpha=\lambda\pi_1+(1-\lambda)\tilde\pi_1$ and $\beta=\lambda\pi_2+(1-\lambda)\tilde\pi_2$.
        
        If now $\alpha=0$, i.e.,~$\pi_1=\tilde\pi_1=0$, and   hence, $X=\pi_2S_2$ and $Y=\tilde\pi_2S_2$. Since $\ES_p(S_2)<0$, the equality
        $\ES_p(X)=\ES_p(Y)$ implies
        $\pi_2=\tilde\pi_2$, contradicting $X\neq Y$ a.s.. The case $\beta=0$ follows analogously. So, it has to hold that $\alpha,\beta>0$. Set $A=\{Z\leq q_Z(p)\}$. Then, for any
        $W=a_1S_1+a_2S_2$ with $a_1,a_2\geq0$, it holds that
        \[
            \esssup_A W
            :=\inf\big\{m\in\mathbb{R}\,\big|\,\mathbb{P}(W\leq m\,|\, A)=1\big\}
            =q_Z(p)\max\left\{\frac{a_1}{\alpha},
                          \frac{a_2}{\beta}\right\},
        \]
        and
        \[
            \essinf_{A^c}W
            :=\sup\big\{m\in\mathbb{R}\,\big|\,\mathbb{P}(W>m\,|\, A^{c})=1\big\}
            =q_Z(p)\min\left\{\frac{a_1}{\alpha},
                          \frac{a_2}{\beta}\right\}.
        \]
        Thus, $W$ and $\mathbbm{1}_{A}$ are anti-comonotone if and only if $\frac{a_1}{\alpha}=\frac{a_2}{\beta}.$ Equivalently, there exists $c\geq0$ such that $W=cZ$. Towards a contradiction, assume $     \ES_p(Z)
            =\lambda\ES_p(X)+(1-\lambda)\ES_p(Y)$.
            
        Note, since $\ES_p(X)=\ES_p(Y)$ together with $X=0$ a.s.~or $Y=0$ a.s.~ implies that $X=Y=0$ a.s.,~a contradiction. Thus, $X,Y$ and $Z$ are
        continuous and integrable, and by Lemma~\ref{lem:equality_ES_diversification}, both $X$ and $Y$ are anti-comonotone with $U=1_{\{Z\leq q_Z(p)\}}$.
        Applying the above characterization first to $W=X$
        and then to $W=Y$, we obtain
        \[
            \frac{\pi_1}{\alpha}
            =\frac{\pi_2}{\beta}=k,
            \qquad
            \frac{\tilde\pi_1}{\alpha}
            =\frac{\tilde\pi_2}{\beta}=l
        \]
        for some $k,l\geq0$. Thus, $X=kZ$ and $Y=lZ$.  Since $\ES_p(Z)<0$, positive homogeneity and  $\ES_p(X)=\ES_p(Y)$ imply $k=l$, hence
        $X=Y$ a contradiction, proving the claim.
    \end{proof}

    \section{Additional figures and tables for Sections~\ref{sec:caseStudy} and~\ref{sec:realWorldData}}\label{app:fig}

\begin{figure}[h]
        \begin{center}
        \includegraphics[scale=0.325]{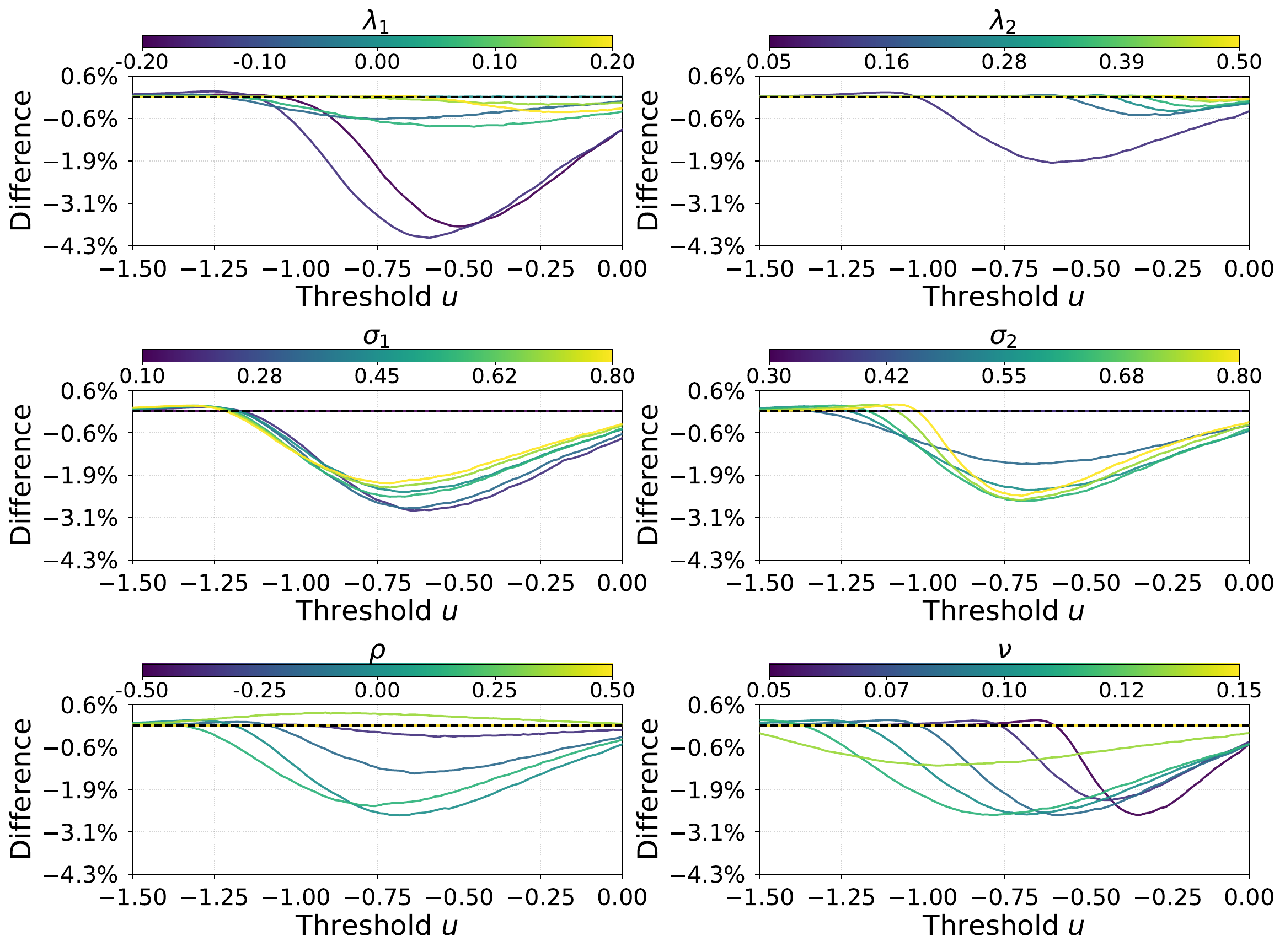}
        \end{center}
        \caption{\footnotesize{Differences in tail probabilities between the optimal portfolios with respect to $\VaR_{0.5\%}$ and $\text{VE}^{0,-0.2}_{0.5\%,5\%}$ by changing the market parameters and the risk aversion $\nu$.}}
        \label{fig:sensitivitysolvencymarket}
    \end{figure}

    Figure~\ref{fig:sensitivitysolvencymarket} shows how the differences in the tail probabilities depend on the market parameters and the risk aversion $\nu$ for the situation in Section~\ref{sec:regulation}. For brevity, we only would like to point out that varying \(\nu\) does not change the form of the curves. However, the threshold at which the largest difference appears, shifts to the right, if $\nu$ decreases. 
    
    Finally, Table~\ref{tab:parameters} summarizes statistics for the time series data of the five assets used in Section~\ref{sec:realWorldData}. 

    \begin{table}[ht]
        \centering
        \small
        \setlength{\tabcolsep}{4pt}
        \begin{tabular}{l | S | S | S | S | S}
    
        & {Bitcoin} & {Money Market} & {S\&P 500} & {Real Estate} & {Gov.\ Bonds}
        \\
    
        \midrule\midrule
    
        \multicolumn{6}{c}{\textit{First half of 2020}}
        \\
    
        \midrule\midrule
    
        Mean
        & \num{0.4697}
        & \num{-0.0049}
        & \num{-0.0797}
        & \num{-0.3936}
        & \num{0.1206}
        \\
    
        \midrule
    
        Bitcoin
        & \num{0.8898}
        & \num{-0.0009}
        & \num{0.2149}
        & \num{0.1191}
        & \num{0.0011}
        \\
    
        Money Market
        &
        & \num{0.0002}
        & \num{-0.0016}
        & \num{0.0005}
        & \num{-0.0001}
        \\
    
        S\&P 500
        &
        &
        & \num{0.2216}
        & \num{0.1094}
        & \num{0.0024}
        \\
    
        Real Estate
        &
        &
        &
        & \num{0.1457}
        & \num{-0.0008}
        \\
    
        Gov.\ Bonds
        &
        &
        &
        &
        & \num{0.0017}
        \\
    
        \addlinespace[3pt]
        \midrule\midrule
    
        \multicolumn{6}{c}{\textit{Second half of 2020}}
        \\
    
        \midrule\midrule
    
        Mean
        & \num{2.3358}
        & \num{-0.0069}
        & \num{0.3769}
        & \num{0.0609}
        & \num{0.0284}
        \\
    
        \midrule
    
        Bitcoin
        & \num{0.3402}
        & \num{0.0000}
        & \num{0.0247}
        & \num{-0.0072}
        & \num{-0.0010}
        \\
    
        Money Market
        &
        & \num{0.0000}
        & \num{0.0000}
        & \num{0.0000}
        & \num{0.0000}
        \\
    
        S\&P 500
        &
        &
        & \num{0.0283}
        & \num{0.0112}
        & \num{0.0000}
        \\
    
        Real Estate
        &
        &
        &
        & \num{0.0307}
        & \num{0.0010}
        \\
    
        Gov.\ Bonds
        &
        &
        &
        &
        & \num{0.0026}
        \\
    
        \bottomrule
        \end{tabular}
    
        \caption{\footnotesize{Estimated annualized means and covariances of the log-returns for the first and second half of 2020; used in Section~\ref{sec:realWorldData}.}}
        \label{tab:parameters}
    \end{table}

\end{document}